\documentclass[11pt,letterpaper]{article}
\usepackage[T1]{fontenc}
\usepackage{lmodern,microtype}
\usepackage[margin=1.08in,headheight=14pt]{geometry}
\usepackage{amsmath,amssymb,amsthm,mathtools}
\usepackage{enumitem,needspace,fancyhdr}
\usepackage[titles]{tocloft}
\usepackage{xcolor}
\definecolor{linkblue}{RGB}{30,64,94}
\usepackage[colorlinks=true,allcolors=linkblue,
  pdftitle={The sharp quantum Young inequality for bosonic convolution},
  bookmarksdepth=2,pdfauthor={QYoung project}]{hyperref}
\numberwithin{equation}{section}
\allowdisplaybreaks[2]
\setlist[enumerate]{leftmargin=2.2em,itemsep=2pt,topsep=4pt}
\setlist[itemize]{leftmargin=2em,itemsep=2pt,topsep=4pt}
\theoremstyle{plain}
\newtheorem{theorem}{Theorem}
\newtheorem{corollary}{Corollary}
\newtheorem{lemma}{Lemma}[section]
\newtheorem{proposition}[lemma]{Proposition}
\theoremstyle{definition}
\newtheorem{definition}[lemma]{Definition}

\theoremstyle{remark}
\newtheorem{remark}[lemma]{Remark}
\newcommand{\Fock}{\mathcal H_n}
\newcommand{\Mix}{\mathcal B_{\lambda,n}}
\newcommand{\Heat}{\mathcal N_t}
\newcommand{\Tr}{\operatorname{Tr}}
\newcommand{\Fcore}{\mathcal D_n}

\title{The Sharp Quantum Young Inequality for Bosonic Convolution}
\author{Yonglong Li\\School of Mathematics and Statistics, Xi'an Jiaotong University\\liyonglong@xjtu.edu.cn}
\date{}
\begin{document}
\maketitle

\begin{abstract}
We determine the sharp constant in Young's inequality for a beam
splitter of transmissivity $0<\lambda<1$ or an amplifier of gain
$\lambda>1$. For finite Schatten orders $p,q,r\ge1$ satisfying
$1/p+1/q>1+1/r$, the $n$-mode constant is the $n$th power of the
largest ratio $\|\rho_{\rm out}\|_r/(\|\rho_1\|_p\|\rho_2\|_q)$
over one-mode thermal inputs $\rho_1,\rho_2$ with output $\rho_{\rm out}$. We also determine
the sharp constant with Gaussian displacement noise at the output.
At positive noise and for $p,q,r>1$ in the strict range, positive
maximizers exist and, up to displacement and normalization, are
thermal products. We remove the noise on each fixed input pair and
derive both entropy photon-number inequalities by taking the orders
to one.
\end{abstract}

{\small\tableofcontents}

\section*{Introduction}
Two independent sources each prepare $n$ bosonic modes. We mix
corresponding modes and retain one output from each pair. Already
for $n=2$, the modes within either source may be entangled. Can
these correlations increase the sharp constant in Young's inequality
beyond the product of the one-mode constants?

For classical convolution with $1/p+1/q=1+1/r$, one-dimensional
Gaussians determine the sharp constant in every dimension~\cite{Beckner75,BrascampLieb76}.
De Palma, Trevisan, Giovannetti and Ambrosio~\cite[Conjecture~V.16]{DPTGA18}
asked whether thermal states play the same role for bosonic
convolution. We prove that they do in the strict range
$1/p+1/q>1+1/r$. The main step is to show how the optimality
conditions force a product structure after we add Gaussian noise
to the output.

\clearpage

\section{Preliminaries and notation}\label{sec:02-notation}

\subsection{Schatten spaces and entropy}\label{subsec:schatten}

Let $\mathcal H$ be a separable complex Hilbert space with inner product
linear in the second argument. Write $\mathcal B(\mathcal H)$ for the
bounded linear operators on $\mathcal H$, $I$ for the identity and $\Tr$
for the unnormalized trace. For $1\le s<\infty$ the Schatten class
$S^s(\mathcal H)$ consists of the compact operators $X$ with
\[
 \|X\|_s=(\Tr|X|^s)^{1/s}<\infty,\qquad |X|=(X^*X)^{1/2}.
\]
This is the $\ell^s$ norm of the singular values, counted with
multiplicity~\cite[Prop.~2.11 and Rem.~6.19]{GL25},
\cite[Rem.~6.2.3]{DPS23}. We suppress $\mathcal H$ when clear.
We use $S^1$ for the trace class, $S^2$ for the Hilbert--Schmidt
class and $S^\infty=\mathcal B(\mathcal H)$ with the operator norm.

For $1\le s<\infty$, $S^s$ is complete and finite-rank operators are dense.
For $1\le s\le w\le\infty$, $X\in S^s$ and bounded $A,B$, we have
\[
 \|X\|_w\le\|X\|_s,\qquad
 \|AXB\|_s\le\|A\|_\infty\|X\|_s\|B\|_\infty .
\]
These estimates hold also for maps between different Hilbert spaces
\cite[Rems.~2.5, 2.10 and Prop.~2.12]{GL25}. The norm is invariant under
unitary multiplication on either side, adjoints and passage to the modulus
\cite[Lem.~2.8 and Rem.~2.10]{GL25}. For $X,Y\in S^s$,
$\|X\otimes Y\|_s=\|X\|_s\|Y\|_s$~\cite[Thm.~2.3]{GL25}.
We use the Schatten H\"older inequality~\cite[Thm.~2.17]{GL25},
\cite[Lem.~7.14.6]{DPS23}
\[
 \|XY\|_c\le\|X\|_a\|Y\|_b,\qquad
 a,b,c\in[1,\infty],\quad 1/a+1/b=1/c .
\]

Write $1/s+1/s'=1$ and $1/\infty=0$. For $1\le s<\infty$,
trace duality identifies $(S^s)^*$ with $S^{s'}$ via
$H\mapsto[X\mapsto\Tr(HX)]$~\cite[Thms.~2.13, 2.19 and Cor.~2.18]{GL25}.
For $X\in S^s$ and $H\in S^{s'}$,
\[
 \Tr(HX)=\Tr(XH),\qquad
 |\Tr(HX)|\le\|H\|_{s'}\|X\|_s,\qquad
 \|X\|_s=\sup_{\|H\|_{s'}=1}|\Tr(HX)|.
\]
For $1<s<\infty$ and $0\ne X\ge0$ in $S^s$, the \emph{positive
norming test} $X^{s-1}/\|X\|_s^{s-1}$ attains this supremum
\cite[Lem.~6.28]{GL25}.

A state is a positive operator $\rho$ of trace one. Its von Neumann
and R\'enyi entropies are
\[
 S(\rho)=-\Tr(\rho\log\rho),\qquad
 S_s(\rho)=\frac{\log\Tr\rho^s}{1-s}\quad(s>1).
\]
We use natural logarithms and $0\log0=0$. The entropy $S(\rho)$ may be infinite.

\subsection{Position, momentum and the canonical commutation relations}\label{subsec:ladder}

The Hilbert space of $n\ge1$ bosonic modes is $\Fock=L^2(\mathbb R^n)$.
In units with $\hbar=1$, the position and momentum quadratures
$Q=(Q_1,\ldots,Q_n)$ and $P=(P_1,\ldots,P_n)$ act on the Schwartz space by
\[
 (Q_jf)(x)=x_jf(x),\qquad (P_jf)(x)=-i\partial_{x_j}f(x),
 \qquad 1\le j\le n .
\]
We use the same letters for their self-adjoint closures. The annihilation
and creation operators $a_j,a_j^*$ are the closures of
$(Q_j+iP_j)/\sqrt2$ and $(Q_j-iP_j)/\sqrt2$, respectively.
A \emph{core} for a closed operator is a subspace of its domain
on which the restriction has the same closure. The Schwartz space is a
common invariant core~\cite[Secs.~8.1 and~8.3]{Teschl09}.
On this space, with $[A,B]=AB-BA$,
\[
 [Q_j,P_k]=i\delta_{jk}I,\qquad [Q_j,Q_k]=[P_j,P_k]=0,\qquad
 [a_j,a_k^*]=\delta_{jk}I .
\]

Let $\mathbb N_0=\{0,1,\ldots\}$. For the normalized Hermite functions
and the orthonormal number basis of $\Fock$ we use the conventions
\cite[Thm.~8.5]{Teschl09}
\[
 \varphi_0(u)=\pi^{-1/4}e^{-u^2/2},\qquad
 \varphi_{k+1}=\frac{(u-\partial_u)\varphi_k}{\sqrt{2(k+1)}},\qquad
 |\mathbf k\rangle(x)=\prod_{j=1}^n\varphi_{k_j}(x_j)
 \quad(\mathbf k\in\mathbb N_0^n).
\]
The vacuum is $|\mathbf0\rangle$. The finite Hermite span is a common
core for $Q_j,P_j,a_j,a_j^*$. The ladder operators act on number states by
\[
 a_j|\mathbf k\rangle=\sqrt{k_j}\,|\mathbf k-\mathbf e_j\rangle,\qquad
 a_j^*|\mathbf k\rangle=\sqrt{k_j+1}\,|\mathbf k+\mathbf e_j\rangle ,
\]
where $\mathbf e_j$ is the $j$th coordinate vector and the first expression
is zero for $k_j=0$. The total number operator $N$ is the self-adjoint
closure of $\sum_j a_j^*a_j$ on this span, with
$N|\mathbf k\rangle=|\mathbf k|_1|\mathbf k\rangle$ and
$|\mathbf k|_1=\sum_j k_j$. A state $\rho$ has finite energy if
$\sum_{\mathbf k}|\mathbf k|_1\langle\mathbf k|\rho|\mathbf k\rangle<\infty$.

For $m\in\mathbb N_0$, let $\Pi_{\le m}=\mathbf1_{[0,m]}(N)$. The
finite Hermite matrices form the space
$\Fcore=\bigcup_{m\ge0}\Pi_{\le m}\mathcal B(\Fock)\Pi_{\le m}$.
For $X\in S^s$ with $1\le s<\infty$, the finite-rank approximation satisfies
\begin{equation}\label{eq:notation-compress}
 \|X-\Pi_{\le m}X\Pi_{\le m}\|_s
 \le \|(I-\Pi_{\le m})X\|_s+\|X(I-\Pi_{\le m})\|_s
 \longrightarrow0 .
\end{equation}
The same estimate holds for any sequence of orthogonal projections
converging strongly to $I$.

\subsection{Displacements and characteristic functions}

We identify $(\mathbf q,\mathbf p)\in\mathbb R^{2n}$ with
$\gamma=(\mathbf q+i\mathbf p)/\sqrt2\in\mathbb C^n$ and write
$u\cdot v=\sum_j u_jv_j$, $|\gamma|^2=\bar\gamma\cdot\gamma$.
The strongly continuous family of unitary displacements is
\[
 \begin{aligned}
 D(\gamma)=D(\mathbf q,\mathbf p)
 &=\exp\!\left(\overline{\sum_{j=1}^n(\gamma_j a_j^*-\bar\gamma_j a_j)}\right),\\
 (D(\mathbf q,\mathbf p)f)(x)
 &=e^{i\mathbf p\cdot(x-\mathbf q/2)}f(x-\mathbf q).
 \end{aligned}
\]
The overline on the sum denotes operator closure from the finite
Hermite span. The generator of $t\mapsto D(t\gamma)$ is the closure
of $i(\mathbf p\cdot Q-\mathbf q\cdot P)$ on the Schwartz space
\cite[Thm.~5.2 and Cor.~5.3]{Teschl09}. The Weyl relation is
\begin{equation}\label{eq:notation-weyl-cocycle}
 D(z)D(w)=e^{(z\cdot\bar w-\bar z\cdot w)/2}\,D(z+w)
 \qquad(z,w\in\mathbb C^n).
\end{equation}
On the respective operator domains,
\[
 D(\gamma)^*Q_jD(\gamma)=Q_j+q_jI,\qquad
 D(\gamma)^*P_jD(\gamma)=P_j+p_jI,\qquad
 D(\gamma)^*a_jD(\gamma)=a_j+\gamma_jI .
\]
For $Z\in\mathcal B(\Fock)$ put $\alpha_\gamma(Z)=D(\gamma)ZD(\gamma)^*$.
This action preserves every Schatten norm and is continuous in trace
norm as a function of $\gamma$ for $Z\in S^1$.

The Weyl characteristic function $\chi_Z(z)=\Tr[ZD(z)]$ determines
$Z\in S^1(\Fock)$. We use Lebesgue measure $d^{2n}z$ in the real and
imaginary coordinates of $z$, with
$d^{2n}z/\pi^n=d\mathbf q\,d\mathbf p/(2\pi)^n$.
In this normalization Werner's Plancherel identity
\cite[Prop.~3.4(4)]{werner1984} reads
\begin{equation}\label{eq:crossing-pairing}
 \Tr(HZ)=\int_{\mathbb C^n}\chi_H(-z)\chi_Z(z)\,\frac{d^{2n}z}{\pi^n}
 \qquad(H,Z\in S^1).
\end{equation}
For $Z\in S^1$, $\chi_{Z^*}(-z)=\overline{\chi_Z(z)}$ and
\[
 \int_{\mathbb C^n}|\chi_Z(z)|^2\,\frac{d^{2n}z}{\pi^n}
 =\int_{\mathbb C^n}\chi_{Z^*}(-z)\chi_Z(z)\,\frac{d^{2n}z}{\pi^n}
 =\Tr(Z^*Z)=\|Z\|_2^2 .
\]
For the kernel identification $S^2(\Fock)\simeq L^2(\mathbb R^{2n},du\,dv)$
\cite[Thm.~2.14 and Rem.~2.15]{GL25}, our convention is
$(Zf)(u)=\int K_Z(u,v)f(v)\,dv$.

\subsection{Gaussian and thermal states}

Let $R=(Q_1,\ldots,Q_n,P_1,\ldots,P_n)^{\mathsf T}$ and
$\xi=(\mathbf p,-\mathbf q)^{\mathsf T}\in\mathbb R^{2n}$.
We write $D(\mathbf q,\mathbf p)=e^{i\xi^{\mathsf T}R}$, with
$\xi^{\mathsf T}R$ understood as the self-adjoint closure from
the Schwartz space. For a state $\rho$ with finite first moments,
$m_j$ denotes the mean of the spectral law
$\Omega\mapsto\Tr[\rho\,\mathbf1_\Omega(R_j)]$.
We call $\rho$ centered if $m=0$.

A state $\rho$ is Gaussian if its characteristic function has the form
\[
 \chi_\rho\bigl((\mathbf q+i\mathbf p)/\sqrt2\bigr)
 =\exp\!\left(i\xi^{\mathsf T}m-\tfrac12\xi^{\mathsf T}V\xi\right),
\]
where $m\in\mathbb R^{2n}$ is its mean vector and $V$ its real symmetric
covariance matrix. For such a state $R_j\rho^{1/2}\in S^2$ and
\[
 V_{jk}=\Re\Tr\!\left[(R_j\rho^{1/2})^*(R_k\rho^{1/2})\right]-m_jm_k .
\]

For the one-mode thermal state of mean photon number $E\ge0$ we write
\cite[Eqs.~(33)--(35)]{DPTGA18}
\[
 \tau_E=\frac1{1+E}\sum_{k\ge0}\zeta(E)^k |k\rangle\langle k|,
 \qquad \zeta(E)=\frac{E}{1+E},\qquad \tau_0=|0\rangle\langle0|.
\]
Its characteristic function is $\chi_{\tau_E}(z)=e^{-(E+1/2)|z|^2}$.
The product $\tau_E^{\otimes n}$ is centered Gaussian with covariance
$(E+1/2)I_{2n}$. For $1\le s<\infty$, put
\[
 h_s(E):=\frac1{\|\tau_E\|_s}
   =\bigl((1+E)^s-E^s\bigr)^{1/s},\qquad
 T_s(E):=\left(\frac{\tau_E}{\|\tau_E\|_s}\right)^{\otimes n}.
\]
Here $h_s$ is a one-mode quantity and $T_s(E)$ has unit norm in
$S^s(\Fock)$. The thermal entropy and the entropy photon number of
an $n$-mode state $\rho$ are
\[
 g(E)=S(\tau_E)=(1+E)\log(1+E)-E\log E,\qquad
 \nu_n(\rho)=g^{-1}\bigl(S(\rho)/n\bigr).
\]
Here $g$ increases continuously from zero to infinity and $g^{-1}(\infty)=\infty$.

For a phase-space label $u\in\mathbb C^n$, $|u\rangle=D(u)|\mathbf0\rangle$
denotes a coherent vector. We reserve $|\mathbf k\rangle$ with an
occupation index for a number state. The coherent vectors span a dense
subspace of $\Fock$. For $u,v\in\mathbb C^n$,
\[
 \begin{aligned}
 |u\rangle&=e^{-|u|^2/2}\sum_{\mathbf k\in\mathbb N_0^n}
 \left(\prod_{j=1}^n\frac{u_j^{k_j}}{\sqrt{k_j!}}\right)|\mathbf k\rangle,\\
 \langle v|u\rangle&=e^{\bar v\cdot u-(|u|^2+|v|^2)/2},
 \qquad a_j|u\rangle=u_j|u\rangle .
 \end{aligned}
\]
For $E>0$ the one-mode thermal state has the trace-norm integral representation
\[
 \tau_E=\int_{\mathbb C}|u\rangle\langle u|\,
              e^{-|u|^2/E}\,\frac{d^2u}{\pi E}.
\]

\subsection{The beam splitter and the amplifier}

We label the input systems by $1,2$ and the output systems by $3,4$.
Each system $i$ has Hilbert space $\mathcal H_{(i)}$, a copy of $\Fock$.
In position coordinates,
\[
 \mathcal H_{(1)}\otimes\mathcal H_{(2)}
 \cong L^2(\mathbb R^{2n},dx\,dy)
 \cong\mathcal H_{(3)}\otimes\mathcal H_{(4)},\qquad
 (f_1\otimes f_2)(x,y)=f_1(x)f_2(y).
\]
The passive mixer is a beam splitter of transmissivity $0\le\lambda\le1$.
The active mixer is an amplifier of gain $\lambda>1$ implemented by
two-mode squeezing
\cite[Eqs.~(37)--(42)]{DPTGA18}. Put
\[
 b_1=\lambda,\qquad b_2=|1-\lambda|,\qquad
 d=\max\{\lambda-1,0\},\qquad c_1=\sqrt{b_1},\qquad c_2=\sqrt{b_2}.
\]
The gain is nondegenerate if $b_1b_2>0$. The mixing unitary is
\[
 (U_{\lambda,n}f)(x,y)=f\!\left(M_\lambda^{-1}(x,y)\right),\qquad
 M_\lambda=
 \begin{cases}
 \left(\begin{smallmatrix}c_1&c_2\\-c_2&c_1\end{smallmatrix}\right),&0\le\lambda\le1,\\[2pt]
 \left(\begin{smallmatrix}c_1&c_2\\c_2&c_1\end{smallmatrix}\right),&\lambda>1,
 \end{cases}
\]
where $M_\lambda$ acts on each pair $(x_j,y_j)$.
For $X,Y\in S^1(\Fock)$ the bosonic convolution is the retained output
on system~$3$,
\[
 \Mix(X,Y)=\Tr_4\!\left[U_{\lambda,n}(X\otimes Y)U_{\lambda,n}^*\right].
\]
The partial trace over system~$4$ is characterized by
$\Tr[H\Tr_4 Z]=\Tr[(H\otimes I)Z]$ for
$Z\in S^1(\mathcal H_{(3)}\otimes\mathcal H_{(4)})$ and
$H\in\mathcal B(\mathcal H_{(3)})$.
For $z\in\mathbb C^n$,
\begin{equation}\label{eq:notation-optical-weyl}
 U_{\lambda,n}^*(D(z)\otimes I)U_{\lambda,n}
 =D(c_1z)\otimes
 \begin{cases}
 D(c_2z),&0\le\lambda\le1,\\
 D(-c_2\bar z),&\lambda>1.
 \end{cases}
\end{equation}
Write $a_j^{(i)}$ for the closure of $a_j$ on system~$i$ tensored with
the identity on its partner, initially on the finite Hermite span.
On the input Schwartz space, including the finite Hermite span,
\begin{equation}\label{eq:notation-optical-row}
 U_{\lambda,n}^*a_j^{(3)}U_{\lambda,n}
 =
 \begin{cases}
 c_1\,a_j^{(1)}+c_2\,a_j^{(2)},&0\le\lambda\le1,\\
 c_1\,a_j^{(1)}+c_2\,(a_j^{(2)})^*,&\lambda>1.
 \end{cases}
\end{equation}

\subsection{Gaussian displacement noise}

For $t\ge0$ let $\mathsf P_t$ be the centered Gaussian law on
$\mathbb R^{2n}$ with covariance $tI_{2n}$. At $t=0$, $\mathsf P_0$
is the point mass at the origin and $\mathcal N_0=\mathrm{id}$. For $t>0$ and
$Z\in S^1(\Fock)$, the Gaussian noise channel~\cite[Eq.~(107)]{DPTGA18}
is defined by the trace-norm integrals
\[
 \Heat(Z)=\int_{\mathbb R^{2n}}D(\mathbf q,\mathbf p)ZD(\mathbf q,\mathbf p)^*\,d\mathsf P_t(\mathbf q,\mathbf p)
 =\frac{1}{(\pi t)^n}\int_{\mathbb C^n}\alpha_z(Z)e^{-|z|^2/t}\,d^{2n}z .
\]
The channel adds $t$ to the mean photon number
$\sum_{\mathbf k}k_j\langle\mathbf k|\rho|\mathbf k\rangle$
in each mode $j$ for which this mean is finite.
For $t,u\ge0$ and $\gamma,z\in\mathbb C^n$,
\[
 \mathcal N_u\mathcal N_t=\mathcal N_{u+t},\qquad
 \Heat\alpha_\gamma=\alpha_\gamma\Heat,\qquad
 \chi_{\Heat(Z)}(z)=e^{-t|z|^2}\chi_Z(z).
\]

For $W\in S^1(\mathcal H_{(1)}\otimes\mathcal H_{(2)})$ and
$X,Y\in S^1(\Fock)$, the joint channel and its restriction to product
inputs are
\begin{equation}\label{eq:notation-joint-channel}
 \mathcal M_{\lambda,t}(W)
 =\Heat\!\left(\Tr_4[U_{\lambda,n} W U_{\lambda,n}^*]\right),\qquad
 \Phi_t(X,Y)=\mathcal M_{\lambda,t}(X\otimes Y)=\Heat(\Mix(X,Y)).
\end{equation}
We write $\Phi_{t,\lambda}$ when displaying the gain. At $t=0$,
$\Phi_0=\Mix$. The maps $\Tr_4$, $\Heat$ and $\mathcal M_{\lambda,t}$ are trace-norm
contractions. For $X_m=\Pi_{\le m}X\Pi_{\le m}$ and
$Y_m=\Pi_{\le m}Y\Pi_{\le m}$,
\begin{equation}\label{eq:young-trace-compat}
 \|\Phi_t(X_m,Y_m)-\Phi_t(X,Y)\|_1
 \le\|X_m\otimes Y_m-X\otimes Y\|_1\longrightarrow0 .
\end{equation}
The output characteristic function is
\begin{equation}\label{eq:crossing-char}
 \chi_{\Phi_{t,\lambda}(X,Y)}(z)
 = e^{-t|z|^2}\chi_X(\sqrt\lambda\,z)
 \begin{cases}
   \chi_Y(\sqrt{1-\lambda}\,z),&0\le\lambda\le1,\\
   \chi_Y(-\sqrt{\lambda-1}\,\bar z),&\lambda>1 .
 \end{cases}
\end{equation}
For thermal inputs with mean photon numbers $E,F\ge0$ per mode,
\begin{equation}\label{eq:crossing-thermal-output}
 \Phi_t(\tau_E^{\otimes n},\tau_F^{\otimes n})
 =\tau_{H_\lambda(E,F)+t}^{\otimes n},\qquad
 H_\lambda(E,F)=b_1E+b_2F+d .
\end{equation}

\subsection{The norm and its thermal lower bound}

Fix $1\le p,q,r<\infty$. We want to determine the least constant in
\begin{equation}\label{eq:intro-norm}
 \|\Phi_t(X,Y)\|_r\le C_{n,t}\|X\|_p\|Y\|_q ,
 \qquad X,Y\in S^1(\Fock).
\end{equation}
For fixed $t\ge0$ and $\lambda\ge0$ we put
\begin{equation}\label{eq:notation-constants}
 \begin{aligned}
 \delta&=\frac1p+\frac1q-1-\frac1r,\\
 C_{n,t}&=\sup_{\substack{X,Y\in S^1(\Fock)\\ X,Y\ne0}}
    \frac{\|\Phi_t(X,Y)\|_r}{\|X\|_p\|Y\|_q},\qquad
 G_t=\sup_{E,F\ge0}\frac{h_p(E)h_q(F)}{h_r(t+H_\lambda(E,F))}.
 \end{aligned}
\end{equation}
We display the arguments $(p,q,r,\lambda)$ of $C_{n,t}$ and $G_t$
only when they change. Both suprema may be infinite.
By~\eqref{eq:notation-compress} and~\eqref{eq:young-trace-compat}
we get the same $C_{n,t}$ by restricting $X,Y$ to $\Fcore$.
Testing on products of thermal states in~\eqref{eq:crossing-thermal-output} gives
\begin{equation}\label{eq:crossing-thermal-lower}
 C_{n,t}\ge \sup_{E,F\ge0}
 \frac{\|\tau_{H_\lambda(E,F)+t}^{\otimes n}\|_r}
 {\|\tau_E^{\otimes n}\|_p\|\tau_F^{\otimes n}\|_q}=G_t^n .
\end{equation}

\paragraph{When do finite thermal means suffice?}
To decide whether a maximizing pair of means can escape to infinity,
we estimate $h_s$ at large photon numbers. With $1/s'=1-1/s$ we have
\begin{equation}\label{eq:young-growth}
 (1+u)^{1/s'}\le h_s(u)\le s^{1/s}(1+u)^{1/s'}
 \qquad (1\le s<\infty,\ u\ge0).
\end{equation}
Since $u^s\le u(1+u)^{s-1}$, we obtain
$h_s(u)^s\ge(1+u)^{s-1}$. For the upper bound we use
$h_s(u)^s=s\int_u^{u+1} x^{s-1}\,dx\le s(1+u)^{s-1}$.

For a nondegenerate gain, both $b_1$ and $b_2$ are positive.
Since $1+d\ge b_1$, we have
$1+t+H_\lambda(E,F)\ge \min\{b_1,b_2\}(1+E+F)$.
Using $1/p'+1/q'-1/r'=-\delta$ in~\eqref{eq:young-growth}, we obtain
\begin{equation}\label{eq:young-tail}
 \frac{h_p(E)h_q(F)}{h_r(t+H_\lambda(E,F))}
 \le p^{1/p}q^{1/q}\min\{b_1,b_2\}^{-1/r'}(1+E+F)^{-\delta}.
\end{equation}
For $\delta>0$ the quotient tends to zero at infinity. Thus a finite
pair of means attains $G_t$. The remaining question is whether
arbitrary inputs can improve on this thermal lower bound.

\section{Main results}\label{sec:main}

\subsection{The sharp quantum Young inequality}

We first consider the original optical convolution. The thermal
lower bound~\eqref{eq:crossing-thermal-lower} is sharp even when
each source has correlations among all its modes.

\begin{theorem}[Sharp quantum Young inequality]\label{thm:introduction-main}
Let $n\ge1$ and $1\le p,q,r<\infty$.
If $\delta>0$ and $\lambda\in(0,1)\cup(1,\infty)$, then
\[
 C_{n,0}=G_0^n .
\]
\end{theorem}

In particular, $C_{n,0}=C_{1,0}^n$. If $(E,F)$ maximizes the
thermal quotient defining $G_0$, the pair $(T_p(E),T_q(F))$ attains the norm.
The optimization over two operators on $L^2(\mathbb R^n)$ thus reduces
to an optimization over two nonnegative real numbers.

We prove the result by adding noise to the retained output. This
argument determines the sharp constant at every noise variance.

\begin{theorem}[Sharp norm with Gaussian displacement noise]\label{thm:young}
Let $n\ge1$, $1\le p,q,r<\infty$, $t\ge0$ and
$\lambda\in(0,1)\cup(1,\infty)$. Then
\[
 C_{n,t}=
 \begin{cases}
  G_t^n<\infty,&\delta\ge0,\\
  +\infty,&\delta<0.
 \end{cases}
\]
If $\delta\ge0$, the map $\Phi_t$ extends uniquely to a bounded
bilinear map $S^p(\Fock)\times S^q(\Fock)\to S^r(\Fock)$ of this
norm. If $\delta>0$, a pair of thermal products attains the norm.
\end{theorem}

The distinction between $\delta>0$ and $\delta=0$ concerns
attainment. In the strict range, \eqref{eq:young-tail} bounds the
means of every maximizing sequence of thermal pairs. On the critical
surface, the quotient may approach its supremum only as the means
tend to infinity. We give an example after the proofs of both theorems
in Section~\ref{sec:10-young}.

\paragraph{Comparison with classical convolution.}
For $1<s<\infty$ put $A_s=(s^{1/s}/(s')^{1/s'})^{1/2}$, with
$A_1=A_\infty=1$. The sharp form of Young's convolution inequality
on $\mathbb R^m$, with $(f*g)(z)=\int_{\mathbb R^m}f(x)g(z-x)\,dx$,
is~\cite{Young1912,Beckner75,BrascampLieb76}
\begin{equation}\label{eq:classical-young-review}
 \|f_1*f_2\|_{L^r}\le (A_p A_q/A_r)^m\,\|f_1\|_{L^p}\|f_2\|_{L^q},
 \qquad \frac1p+\frac1q=1+\frac1r .
\end{equation}
To test arbitrary orders $1\le p,q,r\le\infty$, take $f_1(x)=f_2(x)=e^{-|x|^2}$.
For $a>0$, replacing each $f_i$ by $f_i(a\,\cdot)$ multiplies the norm ratio
by $a^{m(1/p+1/q-1-1/r)}=a^{m\delta}$. A bound uniform in $a$ therefore requires $\delta=0$.

Returning to finite orders, recall that each quadrature of $\tau_E$
has variance $E+1/2$.
Decreasing $E$ stops at the vacuum, where the norm ratio remains
finite. Increasing the two means together, $E=F\to\infty$, gives
a one-mode ratio of order $E^{-\delta}$ by~\eqref{eq:young-growth}.
This rules out $\delta<0$ and leaves open the possibility of a
finite bound for $\delta>0$.

For the beam splitter, Qiu and Xiong used the Hausdorff--Young
inequality to obtain a critical estimate for states in the range
$1\le p,q\le2\le r$~\cite[Corollary~5.6]{QX26}. In version~1
of their preprint~\cite[Theorem~1.1]{QXSharp26} they give the sharp
critical inequality for
$1<p,q<\infty$, $1<r\le\infty$ with $\delta=0$.
The distinction between the critical and strict ranges appears already
in~\eqref{eq:crossing-char}. To apply H\"older directly to the product
of the two characteristic functions with orders $p',q',r'$, we would
need $1/r'=1/p'+1/q'$. In the range of Theorem~\ref{thm:introduction-main}
we have $1/r'=1/p'+1/q'+\delta$.

\paragraph{Related Gaussian optimization problems.}
Lieb's theorem on Gaussian kernels gives a multilinear perspective on
the classical inequality~\cite{Lieb90}. For bosonic systems the choice
of convolution matters. Werner's convolution of two trace-class
operators gives a function on phase space~\cite{werner1984,LuefSkrettingland18}.
Our convolution $\Mix$ gives an operator. Fixing its second input at
the vacuum projector gives the quantum-limited attenuator or amplifier.
De Palma, Trevisan and Giovannetti determined their one-mode norms for
$1<p<r<\infty$~\cite[Theorems~4.1 and~5.1]{DPTG18}.
Frank and Lieb treated equal orders for gauge-covariant multimode
Gaussian channels~\cite[Theorem~4]{FrankLieb17}. Here both inputs
vary and the optimum must also account for correlations within each input.

\subsection{Entropy photon-number inequalities}

For a thermal product $\tau_E^{\otimes n}$, the entropy photon
number $\nu_n$ equals $E$. Do thermal inputs minimize the output
entropy at prescribed input entropies? For independent $n$-mode
states $\rho_1,\rho_2$ write
$\rho_3=\Mix(\rho_1,\rho_2)$. We allow arbitrary correlations among
the modes of either state. The following inequalities require no energy
constraint.

\begin{corollary}[Beam splitter]\label{cor:epni}
For $0<\lambda<1$,
\begin{equation}\label{eq:epni-passive}
 \nu_n(\rho_3)\ge\lambda\nu_n(\rho_1)+(1-\lambda)\nu_n(\rho_2).
\end{equation}
\end{corollary}

\begin{corollary}[Amplifier]\label{cor:epni-active}
For $\lambda>1$,
\begin{equation}\label{eq:epni-active}
 \nu_n(\rho_3)\ge\lambda\nu_n(\rho_1)+(\lambda-1)(\nu_n(\rho_2)+1).
\end{equation}
\end{corollary}

Both bounds hold in the extended nonnegative reals. Infinite entropy
of either input forces infinite output entropy. For every pair of
finite input entropies, thermal products attain equality.
At $\lambda=0$ we have $\rho_3=\rho_2$, and at $\lambda=1$ we have
$\rho_3=\rho_1$.

\begin{remark}
We prove Corollaries~\ref{cor:epni} and~\ref{cor:epni-active} together
in Section~\ref{sec:epni}. The only sharp norm bound we use there
is Theorem~\ref{thm:introduction-main}, with all three orders
approaching one from above.
\end{remark}

Guha, Erkmen and Shapiro proposed the beam-splitter
inequality~\cite{GES07}. De Palma, Mari and Giovannetti proposed the
amplifier inequality and proved the exponential entropy power
bound~\cite{DePalmaMariGiovannetti14}. For a beam splitter,
Shunia~\cite{Shunia26} extended the finite-energy result
of OpenAI~\cite{OAIepni26} to arbitrary input entropies. For the
amplifier, the finite-energy problem is also studied in the
preprints~\cite{He26,AmplifierBalance26}. Our purpose here is to derive both
inequalities by the same limit of the sharp norm. This approach was
proposed in~\cite[Sec.~V.C]{DPTGA18}, following Lieb's derivation of
the classical entropy power inequality from sharp Young~\cite{Lieb78}.

\subsection{Idea of the proof}

Thermal products already give the lower bound. For the upper bound,
we first consider $t>0$, $p,q,r>1$ and $\delta>0$. We seek a
positive maximizing pair and want to show that every such pair
consists of thermal products after centering and normalization.
For $1\le s<\infty$ and a positive input $X$ with $\|X\|_s=1$,
we say that $X$ is centered
if the state $X^s$ has finite first moments and they all vanish.
Two obstacles arise even for a beam splitter.

First, displacing either input only displaces the output. The norm
ratio stays fixed, so a maximizing sequence can drift arbitrarily
far in phase space. Even if we recenter one part of an input,
another part could escape. We have to show that no part carrying
a positive fraction of the norm is lost.

Second, at zero noise we can squeeze both inputs by the same amount.
For a fixed $v\in\mathbb R$ we rescale position by $e^v$ and
momentum by $e^{-v}$ in every mode of both inputs. The output undergoes the same rescaling, and all three
norms are preserved. Thus a centered maximizing pair need not be
thermal, as the zero-noise example in Section~\ref{sec:10-young} shows.

We therefore keep a positive amount of isotropic noise at the output.
The noise breaks the squeezing symmetry and helps us obtain a maximizer
after suitable displacements. We then ask what happens to the norm
when we perturb this maximizer. For each centered input, we show that
all off-diagonal entries in the number basis vanish. Increasing the
occupation of any one mode by one multiplies a diagonal entry by a
factor that depends only on the input. Thus each input is proportional
to a product of identical thermal states.

Section~\ref{sec:03-crossing} reduces the problem to two cases for a
beam splitter, according to the orders. We prove existence in
Section~\ref{sec:04-attainment} and derive a
criterion for thermal optimality in Section~\ref{sec:05-variations}.
At the end of that section we state the operator inequality needed
to apply the criterion. Taking this inequality for granted, we prove
the sharp quantum Young inequality in Section~\ref{sec:10-young}
and both entropy photon-number inequalities in Section~\ref{sec:epni}.
In particular, we remove the noise on each fixed input pair without
taking a limit of maximizers. Sections~\ref{sec:06-low}--\ref{sec:09-receiver}
then prove the operator inequality in the two cases identified in
Section~\ref{subsec:case-split}.

\section{Duality and reduction to two passive cases}\label{sec:03-crossing}

We want to deduce the amplifier bound from the beam-splitter bound.
To exchange an input with the output, we first express the output norm
as a supremum over test operators. For $1<p,r<\infty$, $1\le q<\infty$ and
$X_1,X_2,X_3\in S^1(\Fock)$, put
\begin{equation}\label{eq:notation-trilinear}
 \Lambda_t(X_1,X_2,X_3)=\Tr[X_3\Phi_t(X_1,X_2)],\qquad
 (s_1,s_2,s_3)=(p,q,r').
\end{equation}
Since $r'<\infty$, the finite-rank tests are dense in $S^{r'}$
and belong to $S^1$. We may therefore restrict trace duality
(Section~\ref{subsec:schatten}) to trace-class tests and obtain
\[
 C_{n,t}=\sup_{\substack{X_i\in S^1(\Fock)\\ \|X_i\|_{s_i}=1}}
             |\Lambda_t(X_1,X_2,X_3)|,\qquad
 \sum_{i=1}^3\frac1{s_i}=2+\delta .
\]
The inputs $X_1,X_2$ act on systems $1,2$, respectively, and the test
$X_3$ acts on the retained output, system~$3$.

We first see how the exchange works for classical convolution.
For Schwartz functions $f_1,f_2,f_3$ on $\mathbb R^m$, put
$\check f_2(y)=f_2(-y)$. By Fubini's theorem,
\[
 \begin{aligned}
 \int f_3(z)(f_1*f_2)(z)\,dz
 &=\iint f_1(x)f_2(y)f_3(x+y)\,dy\,dx\\
 &=\int f_1(x)(f_3*\check f_2)(x)\,dx .
 \end{aligned}
\]
Thus exchanging $f_1$ and $f_3$ reflects $f_2$.
For the amplifier this exchange turns the convolution into a beam
splitter. The second input undergoes a transpose and a reflection.
We keep track of the noise variance under this exchange.
For the channel adjoint identity with a one-mode environment state
at zero noise, see Jabbour and Cerf~\cite[Theorem~5, Eq.~(28)]{jabbour2019}.

\subsection{Exchanging the first input with the output test}\label{subsec:exchange}
\begin{proposition}\label{prop:cross}
For $n\ge1$, $\lambda>1$, $t\ge0$, $1<p,r<\infty$, and
$1\le q<\infty$, we have the identities in $[0,\infty]$
\begin{align*}
 C_{n,t}(p,q,r,\lambda)
   &=\lambda^{-n}C_{n,t/\lambda}(r',q,p',1/\lambda),\\
 G_t(p,q,r,\lambda)
   &=\lambda^{-1}G_{t/\lambda}(r',q,p',1/\lambda).
\end{align*}
\end{proposition}

\begin{proof}
We want to remove the dilation $\sqrt\lambda$ from the first
characteristic function in~\eqref{eq:crossing-char}. We first account
for the conjugation in the argument of the second one.

Set $w=1/\lambda$. On $\Fock$ let $(Jf)(x)=\overline{f(x)}$ and
$(\Pi f)(x)=f(-x)$. Since the Hermite functions are real and have
parity $(-1)^k$ in degree $k$, $J$ conjugates the number coefficients
and $\Pi=(-1)^N$. For $Y\in\mathcal B(\Fock)$ put
$Y^{\mathsf T}=JY^*J$ and $\Theta Y=\Pi Y^{\mathsf T}\Pi$.
Thus $\Theta$ transposes in the number basis and then reflects.
Both operations preserve $\Fcore$ and the singular values of compact
operators, hence every Schatten norm. Moreover, $\Theta^2Y=Y$.
The displacement formula gives
$JD(\mathbf q,\mathbf p)J=D(\mathbf q,-\mathbf p)$ and $\Pi D(\mathbf q,\mathbf p)\Pi=D(-\mathbf q,-\mathbf p)$. Hence
$D(z)^{\mathsf T}=D(-\bar z)$. For $Y\in S^1$ and bounded $B$,
$\Tr(Y^{\mathsf T}B)=\Tr(YB^{\mathsf T})$ by finite-rank approximation.
It follows that
\[
 \chi_{\Theta Y}(z)=\Tr\big[Y(\Pi D(z)\Pi)^{\mathsf T}\big]
 =\Tr\big[Y D(\bar z)\big]=\chi_Y(\bar z).
\]

For $X,Y,H\in\Fcore$ we use \eqref{eq:crossing-pairing} and set
$u=-\sqrt{\lambda}\,z$. Since $d^{2n}z=\lambda^{-n}d^{2n}u$, we get
\begin{align}
 \Tr\bigl(H\Phi_{t,\lambda}(X,Y)\bigr)
 &=\lambda^{-n}\int_{\mathbb C^n}\chi_X(-u)
      \chi_H(\sqrt w\,u)\chi_{\Theta Y}(\sqrt{1-w}\,u)
      e^{-(t/\lambda)|u|^2}\,\frac{d^{2n}u}{\pi^n}\notag\\
 &=\lambda^{-n}\Tr\bigl(X\Phi_{t/\lambda,w}(H,\Theta Y)\bigr).
 \label{eq:crossing-trilinear}
\end{align}
The second line follows by the passive formula in
\eqref{eq:crossing-char} and another application of
\eqref{eq:crossing-pairing}.
For $Z\in S^1$ and $1<s<\infty$,~\eqref{eq:notation-compress}
and trace duality (Section~\ref{subsec:schatten}) give
$\|Z\|_s=\sup\{|\Tr(HZ)|:H\in\Fcore,\ \|H\|_{s'}=1\}$.
Thus we can take the supremum in the dual formula for $C_{n,t}$
over finite Hermite matrices, also when $q=1$. In this class, the map
$(X,Y,H)\mapsto(H,\Theta Y,X)$ takes triples with unit norms in
orders $(p,q,r')$ bijectively onto triples with unit norms in
orders $(r',q,p)$.
Taking the supremum in~\eqref{eq:crossing-trilinear} proves the
first identity.

We must also check that the same exchange preserves the restriction
to thermal states. For two one-mode thermal states with means $U,K\ge0$, the geometric
series gives $\Tr(\tau_U\tau_K)=1/(1+U+K)$. For $1<s<\infty$ we claim that
\begin{equation}\label{eq:crossing-thermal-test}
 \frac1{h_s(U)}=\sup_{K\ge0}\frac{h_{s'}(K)}{1+U+K}.
\end{equation}
For every $K\ge0$, the formula for $\Tr(\tau_U\tau_K)$ and Schatten
H\"older (Section~\ref{subsec:schatten}) give
\[
 \frac{h_{s'}(K)}{1+U+K}
 =\frac{\Tr(\tau_U\tau_K)}{\|\tau_K\|_{s'}}
 \le\|\tau_U\|_s=\frac1{h_s(U)} .
\]
For the reverse inequality, choose $K$ so that
$\zeta(K)=\zeta(U)^{s-1}$. The geometric eigenvalues give
\[
 \frac{\tau_K}{\|\tau_K\|_{s'}}
 =\frac{\tau_U^{s-1}}{\|\tau_U^{s-1}\|_{s'}} .
\]
Thus the normalized thermal test is the positive norming test for
$\tau_U$, and we obtain
\[
 \frac{h_{s'}(K)}{1+U+K}
 =\frac{\Tr\tau_U^s}{\|\tau_U\|_s^{s-1}}=\|\tau_U\|_s .
\]
This calculation includes $U=K=0$.

For $\lambda>1$, the denominator of $G_t$ in~\eqref{eq:notation-constants}
is $h_r(U)$ with $U=t+\lambda E+(\lambda-1)(1+F)$. Apply \eqref{eq:crossing-thermal-test}
with $s=r$, factor $\lambda$ from $1+U+K$, and finally apply the same
identity with $s=p'$. We obtain
\begin{align*}
 G_t(p,q,r,\lambda)
 &=\lambda^{-1}\sup_{E,F,K\ge0}
   \frac{h_p(E)h_q(F)h_{r'}(K)}
        {1+t/\lambda+wK+(1-w)F+E}\\
 &=\lambda^{-1}\sup_{F,K\ge0}
   \frac{h_{r'}(K)h_q(F)}{h_{p'}(t/\lambda+wK+(1-w)F)}
 =\lambda^{-1}G_{t/\lambda}(r',q,p',w).\qedhere
\end{align*}
\end{proof}

\subsection{The two cases}\label{subsec:case-split}

For now assume $1<p,q,r<\infty$, $\delta>0$ and $t>0$. If $\lambda>1$,
Proposition~\ref{prop:cross} gives a common factor $\lambda^{-n}$
for $C_{n,t}$ and $G_t^n$. The value of $\delta$ is unchanged since
\[
 \frac{1}{r'}+\frac1q-1-\frac{1}{p'}
 =\frac1p+\frac1q-1-\frac1r=\delta .
\]
For the nondegenerate gains in our theorems it therefore suffices
to prove the sharp identity for $0<\lambda<1$.

The relevant orders are those of the three arguments in
\eqref{eq:notation-trilinear}. For any permutation $(i,j,k)$ of
$(1,2,3)$ we have
\begin{equation}\label{eq:pair-orders}
 \frac1{s_i}+\frac1{s_j}=2+\delta-\frac1{s_k}>1 .
\end{equation}
Two orders cannot both be at least two. This leaves precisely two cases.
\begin{enumerate}[label=\textup{(\Roman*)},leftmargin=2.8em]
 \item All three orders are at most two, equivalently $p,q\le2\le r$.
 \item Exactly one order exceeds two. It is the test order $r'$ if
       $r<2$, and an input order if $r>2$.
\end{enumerate}
In Case~II we may assume the large order is $r'$ or $p$.
Indeed, for $X,Y\in S^1(\Fock)$,
\eqref{eq:crossing-char} and~\eqref{eq:crossing-pairing} give
\[
 \Phi_{t,\lambda}(X,Y)=\Phi_{t,1-\lambda}(Y,X)\qquad(0<\lambda<1).
\]
This exchange preserves the thermal quotient after we interchange
the means and the two input orders. The two cases share the same
existence argument. We can therefore postpone the distinction until
we study optimality.

\section{Existence and regularity of optimizers}\label{sec:04-attainment}

We consider the three arguments of~\eqref{eq:notation-trilinear} in
the order $(s_1,s_2,s_3)=(p,q,r')$. We seek a triple attaining
the supremum in Section~\ref{sec:03-crossing}. Once we prove boundedness, we use
$\Lambda_t$ also for its continuous extension to
$S^{s_1}\times S^{s_2}\times S^{s_3}$. A \emph{positive unit triple}
consists of $X_i\in S^{s_i}(\mathcal H_{(i)})$ with $X_i\ge0$ and
$\|X_i\|_{s_i}=1$ for $i=1,2,3$. We call the triple maximizing if
$\Lambda_t(X_1,X_2,X_3)=C_{n,t}$, faithful if every $X_i$ has trivial
kernel, and centered if the two input states $X_1^{s_1}$ and
$X_2^{s_2}$ are centered. The normalization gives $\Tr X_i^{s_i}=1$.
Under the hypotheses of Theorem~\ref{thm:attain} below,
we will also prove that $\Tr X_i<\infty$ for every such maximizer.

Throughout this section we consider a beam splitter, $0<\lambda<1$.
The preliminary estimates allow $t=0$. For existence and regularity
we assume $t>0$.
For $i=1,2,3$, write $N_i$ for the number operator on system~$i$. In addition to $c_1=\sqrt\lambda$ and
$c_2=\sqrt{1-\lambda}$ we put $c_3=b_3=1$, so $b_i=c_i^2$
for $i=1,2,3$.
Displacing the inputs by $\gamma_1,\gamma_2$ displaces the output by
$c_1\gamma_1+c_2\gamma_2$. Accordingly, we call a triple of
displacements $\gamma\in(\mathbb C^n)^3$ \emph{compatible} if
$\gamma_3=c_1\gamma_1+c_2\gamma_2$.

\begin{theorem}[Existence and number moments]\label{thm:attain}
Suppose $0<\lambda<1$, $t>0$, $1<p,q,r<\infty$, and $\delta>0$.
Then $0<C_{n,t}<\infty$ and there exists a positive unit triple
$(X_1,X_2,X_3)$ with $\Lambda_t(X_1,X_2,X_3)=C_{n,t}$.
Every such maximizer is faithful. With the other two entries fixed,
$X_i$ maximizes $|\Lambda_t|$ over the closed unit ball of $S^{s_i}$.
For every compatible displacement $\gamma$, including $\gamma=0$, we have
\[
 \Tr\!\left[(\alpha_{\gamma_i}(X_i))^v(I+N_i)^m\right]<\infty
 \qquad(i=1,2,3,\ v>0,\ m\in\mathbb N_0).
\]
Here the trace with $V=(\alpha_{\gamma_i}(X_i))^v$ means the
sum of $(1+|\nu|_1)^m\langle\nu|V|\nu\rangle$ over all
$\nu\in\mathbb N_0^n$, a special case of the positive form trace
in Section~\ref{subsec:attainment-responses}.
There is a compatible $\gamma$ such that the two input states
$(\alpha_{\gamma_i}(X_i))^{s_i}$ are centered, in the sense that
\[
 \Tr\!\left[a_k(\alpha_{\gamma_i}(X_i))^{s_i}\right]=0
 \qquad (i=1,2,\ 1\le k\le n).
\]
The operators in these last traces are trace class.
\end{theorem}

\paragraph{Plan of the proof.}
A maximizing sequence may drift arbitrarily far in phase space.
Indeed, compatible displacements preserve the three norms by unitary
invariance (Section~\ref{subsec:schatten}) and the value of the form
by~\eqref{eq:attainment-covariance} below. We are free to undo this
motion. Can we then extract a convergent subsequence?

Following Lions~\cite[Secs.~I.2--I.3, Lem.~I.1]{Lions84}, we have to
rule out two further possibilities. A sequence may spread out so much
that every choice of displacements gives weak limit zero. It may also
split into several pieces moving apart. We show that Gaussian noise
rules out the first possibility and that splitting would strictly
decrease the value of the form when $\delta>0$.

We first prove that the supremum is finite and that we can restrict
attention to positive operators. We then prove compactness up to
displacements. Once we have a maximizer, we use its defining equations
to establish the moment bounds needed in Section~\ref{sec:05-variations}.

\subsection{Fixing two arguments of the trilinear form}\label{subsec:attainment-responses}

How large can $\Lambda_t$ be when two of its arguments are fixed?
For $V_1,V_2,V_3\in S^1$ with $V_1,V_2$ fixed, we have
\[
 \Lambda_t(V_1,V_2,V_3)=\Tr[V_3\Phi_t(V_1,V_2)].
\]
Thus $\Phi_t(V_1,V_2)$ multiplies the free argument $V_3$ inside
the trace. We seek the corresponding operator when the free argument
is $V_1$ or $V_2$. In these preliminary estimates we allow $t=0$.

\begin{definition}\label{def:attainment-responses}
Fix $t\ge0$ and a permutation $(i,j,k)$ of $(1,2,3)$. For arguments
in the domain of $\Lambda_t$, initially $S^1\times S^1\times S^1$,
the \emph{response} $R_{i,t}^{jk}(X,Z)$, when it exists, is the
bounded operator on system $i$ determined by
\[
 \Tr[T R_{i,t}^{jk}(X,Z)]=\Lambda_t(V_1,V_2,V_3),
 \qquad (V_i,V_j,V_k)=(T,X,Z),\quad T\in\Fcore.
\]
\end{definition}

The number-basis matrix units belong to $\Fcore$, so these identities
determine every matrix entry of the response. For $X,Z\in S^1$
the response exists by trace duality, since the absolute value of
the form is at most $\|T\|_1\|X\|_1\|Z\|_1$ by contractivity
of the joint channel. Hermite compression then gives the identity
for every $T\in S^1$. For example,
$R_{2,t}^{13}(X,Z)$ acts on input~$2$ and satisfies
$\Tr[T R_{2,t}^{13}(X,Z)]=\Tr[Z\Phi_t(X,T)]$.
When we fix a state on one input, let $\mathcal C$ denote the resulting
channel on the other. Its trace adjoint is the map on bounded operators
characterized by~\cite[Eq.~(26)]{DPTGA18}
\[
 \Tr[\mathcal C^*(Z)T]=\Tr[Z\mathcal C(T)]
 \qquad(T\in S^1,\ Z\in\mathcal B(\Fock)).
\]
Thus for $Z\in S^1$ the response on the free input is $\mathcal C^*(Z)$.

We shall take traces of positive operators against unbounded
observables, as in the moment bound of Theorem~\ref{thm:attain}.
For bounded $V\ge0$ and positive self-adjoint $W$ on a common Hilbert
space $\mathcal H$, define the positive form trace in either order by
\[
 \Tr(VW)=\Tr(WV):=\lim_{M\uparrow\infty}\Tr[V^{1/2}\min(W,MI)V^{1/2}]
       \in[0,\infty].
\]
Here $\min(W,MI)$ is defined by the spectral calculus, and each trace on
the right is the possibly infinite sum of the diagonal entries of a
positive bounded operator in any orthonormal basis. If the
limit is finite, take any unit vector as the first vector of an
orthonormal basis. Its term stays bounded as $M\to\infty$, so
$V^{1/2}\mathcal H\subset\operatorname{Dom}(W^{1/2})$.
Monotone convergence over the basis gives
$\Tr(VW)=\|W^{1/2}V^{1/2}\|_2^2$~\cite[Thm.~2.2 and Prop.~2.11]{GL25}.

For $W=(I+N_i)^m$, expand the truncated trace in the Hermite basis.
The squared moduli in row $\nu$ of $V^{1/2}$ sum to $\langle\nu|V|\nu\rangle$.
Tonelli's theorem and monotone convergence therefore give
\[
 \Tr[V(I+N_i)^m]
 =\sum_{\nu\in\mathbb N_0^n}(1+|\nu|_1)^m\langle\nu|V|\nu\rangle
 \qquad (0\le V\in\mathcal B(\Fock),\ m\in\mathbb N_0).
\]

The following identities allow us to choose where to apply a displacement
or add noise. By the Weyl identity~\eqref{eq:notation-optical-weyl} and
displacement covariance of $\mathcal N_t$, for compatible $\gamma$ and
trace-class $V_1,V_2,V_3$ we obtain
\begin{align}
 \Phi_t(\alpha_{\gamma_1}V_1,\alpha_{\gamma_2}V_2)
  &=\alpha_{\gamma_3}\Phi_t(V_1,V_2),\notag\\
 \Lambda_t(\alpha_{\gamma_1}V_1,\alpha_{\gamma_2}V_2,\alpha_{\gamma_3}V_3)
  &=\Lambda_t(V_1,V_2,V_3).
 \label{eq:attainment-covariance}
\end{align}
The second identity uses
$\Tr[(\alpha_z T)Z]=\Tr[T\alpha_{-z}Z]$, so the displacement of
the test cancels that of the output. We obtain the same value of
$\Lambda_t(V_1,V_2,V_3)$ by evaluating
$\Lambda_0$ after replacing any one argument $V_i$ by
$\mathcal N_{t/c_i^2}(V_i)$. For $i=3$ this follows from the
symmetry of $\mathsf P_t$. For
$i=1,2$ we apply the first line at $t=0$ with $\gamma_i=z/c_i$,
$\gamma_{3-i}=0$ and $\gamma_3=z$. The displacement on the discarded
output cancels under the partial trace. Averaging over
$z=(\mathbf q+i\mathbf p)/\sqrt2$ with $(\mathbf q,\mathbf p)\sim\mathsf P_t$ gives the variance $t/c_i^2$
in argument $i$.

We first need the trace of each response. The same computation
also gives its position and momentum distributions. We record them
here for use in the proof of the moment bounds.

For nonzero $0\le V\in S^1$ and self-adjoint $Z$ on the same space,
write $\mu_{V,Z}(\Omega)=\Tr[V\mathbf1_\Omega(Z)]/\Tr V$ for the probability
that a measurement of $Z$ in the state $V/\Tr V$ lies in a Borel set
$\Omega\subset\mathbb R$. Here $\mathbf1_\Omega(Z)$ is the spectral
projection of $Z$ on $\Omega$. Fix a quadrature
$L\in\{Q_\ell,P_\ell:1\le\ell\le n\}$ and write $L_i$ for its copy
on system $i$.
The output quadrature is the sum of the two scaled input quadratures
up to Gaussian noise. To express the same relation with any of the
three quadratures on the left, put
$(\varepsilon_1,\varepsilon_2,\varepsilon_3)=(1,1,-1)$ and
$\kappa_i=c_i^{-2n}$. We write $\mathsf N(0,t)$ for the centered
real Gaussian law of variance $t$, with $\mathsf N(0,0)=\delta_0$.

\begin{lemma}[Trace and quadrature distributions]\label{lem:attainment-marginals}
Let $t\ge0$, let $(i,j,k)$ be a permutation of $(1,2,3)$, and let
$V_j,V_k$ be nonzero positive trace-class operators on systems $j,k$.
Then $R=R_{i,t}^{jk}(V_j,V_k)\ge0$ is trace class and
$\Tr R=\kappa_i\Tr V_j\Tr V_k$. If $\mathsf X_j,\mathsf X_k,\xi$
are independent with $\mathsf X_h\sim\mu_{V_h,c_h L_h}$ for $h=j,k$
and $\xi\sim\mathsf N(0,t)$, then
\[
 \mu_{R,c_i L_i}
 =\operatorname{Law}\big[-\varepsilon_i(\varepsilon_j\mathsf X_j+
                         \varepsilon_k\mathsf X_k)+\xi\big].
\]
\end{lemma}

\begin{proof}
For $i=3$, trace preservation gives $\Tr R=\Tr V_1\Tr V_2$.
The two input quadratures commute.
We apply the bounded Weyl identity \eqref{eq:notation-optical-weyl}
and average over the Gaussian displacement. For $v\in\mathbb R$ we obtain
\[
 \int e^{ivx}\,d\mu_{R,L_3}(x)
 =e^{-tv^2/2}\prod_{h=1}^2\frac{\Tr(V_h e^{ivc_hL_h})}{\Tr V_h}.
\]
Uniqueness of characteristic functions gives the asserted law.

For $i\in\{1,2\}$ the trace of the response is less immediate.
We first take $t=0$ and
$V_{3-i}=|f\rangle\langle f|$, $V_3=|g\rangle\langle g|$ for unit
vectors $f,g\in L^2(\mathbb R^n)$. We write the response as $K^*K$
and compute the Hilbert--Schmidt norm of $K$.
Put $a=c_i$ and $b=c_{3-i}$.
Order the inputs as $(i,3-i)$. In the position representation choose the
optical unitary $U$ with retained and discarded rows $(a,b)$ and $(-b,a)$.
Changing the sign of the discarded row applies parity to the output
that we trace out, so it leaves the retained state unchanged. For retained and discarded
coordinates $z,y\in\mathbb R^n$, respectively, $U$ acts on
$\psi\in L^2(\mathbb R^{2n})$ by $(U\psi)(z,y)=\psi(az-by,bz+ay)$.
Taking $V_i=T=|w\rangle\langle w|$ for $w\in L^2(\mathbb R^n)$, we get
\[
 \begin{aligned}
 \Lambda_0(V_1,V_2,V_3)
 &=\int_{\mathbb R^n}\left|\int_{\mathbb R^n}
   \overline{g(z)}\,w(az-by)f(bz+ay)\,dz\right|^2 dy\\
 &=\|Kw\|_{L^2}^2=\Tr[TK^*K],
 \end{aligned}
\]
where we used $x=az-by$, so $dz=a^{-n}dx$ and $bz+ay=(bx+y)/a$.
The resulting operator $K$ from input $i$ to the discarded output has kernel
\[
 K(y,x)=a^{-n}\overline{g((x+by)/a)}\,f((bx+y)/a).
\]
To compute its Hilbert--Schmidt norm, put
$(z,h)=((x+by)/a,(bx+y)/a)$. Then $ax=z-bh$ and $dz\,dh=dx\,dy$
since $1-b^2=a^2$. In particular, the kernel has squared integral
$a^{-2n}$. Thus $K\in S^2$ and $\Tr K^*K=a^{-2n}$.
Polarizing the identity in $w$ gives the trace formula for
$T=|w\rangle\langle v|$ and hence for every finite Hermite test.
Thus $K^*K$ is the response in Definition~\ref{def:attainment-responses}.

To recover the position law, take a bounded nonnegative Borel
function $\varphi$ on $\mathbb R^n$. On input $i$, $\varphi(aQ)$
acts by multiplication by $\varphi(ax)$, with $Q=(Q_1,\ldots,Q_n)$
as in Section~\ref{sec:02-notation}. Parseval's identity in the input variable
and the Hilbert--Schmidt trace formula~\cite[Prop.~2.11 and Thm.~2.14]{GL25}
give
\[
 \begin{aligned}
 \Tr[\varphi(aQ)K^*K]
 &=\|K\varphi(aQ)^{1/2}\|_2^2\\
 &=a^{-2n}\int_{\mathbb R^{2n}}\varphi(z-bh)|g(z)|^2|f(h)|^2\,dz\,dh .
 \end{aligned}
\]
Taking $\varphi$ to depend on a single coordinate gives the asserted
position law. Use the unitary Fourier transform with kernel
$(2\pi)^{-n/2}e^{-ix\cdot\xi}$, so $P_\ell$ becomes multiplication
by $\xi_\ell$. Its tensor square commutes with the orthogonal change
of variables defining $U$. In the
momentum representation we replace $w,f,g$ by their Fourier transforms
before computing the kernel. This gives the same law for momentum.

For general positive trace-class $V_{3-i},V_3$, expand both operators
in their spectral decompositions. The response to each pair of unit
rank-one projections has trace norm $a^{-2n}$ by the preceding calculation.
The sum of the weighted trace norms is therefore
$a^{-2n}\Tr V_{3-i}\Tr V_3$. The series converges in $S^1$ by
completeness~\cite[Prop.~2.12]{GL25}. Its sum equals $R$ by testing on
$\Fcore$ and using trace-norm continuity of $\Lambda_0$.
For every bounded Borel function
$\varphi$ on $\mathbb R$, the operator $\varphi(c_iL_i)$ is bounded,
so we may compute $\Tr[\varphi(c_iL_i)R]$ term by term. Dividing by
$\Tr R$, we obtain for $i=1,2$ at $t=0$
\[
 \int_{\mathbb R}\varphi(x)\,d\mu_{R,c_iL_i}(x)
 =\frac{\Tr[\varphi(c_iL_i)R]}{\Tr R}
 =\mathbb E\!\left[\varphi(\mathsf X_3-\mathsf X_{3-i})\right].
\]
By the noise identity following~\eqref{eq:attainment-covariance}
and symmetry of the Gaussian law, we have
$R_{i,t}^{jk}(V_j,V_k)=\mathcal N_{t/c_i^2}R_{i,0}^{jk}(V_j,V_k)$.
The added noise in $c_iL_i$ has variance $c_i^2(t/c_i^2)=t$.
\end{proof}

\subsection{A preliminary norm bound and reduction to positive triples}

The trace formula in Lemma~\ref{lem:attainment-marginals} controls
the sum over any one of the three eigenvector indices in a positive
triple. We can combine these three bounds by scalar H\"older.
The resulting estimate will suffice for taking limits, even though
its constant need not be sharp.

\begin{lemma}[A preliminary Schatten bound]\label{lem:attainment-bounds}
For $t\ge0$, let $0\le u_i\le1$ satisfy $\sum_i u_i\ge2$, with
$1/0=\infty$. Then for $V_i\in\Fcore$ we have
\begin{equation}\label{eq:attainment-coarse}
 |\Lambda_t(V_1,V_2,V_3)|
 \le \prod_{i=1}^3\kappa_i^{1-u_i}\|V_i\|_{1/u_i}.
\end{equation}
In particular, for $1<p,q,r<\infty$ and $\delta\ge0$, the form
extends continuously to the three Schatten spaces of orders $s_i$.
Its norm is $C_{n,t}\in(0,\infty)$ and equals the supremum of
$\Lambda_t$ over positive unit triples.
\end{lemma}

\begin{proof}
For $V_i\ge0$ we take spectral decompositions
$V_i=\sum_{a_i} x_{i,a_i}E_{i,a_i}$, where $a_i$ indexes its positive
eigenvalues with multiplicity and the $E_{i,a_i}$ are mutually
orthogonal rank-one projections. Put
$\nu(a_1,a_2,a_3)=\Lambda_t(E_{1,a_1},E_{2,a_2},E_{3,a_3})$.
These weights are nonnegative. Since $\sum_{a_i}E_{i,a_i}\le I$,
summing over $a_i$ gives at most $\kappa_i$ by
Lemma~\ref{lem:attainment-marginals}. In particular,
each weight is at most $\kappa_3=1$. If $u_i=0$, each remaining
$u_j$ equals one. Summing over $a_i$ and using
$x_{i,a_i}\le\|V_i\|_\infty$ gives the claim in that case.

If some $V_i=0$ the estimate is immediate. Otherwise suppose each
$u_i>0$ and normalize $\|V_i\|_{1/u_i}=1$.
Write $y_i=x_{i,a_i}^{1/u_i}$, so $\sum_{a_i}y_i=1$.
With respect to $\nu$, the integral of each pairwise product
$\prod_{j\ne i}y_j$ is at most $\kappa_i$, and that of the triple
product $\prod_j y_j$ is at most one. We want to express the
integrand $\prod_i y_i^{u_i}$ as a weighted geometric mean of
these four products. The factor missing $y_i$ must receive weight
$\pi_i=1-u_i$. This leaves $\pi_0=\sum_i u_i-2\ge0$ for the triple
product. Since $\pi_0+\sum_{j\ne i}\pi_j=u_i$, we obtain
\[
 \prod_i x_{i,a_i}=
 \left(\prod_i y_i\right)^{\pi_0}
 \prod_i\left(\prod_{j\ne i}y_j\right)^{\pi_i}.
\]
Omitting zero weights and applying H\"older on $\nu$, we obtain
\eqref{eq:attainment-coarse} for positive inputs.

We now reduce the norm estimate for arbitrary inputs to the positive
case without changing the constant. Put $X=V_1\otimes V_2$ and write
$X=U|X|$ for its polar decomposition. Then
$U|X|U^*=|X^*|=|V_1^*|\otimes|V_2^*|$.
The joint channel~\eqref{eq:notation-joint-channel} is completely
positive, since unitary conjugation, partial trace and Gaussian
averaging are completely positive. Applying it entrywise, we get
\[
 \begin{pmatrix}|X^*|&X\\X^*&|X|\end{pmatrix}
 =\binom{U}{I}|X|\begin{pmatrix}U^*&I\end{pmatrix}\ge0
 \quad\Longrightarrow\quad
 \begin{pmatrix}B&\Phi_t(V_1,V_2)\\\Phi_t(V_1,V_2)^*&D\end{pmatrix}\ge0,
\]
where $B=\Phi_t(|V_1^*|,|V_2^*|)$ and $D=\Phi_t(|V_1|,|V_2|)$.
The off-diagonal block has the form $B^{1/2}J_0 D^{1/2}$ with
$\|J_0\|_\infty\le1$ by positive block factorization
\cite[Theorem~5.11]{moslehian2019}. Indeed positivity bounds its matrix element at
$\varphi,\psi\in\Fock$ by $\|B^{1/2}\varphi\|\,\|D^{1/2}\psi\|$, which defines
$J_0:\overline{\operatorname{ran}D^{1/2}}\to\overline{\operatorname{ran}B^{1/2}}$.
Extend $J_0$ by zero on $\ker D$. For $1\le a<\infty$ we now use the ideal property and Schatten H\"older
with orders $2a,2a$~\cite[Rem.~2.10 and Thm.~2.17]{GL25}.
For $a=\infty$ we use submultiplicativity of the operator norm.
In both cases we obtain
\[
 \|\Phi_t(V_1,V_2)\|_a
 \le\|\Phi_t(|V_1^*|,|V_2^*|)\|_a^{1/2}
     \|\Phi_t(|V_1|,|V_2|)\|_a^{1/2}.
\]
For a positive output $Y\in S^1$ and $1\le a\le\infty$, trace duality
(Section~\ref{subsec:schatten}) and finite Hermite approximation give
\[
 \|Y\|_a=\sup_{\substack{H\in\Fcore,\ H\ge0\\\|H\|_{a'}\le1}}
                  \Tr[HY],\qquad \frac1a+\frac1{a'}=1.
\]
Indeed, for $Y\ne0$ and $1<a<\infty$, we compress
$Y^{a-1}/\|Y\|_a^{a-1}$ as in~\eqref{eq:notation-compress} in $S^{a'}$.
At $a=1$ we use $\Tr[\Pi_{\le m}Y]\to\Tr Y$. At $a=\infty$ we take
the supremum of $\langle f,Yf\rangle$ over unit vectors in the finite
Hermite span.

Take $1/a=1-u_3$, so that $a'=1/u_3$. We apply the positive estimate
to both factors in the block bound above. By Schatten H\"older,
\[
 \begin{aligned}
 |\Lambda_t(V_1,V_2,V_3)|
 &=|\Tr[V_3\Phi_t(V_1,V_2)]|\\
 &\le\|V_3\|_{1/u_3}\|\Phi_t(V_1,V_2)\|_a\\
 &\le\prod_{i=1}^3\kappa_i^{1-u_i}\|V_i\|_{1/u_i}.
 \end{aligned}
\]
This proves~\eqref{eq:attainment-coarse} for arbitrary complex
inputs, including $u_3=0,1$. Density gives the continuous extension
in the finite orders. Taking $a=r$ in the block estimate
and using $\||V_h^*|\|_{s_h}=\||V_h|\|_{s_h}=\|V_h\|_{s_h}$, $h=1,2$,
by Section~\ref{subsec:schatten}, we get the same supremum over
positive inputs as over complex inputs.
Using the positive norming test from Section~\ref{subsec:schatten},
we conclude that the norm of the form is $C_{n,t}$ and
positive unit triples give that supremum. The two vacuum inputs have
strictly positive vacuum overlap after Gaussian displacement, so $C_{n,t}>0$.
\end{proof}

Fix a state on one input. In~\eqref{eq:attainment-coarse}, take
$u_i=u_3=1/2$ for the variable input and the output test, and
$u_{3-i}=1$ for the fixed state. By density and duality
(Section~\ref{subsec:schatten}), the resulting channel extends to a
bounded map from $S^2$ to $S^2$ that preserves adjoints. By the
same bound and trace duality, the response to the fixed state and
an output test in $S^2$ also belongs to $S^2$. For example,
with a state $\rho$ fixed on the first input and $T,Z\in S^2$, we have
\[
 \Tr[Z^*\Phi_t(\rho,T)]
 =\overline{\Tr[Z\Phi_t(\rho,T^*)]}
 =\Tr[R_{2,t}^{13}(\rho,Z)^*T].
\]
The same computation applies with the inputs exchanged. By the
Hilbert--Schmidt inner product formula~\cite[Thm.~2.14]{GL25}, the
Hilbert--Schmidt adjoint is therefore given by the response. For
$T\in S^1$ and $Z\in S^2\subset\mathcal B(\Fock)$ the same response
satisfies the trace adjoint identity of Section~\ref{subsec:attainment-responses}.
All its matrix entries are thus those of $\mathcal C^*(Z)$.

Suppose $\delta\ge0$ and $1<p,q,r<\infty$. By duality in the third
argument the extended form defines $\Phi_t:S^p\times S^q\to S^r$.
For $1\le u<\infty$ and $Z\in S^u$, the map $z\mapsto\alpha_z Z$
is continuous in $S^u$. Indeed, strong continuity of $D(z)$ gives
this first on rank-one operators, and finite-rank approximation
and unitary invariance give the general case. Thus the displacement
integral defining $\mathcal N_a$ converges in $S^u$ for every $a\ge0$
and $\|\mathcal N_a Z\|_u\le\|Z\|_u$. It gives the unique continuous
extension from $S^1$. For $1<u<\infty$ and $T\in S^{u'}$,
cyclicity of the trace and symmetry of the displacement law give
\[
 \Tr[T\mathcal N_a Z]=\Tr[(\mathcal N_a T)Z].
\]
Indeed, $\Tr[T\alpha_z Z]=\Tr[(\alpha_{-z}T)Z]$, and both sides
are bounded by $\|T\|_{u'}\|Z\|_u$.
We apply~\eqref{eq:attainment-covariance} and the noise identity
following it to the Hermite compressions in~\eqref{eq:notation-compress}.
By Lemma~\ref{lem:attainment-bounds}, both identities for the form
pass to the limit on $S^{s_1}\times S^{s_2}\times S^{s_3}$, and the
identity for $\Phi_t$ passes to the limit in $S^r$.

\subsection{Profiles under phase-space displacements}\label{subsec:profiles}

We can now take a maximizing sequence of positive unit triples.
Consider just one of its three components, say $B_m\ge0$ with
$\|B_m\|_u=1$, $1<u<\infty$. How can we find a displacement that
keeps some of $B_m$ near the origin? We call a nonzero weak $S^u$
limit of a subsequence of $\alpha_{-z_m}B_m$, for some sequence
$z_m\in\mathbb C^n$, a \emph{profile}.
Here weak convergence $Y_m\rightharpoonup Y$ means
$\Tr(HY_m)\to\Tr(HY)$ for every $H\in S^{u'}$.
Every bounded sequence has a weakly convergent subsequence.
Indeed, $S^{u'}$ is separable by~\eqref{eq:notation-compress}.
Extract a diagonal subsequence on a countable dense set of tests.
The uniform norm bound extends the limit to a bounded functional
on $S^{u'}$, represented by an element of $S^u$ by trace duality
(Section~\ref{subsec:schatten}).

To detect a profile, consider the coherent-state diagonal of a
bounded operator $T$,
\[
 D_T(z)=\langle z|T|z\rangle
       =\langle\mathbf0|\alpha_{-z}(T)|\mathbf0\rangle,\qquad
 \|D_T\|_\infty=\sup_{z\in\mathbb C^n}|D_T(z)|.
\]
For phase-space integrals we use $d\mu(z)=\pi^{-n}d^{2n}z$.
For $T\ge0$, $D_T(z)=\|T^{1/2}|z\rangle\|^2$, so the density of
the coherent span implies that $D_T$ can vanish identically only
if $T=0$. If $D_{B_m}(z_m)\ge c>0$, every weak subsequential limit of
$\alpha_{-z_m}B_m$ has vacuum expectation at least $c$, so it is a
profile. A second profile may occur arbitrarily far from the first.
Translating one limit by a fixed displacement gives another profile
under this definition. We extract a family whose distinct centers
separate from each other and estimate the norm it carries.

Solimini and G\'erard developed decompositions into separated
profiles in Sobolev spaces~\cite[Thm.~2]{Solimini95},
\cite[Thm.~1.1]{Gerard98}. For time-frequency shifts of vectors,
see Nicola, Romero and Trapasso~\cite[Sec.~2.3]{NRT23}. Hong, Kwon
and Yoon~\cite[Thm.~3.1]{HKY19} decompose positive operators under
spatial translations with a kinetic energy bound. Here we have
both position and momentum displacements and only a Schatten norm bound.
For abstract profile decompositions in Banach spaces see
Solimini and Tintarev~\cite[Thm.~5.5]{ST16} and
Okumura~\cite[Thm.~2.1]{Okumura22}. We give a direct extraction
using only the coherent-state diagonal.

\begin{lemma}[Profiles and their norms]\label{lem:profiles}
Let $1<u<\infty$ and $B_m\ge0$ with $\|B_m\|_u\le1$.
After passing to a subsequence we obtain at most countably many
nonzero $T_a\ge0$ in $S^u$ and centers $z_{a,m}\in\mathbb C^n$ such that
\[
 \alpha_{-z_{a,m}} B_m\rightharpoonup T_a\ \text{in }S^u,\qquad
 |z_{a,m}-z_{b,m}|\longrightarrow\infty\quad(a\ne b).
\]
Put $S_{L,m}=\sum_{a\le L}\alpha_{z_{a,m}}T_a$ and
$R_{L,m}=B_m-S_{L,m}$, using all available terms when the list
has fewer than $L$ members. For each fixed $L$,
\begin{equation}\label{eq:attainment-mass}
 \lim_{m\to\infty}\|S_{L,m}\|_u^u
   =\sum_{a\le L}\|T_a\|_u^u\le1 .
\end{equation}
Moreover,
\[
 \lim_{L\to\infty}\limsup_{m\to\infty}\|D_{R_{L,m}}\|_\infty=0 .
\]
\end{lemma}

\begin{proof}
\emph{Displacements tending to infinity.}
For coherent vectors $v=|x\rangle$ and $w=|y\rangle$, the Weyl
relation and the coherent overlap give
$|\langle v,D(z)w\rangle|=e^{-|x-y-z|^2/2}\to0$ as $|z|\to\infty$.
By density and unitarity, this convergence holds for all $v,w$.
Testing first on rank-one operators and then using
finite-rank density in both $S^u$ and $S^{u'}$
(Section~\ref{subsec:schatten}) gives
\begin{equation}\label{eq:weyl-escape}
 \alpha_z T\rightharpoonup0 \quad (|z|\to\infty),\qquad T\in S^u .
\end{equation}
We will also use the following consequence of norm continuity.
If $Y_m\rightharpoonup0$ in $S^u$ and $w_m\to w$ in $\mathbb C^n$,
then $\alpha_{w_m}Y_m\rightharpoonup0$. Indeed, for each fixed
$H\in S^{u'}$ the tests $\alpha_{-w_m}H$ converge in norm to
$\alpha_{-w}H$ and the sequence $Y_m$ is bounded.

\emph{Choice of a new center.}
Start with $S_{0,m}=0$ and $R_{0,m}=B_m$. Suppose we have chosen $L$ separated
centers with the stated weak limits on the current subsequence.
For each $a\le L$,
\[
 \alpha_{-z_{a,m}}R_{L,m}
 =\alpha_{-z_{a,m}}B_m-T_a
  -\sum_{\substack{b\le L\\ b\ne a}}\alpha_{z_{b,m}-z_{a,m}}T_b
 \rightharpoonup0
\]
by~\eqref{eq:weyl-escape}. On this subsequence put
$\eta_L=\limsup_m\|D_{R_{L,m}}\|_\infty$, which is finite for
fixed $L$. If $\eta_L=0$, stop. Otherwise pass to a further subsequence
and choose $z_{L+1,m}$ such that
\[
 |D_{R_{L,m}}(z_{L+1,m})|\ge\eta_L/2 .
\]
We use the absolute value because $R_{L,m}$ need not be positive.
For each $a\le L$, the distance $|z_{L+1,m}-z_{a,m}|$ tends to infinity.
Otherwise along a subsequence the difference would converge in
$\mathbb C^n$. The preceding weak convergence would then give
$\alpha_{-z_{L+1,m}}R_{L,m}\rightharpoonup0$, contradicting the
vacuum expectation just chosen.

Take a weak limit $T_{L+1}$ of $\alpha_{-z_{L+1,m}}B_m$ along
a further subsequence. It is positive by testing on rank-one projections.
By separation and~\eqref{eq:weyl-escape}, the translated sum
$\alpha_{-z_{L+1,m}}S_{L,m}$ tends weakly to zero. Thus the
translated remainder has the same limit, and
\[
 \|T_{L+1}\|_u\ge\langle\mathbf0|T_{L+1}|\mathbf0\rangle
 \ge\eta_L/2 .
\]
If this process continues indefinitely, choose the $m$th term of a
diagonal subsequence from stage $m$, with original indices strictly
increasing. For each fixed $L$ the tail from stage $L$ onward lies
in that stage's subsequence. The weak limits and separation persist,
and the new
$\limsup_m\|D_{R_{L,m}}\|_\infty$ is at most $\eta_L$.
We show next that the norms of the profiles force $\eta_L\to0$.

\emph{The norm of separated translates.}
When their centers separate, finitely many translated operators
behave in Schatten norm like the blocks of a direct sum. More
precisely, for any fixed finite list $Y_a\in S^v$, $1<v<\infty$, we claim that
\[
 \lim_{m\to\infty}\Big\|\sum_{a\le L}\alpha_{z_{a,m}}Y_a\Big\|_v^v
 =\sum_{a\le L}\|Y_a\|_v^v .
\]
By~\eqref{eq:notation-compress} it suffices to consider operators
supported on a common finite-dimensional subspace $E$, since the
error in the norm of the sum is at most the sum of the $L$
approximation errors, uniformly in $m$. Define
$J_m:E^{\oplus L}\to\Fock$ by
$J_m((v_a)_a)=\sum_a D(z_{a,m})v_a$.
For $a\ne b$ the $(a,b)$ block of $J_m^*J_m$ is a scalar phase
times the compression of $D(z_{b,m}-z_{a,m})$ to $E$ by the Weyl
relation. Its entries tend to zero by separation, hence so does
its norm by finite dimensionality. Thus
$J_m^*J_m\to I$. For large $m$ the isometry $U_m=J_m(J_m^*J_m)^{-1/2}$
satisfies $\|J_m-U_m\|_\infty\to0$. With $Y=\bigoplus_aY_a$,
the ideal estimate of Section~\ref{subsec:schatten} gives
\[
 \big\|J_mYJ_m^*-U_mYU_m^*\big\|_v
 \le(\|J_m\|_\infty+1)\|J_m-U_m\|_\infty\|Y\|_v\to0 .
\]
The first operator is the sum in question. The second has the nonzero
singular values of the blocks, counted with multiplicity. Hence
$\|U_mYU_m^*\|_v^v=\sum_a\|Y_a\|_v^v$ by Section~\ref{subsec:schatten}.
This proves the claim.

Taking $Y_a=T_a$ proves the equality in~\eqref{eq:attainment-mass}.
We still need to compare this sum with the norm of $B_m$.
Weak convergence gives the bound $\|T_a\|_u\le1$ separately for
each $a$. To test all the profiles at once, we translate the dual
powers $T_a^{u-1}$ back to their original centers and add them.
Writing $M_L=\sum_{a\le L}\|T_a\|_u^u$, we obtain by weak convergence
and Schatten H\"older (Section~\ref{subsec:schatten})
\[
 \begin{aligned}
 M_L
 &=\lim_m\sum_{a\le L}\Tr\!\left[T_a^{u-1}\alpha_{-z_{a,m}}B_m\right]\\
 &\le\lim_m\Big\|\sum_{a\le L}\alpha_{z_{a,m}}(T_a^{u-1})\Big\|_{u'}
 =M_L^{1/u'} .
 \end{aligned}
\]
We used $(u-1)u'=u$. Thus $M_L\le1$ for every $L$. For an infinite
list we obtain $\eta_L\le2\|T_{L+1}\|_u\to0$. For a finite list the
last remainder already has vanishing diagonal in the limit by the
stopping rule. This proves the asserted iterated limit in both cases.
\end{proof}

In the scalar setting the Br\'ezis--Lieb lemma~\cite[Thm.~1]{BL83}
separates the $L^u$ mass of an almost everywhere limit from that of the
remainder. Lieb~\cite[Lem.~2.7]{Lieb83} used this splitting to recover
the full norm of a nonzero limit of a maximizing sequence under a
strict exponent gap. Here~\eqref{eq:attainment-mass} gives additivity
only among the separated profiles. For the possibly indefinite remainder
we need just its small diagonal and $\limsup_m\|R_{L,m}\|_u\le2$.

\subsection{Compactness from a single separated profile}\label{subsec:one-profile}

Lemma~\ref{lem:profiles} controls the coherent-state diagonal of
the remainder. We show that every maximizing sequence has a subsequence
converging up to displacement if the trilinear form is uniformly small whenever
one of its arguments has small diagonal and all three norms are bounded.
We then verify this condition for $\Lambda_t$.

Consider a continuous real trilinear form $\mathcal L$ on the
self-adjoint parts of $S^{s_1},S^{s_2},S^{s_3}$, with $1<s_i<\infty$.
Suppose $\mathcal L$ is nonnegative on positive triples and invariant
under compatible displacements. Assume that its supremum $M$ over
positive unit triples is strictly positive. To bound the contribution
of a remainder in argument $i$, we define for $h\ge0$
\[
 \omega_i(h)=\sup\left\{|\mathcal L(X_1,X_2,X_3)|:
 X_j=X_j^*,\ \|X_j\|_{s_j}\le1\ (1\le j\le3),\
 \|D_{X_i}\|_\infty\le h\right\}.
\]
Self-adjoint arguments are needed here because we subtract profiles.

\begin{proposition}[Compactness up to displacement]\label{prop:compact-form}
Suppose $\sum_i 1/s_i>2$ and $\omega_i(h)\to0$ as $h\downarrow0$
for every $i$. Then every maximizing sequence of positive unit triples
has a subsequence which, after compatible displacements, converges
in the three Schatten norms to a positive unit maximizer.
\end{proposition}

\begin{proof}
Let $(B_{1,m},B_{2,m},B_{3,m})$ be such a sequence. Apply
Lemma~\ref{lem:profiles} successively to the three arguments, using
a common subsequence. Write $T_{i,a},z_{i,a,m},S_{i,L,m},R_{i,L,m}$
for the resulting profiles, centers, partial sums and remainders.
For fixed $L$, \eqref{eq:attainment-mass} gives
$\limsup_m\|S_{i,L,m}\|_{s_i}\le1$ and hence
$\limsup_m\|R_{i,L,m}\|_{s_i}\le2$. All the operators have norm
at most three for large $m$.
Replacing one argument at a time, we obtain
\[
 \begin{aligned}
 &\big|\mathcal L(B_{1,m},B_{2,m},B_{3,m})
       -\mathcal L(S_{1,L,m},S_{2,L,m},S_{3,L,m})\big|\\
 &\hspace{25mm}\le 3^3\sum_{i=1}^3
       \omega_i\bigl(\|D_{R_{i,L,m}}\|_\infty/3\bigr).
 \end{aligned}
\]
Each term in the difference contains one remainder, and we divided
all three arguments by three. Given $h>0$, Lemma~\ref{lem:profiles}
makes all three diagonal norms smaller than $3h$ for sufficiently
large $L$ and then sufficiently large $m$ depending on $L$.
The bound is then at most $3^3\sum_i\omega_i(h)$, which tends to zero
as $h\downarrow0$.

\emph{Which triples of profiles contribute?}
Consider three profiles with indices $(a,b,c)$. We can move the
first two centers to the origin. Compatibility then fixes the
displacement of the third, leaving it at $-d_m$, where
\[
 d_m=c_1z_{1,a,m}+c_2z_{2,b,m}-z_{3,c,m}.
\]
Since there are only countably many triples, we can pass to one
subsequence on which each $d_m$ converges in $\mathbb C^n$ or
$|d_m|\to\infty$. By invariance we have
\[
 \mathcal L(\alpha_{z_{1,a,m}}T_{1,a},\alpha_{z_{2,b,m}}T_{2,b},
                      \alpha_{z_{3,c,m}}T_{3,c})
 =\mathcal L(T_{1,a},T_{2,b},\alpha_{-d_m}T_{3,c}).
\]
If $|d_m|\to\infty$, the right side tends to zero by
\eqref{eq:weyl-escape}, since the first two arguments are fixed.
Indeed, the resulting real functional $f$ on the self-adjoint part
of $S^{s_3}$ has the bounded complex-linear extension
$\widetilde f(A+iB)=f(A)+if(B)$ for self-adjoint $A,B$.
If $d_m\to d$, we call the triple \emph{matched}. Write $\mathcal M$
for the set of matched triples. By norm continuity the limit for
each such triple is $\mathcal L(T_{1,a},T_{2,b},\alpha_{-d}T_{3,c})$.
For each $i$, write $x_i=(x_{i,a})_a$ with $x_{i,a}=\|T_{i,a}\|_{s_i}$.
Then this limit is at most $M x_{1,a}x_{2,b}x_{3,c}$. Expanding the
finite sums, passing to the limit in $m$ and then increasing $L$, we get
\begin{equation}\label{eq:profile-matching}
 1\le\sum_{(a,b,c)\in\mathcal M}x_{1,a}x_{2,b}x_{3,c}.
\end{equation}
Here we divided by $M$ and used monotone convergence for the
nonnegative upper bounds.

\emph{Why is there only one profile in each extracted family?}
Any two indices in a matched triple determine the third.
For instance, if $(a,b,c)$ and $(a,b,c')$ are matched, then
$z_{3,c,m}-z_{3,c',m}$ stays bounded, so $c=c'$ by separation.
The other two assertions follow in the same way since $c_1,c_2>0$.

We can now bound the sum in~\eqref{eq:profile-matching} as in the
proof of discrete Young's inequality. Since each pair occurs at
most once, we want to apply H\"older to products involving just two
of the three sequences. For the usual factorization into pairwise products,
the reciprocal orders must sum to two. Our reciprocal orders sum to \emph{more} than
two, so we can increase all three orders strictly. Set
\[
 k_i=\tfrac12\Big(\sum_{j=1}^3s_j^{-1}\Big)s_i>s_i,\qquad
 \pi_i=1-1/k_i .
\]
Then $\sum_i1/k_i=2$ and $\sum_i\pi_i=1$.
For $(a_1,a_2,a_3)\in\mathcal M$, each $x_{j,a_j}$ appears
in two factors below, with total exponent $k_j\sum_{i\ne j}\pi_i=1$.
We therefore obtain
\[
 \begin{aligned}
 \sum_{\mathcal M}\prod_i x_{i,a_i}
 &=\sum_{\mathcal M}\prod_i
       \Big(\prod_{j\ne i} x_{j,a_j}^{k_j}\Big)^{\pi_i}\\
 &\le\prod_i\Big(\sum_{\mathcal M}\prod_{j\ne i} x_{j,a_j}^{k_j}\Big)^{\pi_i}
 \le\prod_i\|x_i\|_{\ell^{k_i}}
 \le\prod_i\|x_i\|_{\ell^{s_i}}\le1 .
 \end{aligned}
\]
The first inequality is H\"older's inequality. In the second, each
pair of indices occurs at most once, so we can sum over all pairs.
The last two inequalities use $k_i>s_i$ and~\eqref{eq:attainment-mass}.
By~\eqref{eq:profile-matching} there is equality throughout.
A nonnegative unit $\ell^{s_i}$ sequence with two nonzero entries
has $\sum_a x_{i,a}^{k_i}<\sum_a x_{i,a}^{s_i}=1$. Hence for each argument $i$ the extracted family consists of one
profile $T_i$ of norm one. The three profiles are matched.

\emph{Strong convergence.}
Write $z_{i,m}$ for the surviving centers. Then
$\alpha_{-z_{i,m}}B_{i,m}\rightharpoonup T_i$ in $S^{s_i}$.
The translated operators and their limit all have norm one.
Writing $Y_m=\alpha_{-z_{i,m}}B_{i,m}$, the midpoints
$(Y_m+T_i)/2$ converge weakly to $T_i$. By weak lower semicontinuity
and the triangle inequality their norms tend to one. If
$\|Y_m-T_i\|_{s_i}$ stayed bounded away from zero along a subsequence,
uniform convexity of $S^{s_i}$ would bound these midpoint norms
strictly below one~\cite[Cor.~7.14.5]{DPS23}.
Thus $Y_m\to T_i$ in $S^{s_i}$.
For the underlying Clarkson--McCarthy inequalities see
\cite[Prop.~6.30 and Rem.~6.31]{GL25} and, for orders below two,
\cite[Thm.~5.3]{fack1986}.
The three displacements $-z_{i,m}$ need not be compatible.
We keep the two input displacements and use
$-c_1z_{1,m}-c_2z_{2,m}$ on the test. Indeed,
\[
 \alpha_{-c_1z_{1,m}-c_2z_{2,m}}B_{3,m}
 =\alpha_{-d_m}\big(\alpha_{-z_{3,m}}B_{3,m}\big)
 \longrightarrow\alpha_{-d}T_3
\]
in $S^{s_3}$ since $d_m\to d$ and the displacements are isometric
and norm continuous on each fixed argument. The resulting triple
attains $M$ by continuity.
\end{proof}

Christ~\cite[Thm.~1.1]{Christ11} proved that near-extremizers of
Young's inequality on $\mathbb R^d$ at interior orders are close
to extremizing pairs. For torsion-free discrete groups, Charalambides
and Christ~\cite[Thm.~1.1]{CC11} proved concentration near compatible
point masses. In the discrete estimate above the strict inequalities
$k_i>s_i$ force concentration directly.

\subsection{Gaussian noise and existence of a maximizer}\label{subsec:vanishing}

We return to the hypotheses of Theorem~\ref{thm:attain}, in particular
$t>0$ and $\delta>0$. It remains to show that $\omega_i(h)\to0$ for
$\mathcal L=\Lambda_t$. By the noise identity following
\eqref{eq:attainment-covariance} we may apply the noise directly
to the argument with small coherent-state diagonal. The preliminary
estimate~\eqref{eq:attainment-coarse} would then suffice if the noisy
operator were small in its original Schatten norm. In fact we only
need smallness at a slightly larger order, since
$\sum_i1/s_i=2+\delta>2$. This is precisely where the averaging helps.

\begin{lemma}[Gaussian smoothing]\label{lem:smoothing}
Let $\upsilon>0$ and $1<u<w<\infty$. For each $\epsilon>0$ there is
a finite $K_\epsilon$, independent of $T$, such that for $T=T^*\in S^u$,
\begin{equation}\label{eq:attainment-smoothing}
 \|\mathcal N_\upsilon T\|_w\le\epsilon\|T\|_u+
 K_\epsilon\|D_T\|_\infty^{1-u/w}\|T\|_u^{u/w}.
\end{equation}
\end{lemma}

\begin{proof}
At variance one the Gaussian average can be written entirely in
terms of the coherent-state diagonal. Write $k(z)=e^{-|z|^2}$.
For trace-class $T$, Werner's associativity identity
\cite[Prop.~3.2(1)]{werner1984} with two vacuum projections gives,
in our normalization,
\begin{equation}\label{eq:coherent-average}
 \mathcal N_1 T=\int D_T(z)|z\rangle\langle z|\,d\mu(z).
\end{equation}
We verify this identity directly for every $T$ in the lemma, taking
the integral weakly. The coherent expansion in
Section~\ref{sec:02-notation} and Gaussian orthogonality of monomials
give $\int |\langle z|f\rangle|^2\,d\mu(z)=\|f\|^2$ on the finite
Hermite span. This isometry extends by density to $\Fock$, with the
same formula since Hermite approximations converge pointwise against
each $|z\rangle$. Thus $\int |z\rangle\langle z|\,d\mu(z)=I$ weakly.
Cauchy--Schwarz bounds the weak integral in~\eqref{eq:coherent-average}
by $\|D_T\|_\infty$ in operator norm.
The expectation of the left side in $|v\rangle$ is
\[
 \int k(y)D_T(v-y)\,d\mu(y)
 =\int D_T(z)|\langle v|z\rangle|^2\,d\mu(z),
\]
since $|\langle v|z\rangle|^2=k(v-z)$. To see why these expectations
determine a bounded operator $B$, expand both coherent vectors in
$e^{|v|^2}\langle v|B|v\rangle$. The resulting series and all its
derivatives converge absolutely and locally uniformly because the
matrix entries are bounded by $\|B\|_\infty$ and the coefficients
contain reciprocal square roots of factorials. Mixed derivatives
in $v,\bar v$ at zero therefore recover all number-basis entries
of $B$. This proves~\eqref{eq:coherent-average}.

Averaging the unitary invariance identity of Section~\ref{subsec:schatten}
gives $\|\mathcal N_1T\|_u\le\|T\|_u$. Bounding each singular value to the
power $w-u$ by $\|\mathcal N_1 T\|_\infty^{w-u}$, we get
\[
 \|\mathcal N_1 T\|_w^w
 \le\|\mathcal N_1 T\|_\infty^{w-u}\|\mathcal N_1 T\|_u^u
 \le\|D_T\|_\infty^{w-u}\|T\|_u^u .
\]
For $\upsilon\ge1$ one could simply apply more noise. To include
$0<\upsilon<1$ as well, we approximate the Gaussian density of variance
$\upsilon$ by linear combinations of translates of $k$. We use Wiener's
approximation theorem~\cite{Wiener32}, in the form of
\cite[Thm.~7.1(1)]{LuefSkrettingland18}.
The Fourier transform of $k$ has no zeros, so its translates
span a dense subspace of $L^1(\mathbb C^n,d\mu)$. We can therefore
choose finitely many $d_l\in\mathbb C$ and $y_l\in\mathbb C^n$ such that
\[
 \Big\|\upsilon^{-n}e^{-|\cdot|^2/\upsilon}
        -\sum_l d_l k(\,\cdot-y_l)\Big\|_{L^1(d\mu)}<\epsilon .
\]
The coefficients need not be positive, and their absolute sum
may depend on $\epsilon$. The translated kernels act by
$\alpha_{y_l}\mathcal N_1$. The error in
$S^w$ is bounded by $\epsilon\|T\|_w\le\epsilon\|T\|_u$ by unitary
invariance and norm monotonicity (Section~\ref{subsec:schatten}).
We obtain~\eqref{eq:attainment-smoothing} with
$K_\epsilon=\sum_l|d_l|$.
\end{proof}

This estimate gives compactness. At a maximizer, fixing two
arguments also determines the third by equality in trace duality.
We record the resulting equations because we shall use them to
control the photon-number moments.

\begin{lemma}[Existence and maximizing equations]\label{lem:attainment-compactness}
Under the hypotheses of Theorem~\ref{thm:attain}, every maximizing
sequence of positive unit triples admits a subsequence converging in
the three Schatten norms after compatible displacements.
Its limit is a positive unit maximizer. For every such maximizer
$(X_1,X_2,X_3)$ and every permutation $(i,j,k)$ of $(1,2,3)$,
\[
 R_{i,t}^{jk}(X_j,X_k)=C_{n,t}X_i^{s_i-1},\qquad \ker X_i=\{0\}.
\]
\end{lemma}

\begin{proof}
Hermite compression preserves self-adjointness and positivity.
By continuity, at every noise level the extended form is real on
self-adjoint triples and nonnegative on positive triples.
Lemma~\ref{lem:attainment-bounds} gives $M=C_{n,t}>0$.
Fix a permutation $(i,j,k)$ of $(1,2,3)$. Since
$\sum_{\ell=1}^3 1/s_\ell=2+\delta>2$, we can choose
$w>s_i$ with $1/w+1/s_j+1/s_k\ge2$. For triples in the definition
of $\omega_i(h)$, move the noise to $i$ by the identity following
\eqref{eq:attainment-covariance}, then apply~\eqref{eq:attainment-coarse}
at zero noise.
With $\upsilon=t/c_i^2>0$ this gives
\[
 \begin{aligned}
 |\Lambda_t(X_1,X_2,X_3)|
 &\le \kappa_i^{1-1/w}\kappa_j^{1-1/s_j}\kappa_k^{1-1/s_k}
                \|\mathcal N_\upsilon X_i\|_w\\
 &\le \kappa_i^{1-1/w}\kappa_j^{1-1/s_j}\kappa_k^{1-1/s_k}
       \big(\epsilon+K_\epsilon h^{1-s_i/w}\big)
 \end{aligned}
\]
by Lemma~\ref{lem:smoothing}. The two extensions of $\Lambda_0$,
with orders $s_i$ and $w$ in argument $i$, agree on $S^{s_i}\subset S^w$.
Indeed, the same Hermite compressions converge in both norms
by~\eqref{eq:notation-compress}.
Taking the supremum, sending $h\downarrow0$ and then
$\epsilon\downarrow0$, we get $\omega_i(h)\to0$.
Proposition~\ref{prop:compact-form} proves the compactness assertion.

Now fix a maximizer. By trace duality~\cite[Thm.~2.19]{GL25},
the functional in argument $i$ has a representative
$R=R_{i,t}^{jk}(X_j,X_k)\in S^{s_i'}$. It is positive since positive
Hermite compressions of $X_j,X_k$ give nonnegative values on every
rank-one projection, and these values pass to the limit by continuity.
Its norm is at most $C_{n,t}$, with equality by evaluation at $X_i$.
Both $R/C_{n,t}$ and
$X_i^{s_i-1}$ have unit $S^{s_i'}$ norm. By maximality and
$\|X_i\|_{s_i}=1$, we have
\[
 \Tr\!\left[X_i\frac{R}{C_{n,t}}\right]
 =\Tr[X_i X_i^{s_i-1}]=\Tr[X_i^{s_i}]=1.
\]
Taking the mean of the two traces and applying H\"older and the
triangle inequality, we get
\[
 1\le\left\|\frac12\left(\frac R{C_{n,t}}+X_i^{s_i-1}\right)
         \right\|_{s_i'}\le1.
\]
Strict convexity of $S^{s_i'}$~\cite[Cor.~7.14.5]{DPS23} therefore
gives $R=C_{n,t}X_i^{s_i-1}$. For the corresponding norming
functional for matrices see Carlen~\cite[Eq.~(1.2)]{carlen2017}.

To prove faithfulness, we use the fact that the noise samples
every displacement. By the noise identity following
\eqref{eq:attainment-covariance} and symmetry of the Gaussian law,
$R=\mathcal N_\upsilon R_0$ where
$R_0=R_{i,0}^{jk}(X_j,X_k)$ is positive and in $S^{s_i'}$
by Lemma~\ref{lem:attainment-bounds} and trace duality.
Since $R\ne0$, we have $R_0\ne0$.
Choose a unit eigenvector $\psi$ of $R_0$ with eigenvalue $c>0$.
If $v\in\ker R$, then
\[
 0=\langle v,Rv\rangle\ge
 c\int |\langle v,D(z)\psi\rangle|^2
          \upsilon^{-n}e^{-|z|^2/\upsilon}\,d\mu(z).
\]
Continuity and full support give $\langle v,D(z)\psi\rangle=0$ for
every $z$. Since $\chi_{|\psi\rangle\langle v|}(z)=\langle v,D(z)\psi\rangle$,
the identity $\int |\chi_Z|^2\,d\mu=\|Z\|_2^2$ proved after
\eqref{eq:crossing-pairing} gives $\|\psi\|^2\|v\|^2=0$.
Hence $\ker R=\ker X_i=\{0\}$.
\end{proof}

\subsection{A weighted trace estimate for Gaussian noise}

To vary a maximizer along an annihilation operator, we need moment
bounds to control the unbounded factor $a_\ell$ for $1\le\ell\le n$. The maximizing equations give
$C_{n,t}X_i^{s_i-1}=R_{i,t}^{jk}(X_j,X_k)$. For trace-class arguments,
Lemma~\ref{lem:attainment-marginals} describes the quadrature law of
the response on the right. To recover $X_i$ we must take a power of
that response. We therefore compare a power taken \emph{after}
applying a positive map with the same power taken \emph{before} it.

Fix a permutation $(i,j,k)$ of $(1,2,3)$ and a state $Y$ on system $k$.
We need to apply the response in argument $i$ even when the operator
in argument $j$ is bounded but may have infinite trace. To do so,
we put the test $V$ on system $i$ and use the trace-class response
on system $j$. By trace duality,
define $\mathcal E_{ij,t}^{Y}:\mathcal B(\Fock)\to\mathcal B(\Fock)$
from system $j$ to system $i$ by
\begin{equation}\label{eq:attainment-unital}
 \Tr[V\mathcal E_{ij,t}^{Y}(T)]
  =\kappa_j^{-1}\Tr[T R_{j,t}^{ik}(V,Y)],\qquad T\in\mathcal B(\Fock),
  \quad 0\le V\in S^1 .
\end{equation}
For $0\le T\le I$, Lemma~\ref{lem:attainment-marginals} gives
\[
 0\le\kappa_j^{-1}\Tr[TR_{j,t}^{ik}(V,Y)]
 \le\kappa_j^{-1}\Tr R_{j,t}^{ik}(V,Y)=\Tr V .
\]
The upper bound is attained at $T=I$, which explains the choice of
$\kappa_j^{-1}$. Decomposing trace-class operators into linear
combinations of positive ones extends the formula linearly in $V$.
Since $(S^1)^*=\mathcal B(\Fock)$, the formula defines a positive
unital map. It is normal, meaning that it preserves suprema of
bounded increasing nets of positive operators. Indeed, testing
against each positive trace-class $V$ reduces this property to
normality of $T\mapsto\Tr[TR_{j,t}^{ik}(V,Y)]$
\cite[Thms.~2.19 and~6.24]{GL25}. For positive $T\in S^1$ we have
\[
 \mathcal E_{ij,t}^Y(T)=\kappa_j^{-1}R_{i,t}^{jk}(T,Y),
 \qquad
 \Tr[\mathcal E_{ij,t}^Y(T)]=(\kappa_i/\kappa_j)\Tr T .
\]
For positive trace-class inputs,
the noise identity following~\eqref{eq:attainment-covariance} gives
$\mathcal E_{ij,t}^Y=\mathcal N_{t/c_i^2}\circ\mathcal E_{ij,0}^Y$
by testing against $V$ and moving the noise to that argument.
On bounded operators we take the
normal trace adjoint of the trace-class Gaussian average. Symmetry
of the displacement law gives the same averaging formula, now as a
weak operator integral.
Since both sides are normal, we can pass to the limit along
$T^{1/2}\Pi_{\le m}T^{1/2}\uparrow T$ for every bounded $T\ge0$.
Linearity extends the identity to all bounded inputs.

For a positive unital linear map $\Psi$ between algebras of bounded
operators and a bounded $H\ge0$ in its domain, the
Choi--Davis--Jensen inequality~\cite[Thm.~2.1]{Choi74} gives
\[
 \Psi(H)^b\le\Psi(H^b)\qquad(1\le b\le2).
\]
Indeed, $f(x)=x^b$ is operator convex in this range
\cite[Prop.~3.1(2)]{HiaiSano12}. This means
$f((1-u)A+uB)\le(1-u)f(A)+uf(B)$ for bounded positive
operators $A,B$ on the same space and $0\le u\le1$.
For $\epsilon>0$, choose a bounded open interval in
$(0,\infty)$ containing the spectrum of $H+\epsilon I$.
Translate its midpoint to zero, apply Choi's theorem to the
translated power function and let $\epsilon\downarrow0$.
For $b>2$ this fails in general. Indeed, apply the proposed inequality
to $H=\operatorname{diag}(A,B)$ for positive definite $2\times2$
matrices $A,B$, using the positive unital map
$T\mapsto(T_{11}+T_{22})/2$ on $4\times4$ matrices with $2\times2$ blocks. If the inequality held
for all $A,B$, it would imply midpoint convexity and hence, by
continuity, convexity of the power on matrices of size two.
This contradicts~\cite[Prop.~3.1(2)]{HiaiSano12}.
We need powers above two, so we seek a weaker comparison inside a trace weighted by a
function of one position or momentum coordinate. To obtain it we
use the Gaussian average in the conjugate coordinate.

Let $\mathcal H_{\rm aux}$ be a separable complex Hilbert space.
The space $L^2(\mathbb R;\mathcal H_{\rm aux})$ consists of strongly
measurable functions $f:\mathbb R\to\mathcal H_{\rm aux}$, modulo
equality almost everywhere, with $\int_{\mathbb R}\|f(x)\|^2\,dx<\infty$.
Its inner product is the integral of the pointwise inner product.
As in Section~\ref{subsec:schatten},
$\mathcal B(L^2(\mathbb R;\mathcal H_{\rm aux}))$ denotes all bounded
linear operators on this Hilbert space. Let $(Zf)(x)=xf(x)$ on the
domain of functions for which $xf(x)$ is square integrable.
Fix a Hilbert space $\mathcal H$, a variance
$\upsilon>0$ and a normal positive unital map
\[
 \Psi_0:\mathcal B(\mathcal H)\to
 \mathcal B(L^2(\mathbb R;\mathcal H_{\rm aux})).
\]
Write $p^{\mathbb R}_\upsilon(u)=(2\pi\upsilon)^{-1/2}e^{-u^2/(2\upsilon)}$
for the density of $\mathsf N(0,\upsilon)$. For a bounded operator $B$
on $L^2(\mathbb R;\mathcal H_{\rm aux})$, define in the weak operator sense
\[
 \mathcal G(B)=\int_{\mathbb R} e^{iuZ}Be^{-iuZ}p^{\mathbb R}_\upsilon(u)\,du,
 \qquad \Psi=\mathcal G\circ\Psi_0 .
\]
For a trace-class test $T$ we have
$\Tr[T\mathcal G(B)]=\Tr[\mathcal G(T)B]$ by symmetry, with the
average of $T$ converging in trace norm. Hence $\mathcal G$ is
normal~\cite[Thm.~6.24]{GL25}. Both $\mathcal G$ and $\Psi$ are
normal, positive and unital.

We shall use two estimates. For a slowly varying weight the
first estimate controls the weighted trace of a power of $\Psi(H)$.
We will use this bound for the small eigenvalues of $\Psi(H)$.
The second estimate controls the remaining eigenvectors directly.

\Needspace{13\baselineskip}
\begin{lemma}[A weighted trace estimate]\label{lem:attainment-weight}
Let $b\ge1$ and $H\in\mathcal B(\mathcal H)$ be positive. Suppose
$\Tr\Psi(H^b)<\infty$ and set $A=\Psi(H)$.
\begin{enumerate}[label=(\roman*)]
\item There are $\mu_\upsilon>0$ and $K_{b,\upsilon}<\infty$, depending
only on the indicated parameters, such that every bounded function
$w\ge1$ on $\mathbb R$ with $\log w$ Lipschitz of constant at most
$\mu_\upsilon$ satisfies
\[
 \Tr[w(Z)A^b]\le K_{b,\upsilon}\Tr[w(Z)\Psi(H^b)].
\]
\item For each $\eta>0$ outside the spectrum of $A$, the projection
$F=\mathbf1_{(\eta,\infty)}(A)$ has finite rank and
$\Tr[F e^{a|Z|}]<\infty$ for some $a>0$.
\end{enumerate}
\end{lemma}

\begin{proof}
The difficulty is that $w(Z)$ need not commute with $A$.
We first show that Gaussian averaging makes the operator nearly
unchanged by conjugation with a slowly varying weight.

\smallskip\noindent\emph{Conjugation by a weight.}
Put $E_j=\mathbf1_{[j,j+1)}(Z)$ for $j\in\mathbb Z$. The farther
apart the two intervals are, the smaller the corresponding block
of the average. More precisely, for every bounded $B$ we have
\[
 \|E_j\mathcal G(B)E_k\|_\infty
 \le e^{1+1/(2\upsilon)}e^{-|j-k|}\|B\|_\infty.
\]
For $h=\pm1$, shift the line of integration from $\mathbb R$ to
$\mathbb R+ih$ using the entire extension of $p^{\mathbb R}_\upsilon$.
The block integrand $(e^{izZ}E_j)B(e^{-izZ}E_k)p^{\mathbb R}_\upsilon(z)$
is entire in operator norm because $Z$ is bounded on both spectral
intervals. On the vertical sides $\Re z=\pm R$, $|\Im z|\le1$, its
norm is at most a constant depending on $j,k,\upsilon,B$ times
$e^{-R^2/(2\upsilon)}$. Cauchy's theorem thus gives
\[
 E_j\mathcal G(B)E_k
  = (e^{-hZ}E_j)
     \left(\int_{\mathbb R}e^{iuZ}B e^{-iuZ}p^{\mathbb R}_\upsilon(u+ih)\,du\right)
     (e^{hZ}E_k).
\]
The integral is taken weakly and has norm at most
$e^{1/(2\upsilon)}\|B\|_\infty$. Choose $h$ with $h(j-k)=|j-k|$.
The outer factors have product of norms at most $e^{1-|j-k|}$. This proves the estimate.

For a bounded weight $w\ge1$ with $\log w$ Lipschitz of constant
$\mu\le1$, put $S=\sum_j w(j)^{1/2}E_j$, with strong convergence. Both $S$ and its inverse
are bounded. Then
$e^{-\mu} S^2\le w(Z)\le e^\mu S^2$. On the $(j,k)$ block,
conjugating by $S$ and subtracting the original operator introduces
the factor $\sqrt{w(j)/w(k)}-1$, of absolute value at most
$\frac12\mu |j-k|e^{|j-k|/2}$. The blocks with fixed $j-k$ have
orthogonal domains and ranges. Thus for $d=j-k$ the norm of each
block diagonal of the difference is at most
$\frac12 e^{1+1/(2\upsilon)}\mu |d|e^{-|d|/2}\|B\|_\infty$.
Summing over $d\in\mathbb Z$ gives, with a finite constant
$D_\upsilon$ depending only on $\upsilon$,
\begin{equation}\label{eq:attainment-conjugation}
 \|S\mathcal G(B)S^{-1}-\mathcal G(B)\|_\infty
 \le D_\upsilon\mu\|B\|_\infty .
\end{equation}
Choose $0<\mu_\upsilon\le1$ such that $D_\upsilon\mu_\upsilon\le1$.
For part~(i) we now assume $\mu\le\mu_\upsilon$.

\smallskip\noindent\emph{The weighted power.}
For a unit vector $v\in L^2(\mathbb R;\mathcal H_{\rm aux})$, the spectral projections of $H$ give a
probability measure $\Omega\mapsto\langle v,\Psi(\mathbf1_\Omega(H))v\rangle$
by normality and unitality. Scalar Jensen for this measure gives
$\langle v,Av\rangle^b\le\langle v,\Psi(H^b)v\rangle$ for all $b\ge1$.
Summing this bound over any finite orthonormal family in the range of
$\mathbf1_{(u,\infty)}(A)$, $u>0$, gives
$u^b\operatorname{rank}\mathbf1_{(u,\infty)}(A)\le\Tr\Psi(H^b)$.
Thus $A$ is compact, since the finite-rank operators
$A\mathbf1_{(u,\infty)}(A)$ approximate it within $u$ in operator norm.

Since $\Psi$ is positive and unital, Kadison's Schwarz inequality
\cite[Thm.~1]{Kad52}, \cite[Sec.~12.1, p.~519]{GL25}
and Choi's inverse inequality~\cite[Cor.~2.3]{Choi74} give
\[
 \Psi(V)^2\le\Psi(V^2)\quad(V=V^*),\qquad
 (A+uI)^{-1}\le\Psi\big((H+uI)^{-1}\big)\quad(u>0).
\]
Taking $V=H$ proves (i) for $b=2$ and $b=1$ gives equality.
For $1<b<2$ we use the second inequality.
By the scalar identity $x^2/(x+u)=x-u+u^2/(x+u)$ and unitality,
we obtain $A^2(A+uI)^{-1}\le\Psi(H^2(H+uI)^{-1})$.
Multiply this inequality by $u^{b-2}$ and integrate. For $x>0$ the
substitution $u=xy$ yields
\[
 \int_0^\infty u^{b-2}\frac{x^2}{x+u}\,du
 = x^b\int_0^\infty\frac{y^{b-2}}{1+y}\,dy .
\]
Both sides vanish for $x=0$, and the constant is finite for $1<b<2$. Functional calculus
and normality now give $A^b\le\Psi(H^b)$, hence (i) for these powers.

Suppose $b>2$. We can still use Kadison's inequality to estimate
two powers of $A$. On the spectral interval $(u,2u]$ the remaining
factor is at most $(2u)^{b-2}$. To recover $H^b$ on summing these
bounds, we must also restrict the spectrum of $H$ on each interval.
We do this by absorbing the part of $H$ below $u/4$ into the
eigenvalue equation for $A$.

For $u=2^k$, $k\in\mathbb Z$, write $\mathbf1_{H\le u/4}$
for $\mathbf1_{[0,u/4]}(H)$ and $\mathbf1_{H>u/4}$ for its complement.
Put $L_u=\Psi(H\mathbf1_{H\le u/4})$ and
$J_u=A-L_u=\Psi(H\mathbf1_{H>u/4})$.
By positivity and unitality, both $L_u$ and
$\Psi_0(H\mathbf1_{H\le u/4})$ have norm at most $u/4$.
Thus~\eqref{eq:attainment-conjugation} gives
$\|SL_uS^{-1}\|_\infty\le(1+D_\upsilon\mu_\upsilon)u/4\le u/2$.
If $A\varphi=\xi\varphi$ with $u<\xi\le2u$, then
$(\xi I-SL_uS^{-1})S\varphi=SJ_u\varphi$. The Neumann series gives
$\|(\xi I-SL_uS^{-1})^{-1}\|_\infty\le(\xi-u/2)^{-1}\le2\xi^{-1}$,
so $\|S\varphi\|\le2\xi^{-1}\|SJ_u\varphi\|$. Write
$(\varphi_d)_d$ for an orthonormal eigenbasis of this band, with
eigenvalues $\xi_d$. Kadison's inequality gives
\[
 J_u^2\le\Psi(H^2\mathbf1_{H>u/4})\le (u/4)^{2-b}\Psi(H^b).
\]
The last bound ensures $J_u\in S^2$ and $SJ_u\in S^2$.
When summing over bands we will keep the spectral cutoff in the
first bound, since the factor $(u/4)^{2-b}$ would cancel the
decay $u^{b-2}$ at small $u$. By the trace identities of
\cite[Thms.~2.2, 2.13 and~2.14]{GL25},
$\Tr[J_uS^2J_u]=\|SJ_u\|_2^2=\Tr[SJ_u^2S]$.
Summing over the eigenvectors and using Bessel's inequality, we get
\begin{align*}
 \sum_d\xi_d^b\|S\varphi_d\|^2
 &\le4(2u)^{b-2}\Tr[J_u S^2 J_u]
  =4(2u)^{b-2}\Tr[S J_u^2 S]\\
 &\le4(2u)^{b-2}\Tr[S\Psi(H^2\mathbf1_{H>u/4})S]
  =4(2u)^{b-2}\Tr[S^2\Psi(H^2\mathbf1_{H>u/4})].
\end{align*}
The last trace is finite by the preceding bound. A spectral value
$x>0$ of $H$ occurs only in the estimates with $2^k<4x$. Since
$b-2>0$, we have
\[
 \sum_{2^k<4x}2^{k(b-2)}
 \le \frac{(4x)^{b-2}}{1-2^{2-b}}\qquad(x>0).
\]
Summing the band estimates over $k$ and applying the scalar series
bound inside the spectral calculus of $H$, we obtain
\[
 \Tr[S^2 A^b]
 \le \frac{4\,2^{b-2}4^{b-2}}{1-2^{2-b}}\Tr[S^2\Psi(H^b)].
\]
Normality justifies the increasing sum on the right. Comparison of
$S^2$ with $w(Z)$ proves (i).

\smallskip\noindent\emph{Finite spectral projections.}
We now prove (ii). If $F=0$ there is nothing to show. Otherwise
we want a bound uniform in $R$ for the weight
$w_R(x)=e^{a\min(R,|x|)}$, with $a>0$ small. Denote the corresponding
block weight by $S_R$. Following the method of Combes and
Thomas~\cite{CT73}, we apply the conjugation estimate to
$A=\mathcal G(\Psi_0(H))$ to control its resolvent.

Choose a positively oriented rectifiable simple contour $\mathcal C$
in the resolvent set of $A$ enclosing precisely the spectrum above
$\eta$. Put $M=\max_{z\in\mathcal C}\|(zI-A)^{-1}\|_\infty$. By
\eqref{eq:attainment-conjugation}, we can choose $a>0$ such that
$\|S_R A S_R^{-1}-A\|_\infty<1/(2M)$ for all $R$.
The Neumann series bounds the conjugated resolvent by $2M$ on
$\mathcal C$. To bound the conjugated projection, integrate
$(zI-S_R A S_R^{-1})^{-1}=S_R(zI-A)^{-1}S_R^{-1}$ along $\mathcal C$.
In an eigenbasis of $A$, Cauchy's integral formula gives
\[
 S_R F S_R^{-1}=\frac{1}{2\pi i}\int_{\mathcal C}
                 (zI-S_R A S_R^{-1})^{-1}\,dz .
\]
Thus, with $|\mathcal C|$ denoting the contour length, we have
\[
 \sup_{R,\,z\in\mathcal C}\|(zI-S_R A S_R^{-1})^{-1}\|_\infty
 \le 2M,\qquad
 \sup_R\|S_R F S_R^{-1}\|_\infty\le\frac{|\mathcal C|M}{\pi}.
\]
The subspaces $\mathbf1_{[-m,m]}(Z)L^2(\mathbb R;\mathcal H_{\rm aux})$
have dense union. Its image under $F$ is dense in the finite-dimensional
range of $F$, so we can choose finitely many vectors $v$ in this union
whose images $Fv$ span that range. For each such $v$, bounded support
gives $\sup_R\|S_R v\|<\infty$. Thus
$\|S_R Fv\|\le\|S_R F S_R^{-1}\|_\infty\|S_R v\|$ is bounded
independently of $R$. The same bound, with a possibly larger
constant, holds on a fixed orthonormal basis of $\operatorname{ran}F$
by taking finite linear combinations of the spanning vectors.
Summing the squared norms over this basis and using
$w_R(Z)\le e^a S_R^2$ gives $\sup_R\Tr[Fw_R(Z)]<\infty$.
Monotone convergence proves (ii).
\end{proof}

\subsection{Photon-number moments and centering}

\begin{proof}[Proof of Theorem~\ref{thm:attain}]
By Lemma~\ref{lem:attainment-bounds}, $C_{n,t}$ is finite and positive
and we can choose a maximizing sequence of positive unit triples.
Lemma~\ref{lem:attainment-compactness} gives a positive unit maximizer
and the faithfulness of every such maximizer. With the other two
entries fixed, $X_i$ maximizes $|\Lambda_t|$ over the closed unit ball
of $S^{s_i}$, since it attains the upper bound $C_{n,t}$. It remains
to establish the moment bounds and to center the inputs.

\smallskip\noindent\emph{Which powers are trace class?}
To use the quadrature law we need two trace-class arguments.
Starting from $X_i\in S^{s_i}$, we improve all three bounds by
applying the maximizing equations simultaneously. Fix a positive
unit maximizer and put $\theta_i=s_i-1$. Let $j$ be the least index
for which $s_j=\max_h s_h$. We single out $j$ because only its
order can be at least two. Indeed, for $i\ne k$ we have
$s_i^{-1}+s_k^{-1}>1$ by~\eqref{eq:pair-orders}. Hence
\begin{equation}\label{eq:attainment-order-gap}
 \theta_i\theta_k<1\quad(i\ne k),\qquad \theta_i^2\le \theta_i \theta_j<1\quad(i\ne j).
\end{equation}
For each $i$ write $k,l$ for the two complementary indices. By
Lemma~\ref{lem:attainment-compactness},
\begin{equation}\label{eq:attainment-euler}
 C_{n,t} X_i^{\theta_i}=R_{i,t}^{kl}(X_k,X_l).
\end{equation}
We measure the improvement by the reciprocal order $u_h$ for which
$X_h\in S^{1/u_h}$. Initially $u_h=1/s_h$, and we aim to reach
$u_h=1$ for at least two arguments. Suppose we have bounds with
$1/s_h\le u_h\le1$ for $h=k,l$. In the estimate for the response,
take the smallest reciprocal order for the test allowed by~\eqref{eq:attainment-coarse}, namely
$2-u_k-u_l=1-\sigma$ with $\sigma=u_k+u_l-1\in(0,1]$.
For any positive finite-rank $T$, \eqref{eq:attainment-euler}
and~\eqref{eq:attainment-coarse} with reciprocals $1-\sigma,u_k,u_l$ give
\[
 \Tr(TX_i^{\theta_i})\le D\|T\|_{1/(1-\sigma)},\qquad
 D=C_{n,t}^{-1}\kappa_i^\sigma\kappa_k^{1-u_k}\kappa_l^{1-u_l}
                     \|X_k\|_{1/u_k}\|X_l\|_{1/u_l}.
\]
Indeed, compress all three operators as in~\eqref{eq:notation-compress}.
The compressions of $X_k,X_l$ converge in both the original and
the improved norms. For finite-rank $T$ convergence also holds in
operator norm, covering $\sigma=1$.

The estimate implies $X_i^{\theta_i}\in S^{1/\sigma}$, including when $\sigma=1$.
To see this, write $x_{im}$ for the eigenvalues of $X_i$, counted with
multiplicity. In a corresponding orthonormal eigenbasis choose $T$
diagonal with entries $x_{im}^{\theta_i(1/\sigma-1)}$ for $m\le M$ and zero
otherwise. When $\sigma=1$ this is the projection onto
the first $M$ eigenvectors. The singular-value formula of
Section~\ref{subsec:schatten} gives
\[
 \sum_{m\le M}x_{im}^{\theta_i/\sigma}
 \le D\Big(\sum_{m\le M}x_{im}^{\theta_i/\sigma}\Big)^{1-\sigma},
 \qquad
 \Big(\sum_{m\le M}x_{im}^{\theta_i/\sigma}\Big)^\sigma\le D .
\]
Thus $\sum_m x_{im}^{\theta_i/\sigma}<\infty$. Since $0<x_{im}\le1$, the same
holds with exponent one if $\theta_i/\sigma<1$. We can therefore update all
three reciprocals simultaneously by
\[
 u_i\longmapsto\min\{1,(u_k+u_l-1)/\theta_i\},\qquad \{i,k,l\}=\{1,2,3\}.
\]
Initially the uncapped increment is
$(\sum_l1/s_l-2)/\theta_i=\delta/\theta_i>0$, since
$\theta_i/s_i=1-1/s_i$. The cap also exceeds every initial value.
The update is coordinatewise nondecreasing and continuous.
Hence the iterates increase to a fixed
point in $[0,1]^3$. Write $S=\sum_i u_i$ at the fixed point. If all $u_i$
were below one, the fixed-point equations would imply
\[
 s_i u_i=S-1,\qquad S=(S-1)\sum_i\frac1{s_i},
 \qquad S-1=\frac1{\sum_i 1/s_i-1}<1,
\]
contradicting $s_i u_i\ge1$. If just one equaled one, the other two would
satisfy $\theta_k u_k=u_l$ and $\theta_lu_l=u_k$, contrary to $\theta_k\theta_l<1$.
At a fixed point with exactly one coordinate $u_i<1$, the other
two coordinates equal one, and the update gives $u_i=1/\theta_i<1$.
Only $i=j$ can have $\theta_i>1$. Thus either all three limits are one
or the only limit below one is $u_j=1/\theta_j$.

Convergence of the orders alone would not give trace class. We
need the iteration to reach one in finitely many steps. For $i\ne j$,
the value of $(u_k+u_l-1)/\theta_i$ at the limit is either $1/\theta_i$ or
$1/(\theta_i\theta_j)$.
Both are strictly greater than one by~\eqref{eq:attainment-order-gap}.
Hence the expression already exceeds one at a finite step. At the
next step we get $u_i=1$, so $X_i$ is trace class for both $i\ne j$.
Applying Lemma~\ref{lem:attainment-marginals} to~\eqref{eq:attainment-euler}
at $j$ now gives $\Tr X_j^{\theta_j}<\infty$.

\smallskip\noindent\emph{Quadrature moments.}
It suffices to control the quadrature moments of the two $X_i$ with
$i\ne j$. Lemma~\ref{lem:attainment-marginals} will then give the
moments of $X_j^{\theta_j}$ without assuming that $X_j$ is trace class.

Since $0\le X_j\le I$ and $\Tr X_j^{\theta_j}<\infty$, every power
of $X_j$ of order at least $\theta_j$ is trace class.
Lemma~\ref{lem:attainment-weight} requires an order at least one.
We choose the smallest order meeting both conditions,
$b_*=\max\{1,\theta_j\}$. By~\eqref{eq:attainment-order-gap},
$1/\theta_i>b_*$ for both $i\ne j$. Below, $X_i$ will be a multiple
of $B_i^{1/\theta_i}$ with $B_i$ the image of $X_j$ under a positive
unital map. For small $x>0$, $x^{1/\theta_i}$ is arbitrarily small
relative to $x^{b_*}$. This will let us absorb the contribution
from the small eigenvalues of $B_i$.

For each $i\ne j$, let $l$ be the index other than $i,j$. Put
$Y_l=X_l/\Tr X_l$ and take $\Psi_i=\mathcal E_{ij,t}^{Y_l}$ from
\eqref{eq:attainment-unital}. For $0\le T\in S^1$ we have $\Tr\Psi_i(T)=(\kappa_i/\kappa_j)\Tr T$.
By~\eqref{eq:attainment-euler},
\[
 B_i=\Psi_i(X_j)=\frac{C_{n,t}}{\kappa_j\Tr X_l}X_i^{\theta_i}.
\]
Indeed, the finite-rank operators $X_j\mathbf1_{[1/m,\infty)}(X_j)$
increase to $X_j$ and converge in $S^{s_j}$, since the sum of the
$s_j$th powers of the omitted eigenvalues tends to zero.
For each finite-rank test on system $i$, the response identity
passes to the limit by normality of $\Psi_i$ on the left and
continuity of $\Lambda_t$ in argument $j$ on the right.

Fix a quadrature $L$ and put $Z_h=c_hL_h$ for $h=1,2,3$.
The $2n$ real displacement coordinates in $\mathcal N_{t/c_i^2}$
are independent centered Gaussians. Weyl conjugations commute, since
the implementing unitaries commute up to a scalar. We can therefore
integrate the coordinate conjugate to $L_i$ last. For position
$Q_k$ the conjugation is by $e^{ip_k Q_k}$, and for momentum
$P_k$ it is by $e^{-iq_k P_k}$. The sign is immaterial by symmetry.
This gives the factorization $\Psi_i=\mathcal G\circ\Psi_0$ of
Lemma~\ref{lem:attainment-weight} with $Z=L_i$ and $\upsilon=t/c_i^2$.
Here $\Psi_0$ is $\mathcal E_{ij,0}^{Y_l}$ followed by averaging over
the other coordinates, so it is normal, positive and unital.
In the position representation (or after Fourier transformation
for momentum), $L_i$ acts by multiplication by one coordinate on
$L^2(\mathbb R;\mathcal H_{\rm aux})$, where
$\mathcal H_{\rm aux}=L^2(\mathbb R^{n-1})$ for $n>1$ and
$\mathcal H_{\rm aux}=\mathbb C$ for $n=1$.

\smallskip\noindent\emph{Truncated moments.}
We seek a bound for the two moments that is uniform in the
truncation level $R$. For an integer $h\ge1$, $R\ge1$ and
$\epsilon>0$ to be chosen, put
\[
 W_R(x)=(1+\epsilon\min\{|x|,R\})^h,\qquad
 M_i(R)=\frac{\Tr[W_R(Z_i)X_i]}{\Tr X_i}\quad(i\ne j).
\]
The Lipschitz constant of $\log W_R(c_i\,\cdot)$ is at most
$h\epsilon c_i$. Choose $\epsilon>0$ so small that
$h\epsilon c_i\le\mu_{t/c_i^2}$ for both $i\ne j$.
The trace identity after~\eqref{eq:attainment-unital} gives
$\Tr\Psi_i(X_j^{b_*})=(\kappa_i/\kappa_j)\Tr X_j^{b_*}
\le(\kappa_i/\kappa_j)\Tr X_j^{\theta_j}<\infty$.
Apply Lemma~\ref{lem:attainment-weight}(i) with $H=X_j$, $Z=L_i$
and $w(x)=W_R(c_i x)$. Since $X_j^{b_*}\le X_j^{\theta_j}$,
positivity of $\Psi_i$ gives
\[
 \Tr[W_R(Z_i)B_i^{b_*}]
 \le K_{b_*,t/c_i^2}\Tr[W_R(Z_i)\Psi_i(X_j^{\theta_j})].
\]
We now express the right side in terms of the two moments we
seek to bound. We apply the quadrature law twice, first to recover
the distribution for $X_j^{\theta_j}$ and then to evaluate the effect of
$\Psi_i$. Fix $i\ne j$ and let $l$ be the remaining index.
For $k\in\{i,l\}$ take $\mathsf X_k\sim\mu_{X_k,Z_k}$,
an independent copy $\mathsf X_l'$ of $\mathsf X_l$, and
$\xi,\xi'\sim\mathsf N(0,t)$, all mutually independent.
By Lemma~\ref{lem:attainment-marginals},
\eqref{eq:attainment-euler}
at $j$, and
$\Psi_i(X_j^{\theta_j})=(\kappa_j\Tr X_l)^{-1}R_{i,t}^{jl}(X_j^{\theta_j},X_l)$,
we obtain
\begin{align*}
 \mathsf X_j&=-\varepsilon_j(\varepsilon_i \mathsf X_i+\varepsilon_l \mathsf X_l)+\xi
          \ \sim\mu_{X_j^{\theta_j},Z_j},\\
 \mathsf X&=-\varepsilon_i(\varepsilon_j\mathsf X_j+\varepsilon_l \mathsf X_l')+\xi'
          \ \sim\mu_{\Psi_i(X_j^{\theta_j}),Z_i},\\
 \mathsf X&=\mathsf X_i+\varepsilon_i\varepsilon_l(\mathsf X_l-\mathsf X_l')
        -\varepsilon_i\varepsilon_j\xi+\xi'.
\end{align*}
The second application needs a fresh copy $\mathsf X_l'$ because
$\mathsf X_j$ in the first line already depends on $\mathsf X_l$.
For an integer $a\ge1$ and $x_1,\ldots,x_a\in\mathbb R$, we derive from
subadditivity of $\min\{|\cdot|,R\}$ and scalar convexity that
\[
 W_R\Big(\sum_{b=1}^a x_b\Big)\le a^{h-1}\sum_{b=1}^a W_R(x_b).
\]
Indeed $1+\epsilon\min(|\sum_b x_b|,R)\le\sum_b
(1+\epsilon\min(|x_b|,R))$, and convexity of $x^h$ gives the
factor $a^{h-1}$. In particular,
\[
 \mathbb E W_R(\mathsf X)\le5^{h-1}\!
 \left[M_i(R)+2M_l(R)+2\mathbb E(1+\epsilon|\xi|)^h\right].
\]
Since $\Tr\Psi_i(X_j^{\theta_j})=(\kappa_i/\kappa_j)\Tr X_j^{\theta_j}$
is finite and independent of $R$, we obtain $K_h<\infty$, independent
of $R$ and of the choice of $i\ne j$, such that
\begin{equation}\label{eq:attainment-moments}
 \frac{\Tr[W_R(Z_i)B_i^{b_*}]}{\Tr X_i}
 \le K_h(1+M_i(R)+M_l(R)).
\end{equation}

To bound $M_i(R)$ using~\eqref{eq:attainment-moments}, recall that
$X_i$ is a fixed positive multiple of $B_i^{1/\theta_i}$.
Since $1/\theta_i>b_*$, we have $x^{1/\theta_i}/x^{b_*}\to0$
as $x\downarrow0$. Choose $\eta>0$ with $2\eta K_h<1$.
By compactness of $B_i$ we can choose $\zeta_i>0$ outside its
spectrum so small that
\[
 X_i\mathbf1_{[0,\zeta_i]}(B_i)\le\eta B_i^{b_*}.
\]
With $E_i=\mathbf1_{(\zeta_i,\infty)}(B_i)$ this gives
$X_i\le X_iE_i+\eta B_i^{b_*}$.
Lemma~\ref{lem:attainment-weight}(ii) gives an exponential moment
of $|L_i|$ on $E_i$, hence $\Tr[E_i(1+\epsilon|Z_i|)^h]<\infty$.
Since $X_iE_i\le E_i$ and $W_R(Z_i)\le(1+\epsilon|Z_i|)^h$, the
contribution $\Tr[W_R(Z_i)X_iE_i]/\Tr X_i$ is bounded uniformly in $R$.
Let $D_h$ bound both contributions. It may depend on $\eta$, which
we chose after fixing $K_h$, but it is independent of $R$.
For $M(R)=\max_{i\ne j}M_i(R)$,
\eqref{eq:attainment-moments} now yields
\[
 M(R)\le D_h+\eta K_h(1+2M(R)),\qquad
 \sup_{R\ge1}M(R)\le\frac{D_h+\eta K_h}{1-2\eta K_h}<\infty.
\]
Monotone convergence and the displayed law of $\mathsf X_j$ give
\[
 \int |x|^h\,d\mu_{X_i,Z_i}(x)<\infty\ (i\ne j),
 \qquad \int |x|^h\,d\mu_{X_j^{\theta_j},Z_j}(x)<\infty
 \qquad(h\in\mathbb N).
\]

\smallskip\noindent\emph{Photon number and positive powers.}
The quadratures $Q_k$ and $P_k$ do not commute. To pass from
their separate moments to moments of the number operator, we use
a probability measure on phase space. Its coordinate marginals
are Gaussian convolutions of the quadrature laws, and its radial
moments control photon number.

Fix $i$. Take $V=X_i$ if $i\ne j$ and $V=X_j^{\theta_j}$ if $i=j$.
Consider the probability measure
\[
 d\eta_V(z)=\frac{\langle z|V|z\rangle}{\Tr V}\,d\mu(z).
\]
The normalization follows from the resolution of the identity in
the proof of Lemma~\ref{lem:smoothing}. For each mode $1\le k\le n$, under $\eta_V$ we have
\[
 \sqrt2\,\Re z_k\sim\mu_{V,Q_k}*\mathsf N(0,1/2),
 \qquad \sqrt2\,\Im z_k\sim\mu_{V,P_k}*\mathsf N(0,1/2).
\]
Here $*$ denotes convolution of probability laws, the law of a sum
of independent variables. First take $V=|f\rangle\langle f|$ for a unit vector $f$.
Write $z=(\mathbf q+i\mathbf p)/\sqrt2$ and
$\phi_0(x)=\pi^{-n/4}e^{-|x|^2/2}$. In the position representation
the coherent vector $|z\rangle$ is
$e^{i\mathbf p\cdot(x-\mathbf q/2)}\phi_0(x-\mathbf q)$.
Plancherel's theorem gives
\[
 \int_{\mathbb R^n}|\langle(\mathbf q+i\mathbf p)/\sqrt2|f\rangle|^2
       \,\frac{d\mathbf p}{(2\pi)^n}
 =\int_{\mathbb R^n}|f(x)|^2|\phi_0(x-\mathbf q)|^2\,dx .
\]
Taking the $k$th marginal gives the first law. The Fourier transform
of Section~\ref{subsec:attainment-responses} fixes the vacuum and sends
$|z\rangle$ to $|-iz\rangle$ by the formula for the coherent vector.
Applying the first law to $\widehat f$ gives the second.
Summing a positive spectral decomposition of $V$
gives both laws for general nonzero positive trace-class $V$. Since
$c_i>0$, the moment bounds for $Z_i=c_iL_i$ give all moments of $L_i$.
The Gaussian convolutions have moments of every order, so
$\int |z|^{2h}\,d\eta_V(z)<\infty$ for all $h\in\mathbb N$.

In the radial integral $\int |z|^{2h}\langle z|V|z\rangle\,d\mu(z)$,
first fix the radii $|z_k|$ and integrate over the phases. This
eliminates every entry $\langle\nu|V|\nu'\rangle$ with $\nu\ne\nu'$.
Termwise integration is valid at fixed radii because the matrix entries
are bounded by $\|V\|_\infty$ and
$\sum_{m\ge0}|z_k|^m/\sqrt{m!}<\infty$ for each $k$. For $V=|\nu\rangle\langle\nu|$,
under $\eta_V$ the variables $|z_k|^2$ have
independent densities $e^{-x}x^{\nu_k}/\nu_k!$ on $x>0$, by the
coherent expansion. Thus $|z|^2$ has mean $n+|\nu|_1$ and $h$th moment at least
$(n+|\nu|_1)^h$ by Jensen. Since $n\ge1$, summing these bounds with
weights $\langle\nu|V|\nu\rangle$ and using Tonelli's theorem gives
\[
 \Tr[V(I+N_i)^h]
 =\sum_\nu (1+|\nu|_1)^h\langle\nu|V|\nu\rangle
 \le \int_{\mathbb C^n}|z|^{2h}\langle z|V|z\rangle\,d\mu(z)<\infty .
\]

For $0<\theta<1$, scalar concavity in the spectral measure of $V$ at
$|\nu\rangle$ gives
\[
 \langle\nu|V^\theta|\nu\rangle
 \le\langle\nu|V|\nu\rangle^\theta
 \le\big(\Tr[V(I+N_i)^h]\big)^\theta(1+|\nu|_1)^{-h\theta}.
\]
There are $\binom{a+n-1}{n-1}$ indices of total degree $a$.
For each $m\in\mathbb N_0$, choose an integer $h>(m+n)/\theta$.
Then the sum with weight $(1+a)^m$ converges.
For $\theta\ge1$ we have
$V^\theta\le\|V\|_\infty^{\theta-1}V$. We conclude, upon taking
$\theta=v$ for $i\ne j$ and $\theta=v/\theta_j$ for $i=j$, that
\[
 \Tr[X_i^v(I+N_i)^m]<\infty\qquad(v>0,\ m\in\mathbb N_0,\ i=1,2,3).
\]

\smallskip\noindent\emph{Centering.}
By \eqref{eq:attainment-covariance}, each compatible displacement
takes a positive unit maximizer to another one. The moment bound thus
holds for every displaced triple. To center the inputs we first
check that each state $X_i^{s_i}$, $i=1,2$, has finite first moments.
For each mode $k$, the positive form bound $a_k^*a_k\le N_i$ and
the definition of the positive form trace following
Definition~\ref{def:attainment-responses} give
$X_i^{s_i/2}\Fock\subset\operatorname{Dom}(a_k)$ and
\[
 \|a_kX_i^{s_i/2}\|_2^2
 =\Tr(X_i^{s_i}a_k^*a_k)\le\Tr(X_i^{s_i}N_i)<\infty.
\]
Since $\Tr X_i^{s_i}=1$, we also have $X_i^{s_i/2}\in S^2$.
By Schatten H\"older~\cite[Thm.~2.17]{GL25},
$a_kX_i^{s_i}=(a_kX_i^{s_i/2})X_i^{s_i/2}\in S^1$.
The same argument with $a_ka_k^*\le I+N_i$ gives
$a_k^*X_i^{s_i}\in S^1$. In particular, for $\rho=X_i^{s_i}$ both
$Q_k\rho^{1/2}$ and $P_k\rho^{1/2}$ are Hilbert--Schmidt, by the
ladder formulas on $\operatorname{Dom}(N_i^{1/2})$. These formulas
extend from the finite Hermite span by truncating the number expansion.
Thus both quadrature laws have finite second moments, and hence
finite first moments by Cauchy--Schwarz. Expanding $\rho$ in its
eigenbasis gives $\Tr(L\rho)=\int x\,d\mu_{\rho,L}(x)$ for
$L=Q_k,P_k$. Consequently $\sqrt2\,\Tr(a_k\rho)$ is the mean of
$Q_k$ plus $i$ times the mean of $P_k$.
Choose $\gamma_{i,k}=-\Tr(a_kX_i^{s_i})$ for both inputs and take
$\gamma_3=c_1\gamma_1+c_2\gamma_2$. By functional calculus, invariance of the trace under
unitary conjugation~\cite[Thm.~2.13]{GL25} and
$D(\gamma_i)^*a_kD(\gamma_i)=a_k+\gamma_{i,k}I$, we obtain
\[
 \Tr\!\left[a_k(\alpha_{\gamma_i}(X_i))^{s_i}\right]
 =\Tr[(a_k+\gamma_{i,k}I)X_i^{s_i}]
 =\Tr(a_kX_i^{s_i})+\gamma_{i,k}=0 .
\]
\end{proof}

\section{Gaussian optimality and optical variations}\label{sec:05-variations}

Fix $0<\lambda<1$, $t>0$ and $1<p,q,r<\infty$ with $\delta>0$.
Theorem~\ref{thm:attain} gives a centered positive maximizing triple
$(X_1,X_2,X_3)$. We want to show that each $X_i$ is a tensor power
of a one-mode thermal state, up to normalization.
How can we recognize such a product without knowing the eigenvectors
of the maximizer?

For a product of identical thermal states, increasing any one
occupation number by one multiplies the diagonal entry by the same factor.
By the ladder formulas in Section~\ref{subsec:ladder}, if $X=T_s(F)$ with
$F>0$, then on the finite Hermite span
\[
 a_jX=zXa_j\qquad (1\le j\le n),\qquad z=\zeta(F).
\]
Conversely, suppose a bounded positive operator $X$ on $\Fock$
satisfies these equations for the same $z$ in the sense that
\[
 \langle a_j^* f,Xg\rangle=z\langle f,Xa_jg\rangle
 \qquad(f,g\ \text{in the finite Hermite span}).
\]
Then the vacuum entry determines every matrix entry of $X$. We use this converse in Section~\ref{subsec:proof-criterion}.
For now we have two questions. Which ratios $z_i$ should
we expect for the three arguments? Why must an arbitrary centered
maximizer satisfy these equations?

\subsection{Choice of the thermal parameters}\label{subsec:thermal-choice}

Recall that $(s_1,s_2,s_3)=(p,q,r')$, $\theta_i=s_i-1$ and
$(b_1,b_2,b_3)=(\lambda,1-\lambda,1)$. For this calculation we take
$n=1$. For input means $F_1,F_2\ge0$ the output mean is
$U=t+b_1F_1+b_2F_2$. Take the test $T_{r'}(F_3)$ built from the
thermal state of mean $F_3\ge0$. By~\eqref{eq:crossing-thermal-output} and
$\Tr(\tau_U\tau_{F_3})=(1+U+F_3)^{-1}$ we obtain
\[
 \mathcal Q(F_1,F_2,F_3)
 :=\Lambda_t(T_p(F_1),T_q(F_2),T_{r'}(F_3))
 =\frac{h_p(F_1)h_q(F_2)h_{r'}(F_3)}{1+U+F_3}.
\]

We first show that $\mathcal Q$ attains its maximum at finite,
strictly positive means. For $\theta>0$ and $E\ge0$ put
\[
 J_\theta(E)=\frac{\zeta(E)^\theta}{1-\zeta(E)^\theta},
 \qquad I_\theta(E)=1+E+J_\theta(E).
\]
The state $\tau_E^\theta/\Tr\tau_E^\theta$ has mean $J_\theta(E)$.
Thus, for fixed $F_1,F_2$, the thermal test in~\eqref{eq:crossing-thermal-test} gives
\[
 \max_{F_3\ge0}\mathcal Q(F_1,F_2,F_3)
 =\frac{h_p(F_1)h_q(F_2)}{h_r(U)} .
\]
The maximum is attained for $F_3=J_{r-1}(U)$.
By~\eqref{eq:young-tail}, the quotient tends to zero as
$F_1+F_2\to\infty$. Since it is continuous and positive, it attains
a maximum on $[0,\infty)^2$.

To exclude the boundary, we differentiate the formula for $h_{1+\theta}$.
We obtain
\[
 (\log h_{1+\theta})'(E)
 =\frac{(1+E)^\theta-E^\theta}{(1+E)^{1+\theta}-E^{1+\theta}}
 =\frac1{I_\theta(E)},
\]
with the right derivative at $E=0$. On the face $F_i=0$, the right
logarithmic derivative of the quotient with respect to $F_i$ is
\[
 1-\frac{b_i}{I_{r-1}(U)}\ge 1-b_i>0,\qquad i=1,2.
\]
Hence both maximizing input means are positive, and so are $U$ and
$F_3$. The same argument applies at $t=0$.

Write $F=(F_i)_{i=1}^3$, $z_i=\zeta(F_i)=F_i/(1+F_i)$ and $\mathcal Z=1+U+F_3$.
At an interior maximum we may vary each of the three means separately.
Since $\partial_{F_i}\log\mathcal Q=1/I_{\theta_i}(F_i)-b_i/\mathcal Z$, we obtain the
\emph{thermal stationarity equations}
\begin{equation}\label{eq:variations-calibration}
 b_i I_{\theta_i}(F_i)
 =b_i\left(1+F_i+\frac{z_i^{\theta_i}}{1-z_i^{\theta_i}}\right)
 =1+t+\sum_{h=1}^3 b_hF_h=\mathcal Z,\qquad i=1,2,3 .
\end{equation}
In particular, the third equation gives
\[
 \frac{z_3^{r'-1}}{1-z_3^{r'-1}}=U,\qquad
 z_3=\left(\frac{U}{1+U}\right)^{r-1}.
\]
Thus $T_{r'}(F_3)$ is the normalized power of the thermal output
that gives equality in Schatten H\"older (Section~\ref{subsec:schatten}). We also get $\mathcal Z=I_{r-1}(U)$.

In deriving the criterion we fix any positive solution $F$ of
\eqref{eq:variations-calibration}. We use only the stationarity
equations and do not assume uniqueness.

\subsection{Mixed variations at a maximizer}

We return to $n$ modes. Our goal is to prove $a_jX_i=z_iX_i a_j$
for all three arguments and every mode. If we vary only $X_i$, the
maximizing equation of Lemma~\ref{lem:attainment-compactness} tells
us how the form responds to this change. To relate the three
equations we also need the terms in which two arguments vary
simultaneously.

Fix a faithful positive unit triple $X=(X_1,X_2,X_3)$. Write
$\Lambda_i(T)$ for the value of $\Lambda_t$ when we replace $X_i$
by $T\in S^{s_i}(\mathcal H_{(i)})$. For $i\ne j$, write
$\Lambda_{ij}(T,U)$ when we also replace $X_j$ by
$U\in S^{s_j}(\mathcal H_{(j)})$. We use the continuous extension
of Lemma~\ref{lem:attainment-bounds}. For each $i$, fix an orthonormal
eigenbasis $(e_{im})_{m\ge1}$ with $X_i e_{im}=x_{im}e_{im}$.
Faithfulness gives $x_{im}>0$ for every $m$.
Define the space of operators with only finitely many nonzero
matrix entries in this eigenbasis by
\[
 \mathcal F_i
 :=\left\{
 T\in\mathcal B(\mathcal H_{(i)}) :
 \#\bigl\{(m,k):\langle e_{im},T e_{ik}\rangle\ne0\bigr\}<\infty
 \right\}.
\]
A matrix in $\mathcal F_i$ need not belong to $\Fcore$, which uses
the number basis. For any operator $T$ defined on the span of the
$e_{im}$, we write
\[
 T_{mk}:=\langle e_{im},T e_{ik}\rangle,\qquad m,k\ge1.
\]
The indices $m,k$ label the row and column, respectively. We sum over
basis indices so that repeated eigenvalues are counted with their multiplicities.

Consider perturbations $T_i\in\mathcal F_i$ with
$\Tr[X_i^{\theta_i}T_i]=0$. In each of the two self-adjoint
directions $(T_i+T_i^*)/2$ and $(T_i-T_i^*)/(2\mathrm i)$, the
Schatten norm of $X_i$ is unchanged to first order. For two such
perturbations we want to estimate the mixed term
\[
 b_{ij}(T_i,T_j)
 =C_{n,t}^{-1}\operatorname{Re}\Lambda_{ij}(T_i^*,T_j)
 \qquad(i\ne j).
\]
We view this as a real bilinear form. When the triple maximizes
$\Lambda_t$ and each $X_i$ is trace class, the second variation of the
norm gives an upper bound involving the divided difference
\[
 \mathfrak d_\theta(a,b)=
 \begin{cases}
 (a^\theta-b^\theta)/(a-b),& a\ne b,\\
 \theta a^{\theta-1},&a=b .
 \end{cases}
\]
Here $a,b,\theta>0$. The same mixed terms admit two lower bounds, since
the expectations of $Z^*Z$ and $ZZ^*$ in any state are nonnegative.
The proof below constructs a state and a sum of local operators $Z$
that realize both bounds.

For $T\in\mathcal F_i$ write
\[
\begin{aligned}
 d_i(T)&=\sum_{m,k\ge1}\mathfrak d_{\theta_i}(x_{im},x_{ik})|T_{mk}|^2,\\
 \bigl(d_i^+(T),d_i^-(T)\bigr)
 &=\sum_{m,k\ge1}\frac{|T_{mk}|^2}{x_{im}x_{ik}}
 \begin{cases}
 (x_{im}^{s_i},x_{ik}^{s_i}),& i=1,2,\\
 (x_{ik}^{s_i},x_{im}^{s_i}),& i=3.
 \end{cases}
\end{aligned}
\]
The signs refer to $Z^*Z$ and $ZZ^*$, respectively. The order of the weights differs between the inputs and the output
because we will represent each input on a reference system.

\begin{lemma}[Variations at a maximizing triple]\label{lem:variations-quadratic-forms}
Assume $0<\lambda<1$, $t>0$, $1<p,q,r<\infty$ and $\delta>0$.
Let $X$ be a faithful positive unit triple of trace-class operators
attaining $C_{n,t}$. Then
\begin{equation}\label{eq:variations-response}
 \Lambda_i(T)=C_{n,t}\Tr[X_i^{\theta_i}T] \qquad(T\in S^{s_i}).
\end{equation}
For every $T_i\in\mathcal F_i$ with $\Tr(X_i^{\theta_i}T_i)=0$ for $i=1,2,3$,
the sum of the three mixed variations satisfies
\begin{align}
 2\sum_{i<j} b_{ij}(T_i,T_j)&\le \sum_i d_i(T_i),
 \label{eq:variations-hessian}\\
 -2\sum_{i<j} b_{ij}(T_i,T_j)&\le \sum_i d_i^\pm(T_i)
 \qquad\text{for both signs}.
 \label{eq:variations-grams}
\end{align}
\end{lemma}

\begin{proof}
\emph{The second variation.}
For $\{i,j,h\}=\{1,2,3\}$, the definition of the response
and Lemma~\ref{lem:attainment-compactness} give
\[
 \begin{aligned}
 \Lambda_i(T)&=\Tr\!\left[T R_{i,t}^{jh}(X_j,X_h)\right]\\
 &=C_{n,t}\Tr[T X_i^{\theta_i}]
  =C_{n,t}\Tr[X_i^{\theta_i}T].
 \end{aligned}
\]
The first equality holds initially for finite Hermite matrices.
Since $R_{i,t}^{jh}(X_j,X_h)\in S^{s_i'}$, both sides are continuous
in the $S^{s_i}$ norm by trace duality and boundedness of $\Lambda_t$.
By density, we obtain \eqref{eq:variations-response} for every
$T\in S^{s_i}$.

For the next calculation fix $i$ and write $X=X_i$, $s=s_i$ and $\theta=s-1$.
For $H=H^*\in\mathcal F_i$, choose a finite span of the $e_{im}$
supporting $H$. This span reduces $X$, and the restriction of $X$
to it has strictly positive eigenvalues. Thus
$X+\epsilon H\ge0$ for sufficiently small real $\epsilon$.
Only the finite block varies in $P(\epsilon)=\Tr(X+\epsilon H)^s$.
On this block we use the finite-dimensional Dalecki\u{\i}--Kre\u{\i}n
derivative formula~\cite[Prop.~6.3]{ChenTropp14}. For powers it gives
\[
 P'(\epsilon)=s\Tr[(X+\epsilon H)^{\theta}H],\qquad
 P''(0)=s\sum_{m,k\ge1}\mathfrak d_\theta(x_{im},x_{ik})|H_{mk}|^2 .
\]
For the first identity, differentiate the power on the varying block
in an eigenbasis of $X+\epsilon H$ and sum the diagonal entries.
For the second identity, take a positively oriented contour enclosing
the spectrum of the finite block in the open right half-plane.
For $m,k$ in this block, differentiating the resolvent formula gives
\[
 \left.\frac{d}{d\epsilon}
 \bigl((X+\epsilon H)^\theta\bigr)_{mk}\right|_{\epsilon=0}
 =\frac{H_{mk}}{2\pi\mathrm i}\oint
       \frac{\zeta^\theta\,d\zeta}{(\zeta-x_{im})(\zeta-x_{ik})}
 =\mathfrak d_\theta(x_{im},x_{ik})H_{mk}.
\]
When $x_{im}=x_{ik}$, the last equality follows from Cauchy's
derivative formula, including the case $m\ne k$.

Put $N_H(\epsilon)=P(\epsilon)^{1/s}$. If $\Tr[X^\theta H]=0$, then
$P(0)=1$ and $P'(0)=0$, so we get
$N_H'(0)=0$ and $N_H''(0)=P''(0)/s=d_i(H)$.

Take self-adjoint $H_i\in\mathcal F_i$ with $\Tr(X_i^{\theta_i}H_i)=0$.
Put $N_{H_i}(\epsilon)=\|X_i+\epsilon H_i\|_{s_i}$. The function
\[
 \Delta(\epsilon)=\prod_i N_{H_i}(\epsilon)
 -C_{n,t}^{-1}\Lambda_t(X_1+\epsilon H_1,X_2+\epsilon H_2,X_3+\epsilon H_3)
\]
has its minimum $\Delta(0)=0$ at the origin by the definition of $C_{n,t}$.
Since $N_{H_i}(0)=1$ and $N_{H_i}'(0)=0$, we derive
\[
 \begin{aligned}
 0\le \Delta''(0)&=\sum_i N_{H_i}''(0)-2C_{n,t}^{-1}\sum_{i<j}\Lambda_{ij}(H_i,H_j)\\
 &=\sum_i d_i(H_i)-2C_{n,t}^{-1}\sum_{i<j}\Lambda_{ij}(H_i,H_j).
 \end{aligned}
\]
For a complex direction write $T_i=H_i+\mathrm i\widetilde H_i$,
with $H_i$ and $\widetilde H_i$ self-adjoint. Both satisfy the
trace condition because $\Tr[X_i^{\theta_i}T_i]=0$.
The remaining argument of $\Lambda_{ij}$ is self-adjoint. Since
$\Phi_t$ preserves adjoints, for self-adjoint $H_i,H_j$ we have
$\overline{\Lambda_{ij}(H_i,H_j)}
=\Lambda_{ij}(H_i^*,H_j^*)=\Lambda_{ij}(H_i,H_j)$.
Expanding $T_i^*=H_i-\mathrm i\widetilde H_i$ and
$T_j=H_j+\mathrm i\widetilde H_j$, we obtain
\[
 \operatorname{Re}\Lambda_{ij}(T_i^*,T_j)
   =\Lambda_{ij}(H_i,H_j)+\Lambda_{ij}(\widetilde H_i,\widetilde H_j).
\]
Since $\mathfrak d_{\theta_i}(x_{im},x_{ik})$ is symmetric in $m,k$,
the cross terms in $d_i(T_i)$ cancel in pairs. Thus
$d_i(T_i)=d_i(H_i)+d_i(\widetilde H_i)$. Adding the two second-variation inequalities
proves \eqref{eq:variations-hessian}. The same computation gives
$b_{ij}(T_i,T_j)=b_{ji}(T_j,T_i)$.

We will also approximate perturbations by operators in $\mathcal F_i$.
For this it is useful to bound a single mixed term in terms of the
two quadratic forms $d_i$ and $d_j$. In~\eqref{eq:variations-hessian},
set $T_h=0$ for $h\notin\{i,j\}$ and replace $T_j$ by
$\pm bT_j$, where $b>0$. Taking the infimum of
$[d_i(T_i)+b^2d_j(T_j)]/(2b)$ over $b>0$, we obtain
\begin{equation}\label{eq:variations-mixed-bound}
 |b_{ij}(T_i,T_j)|\le d_i(T_i)^{1/2}d_j(T_j)^{1/2}.
\end{equation}

\emph{The two Gram inequalities.}
To obtain a lower bound we want to write each $b_{ij}$ as the real
part of an expectation of $Z_i^*Z_j$ for suitable local operators $Z_i$. The test $X_3$ already acts
on the output, but we need to keep a reference for each input after
the channel has acted. We therefore purify both inputs.

For each input $i=1,2$, introduce a reference system $\mathrm{R}_i$
with conjugate Hilbert space $\mathcal H_{\mathrm{R}_i}=\overline{\mathcal H_{(i)}}$.
Write $\mathcal J_i:\mathcal H_{(i)}\to\mathcal H_{\mathrm{R}_i}$ for
the canonical antiunitary $v\mapsto\bar v$ into the conjugate space.
The canonical, possibly unnormalized, purification of $X_i$ in
$\mathcal H_{\mathrm{R}_i}\otimes\mathcal H_{(i)}$ is
\[
 \psi_i=\sum_m\sqrt{x_{im}}\,\mathcal J_i e_{im}\otimes e_{im},
 \qquad \|\psi_i\|^2=\sum_m x_{im}=\Tr X_i<\infty .
\]
For $L\in\mathcal B(\mathcal H_{(i)})$ define
$L^{\mathsf T}=\mathcal J_iL^*\mathcal J_i^{-1}\in\mathcal B(\overline{\mathcal H_{(i)}})$.
Here the transpose acts on the conjugate reference space.
In Section~\ref{subsec:exchange} the number-basis transpose acted on
the original space.
Since $\mathcal J_i$ is antiunitary,
$\langle\mathcal J_i e_{ik},L^{\mathsf T}\mathcal J_i e_{im}\rangle
=\langle\mathcal J_i e_{ik},\mathcal J_i L^* e_{im}\rangle
=\langle L^* e_{im},e_{ik}\rangle=L_{mk}$, so expansion
in the chosen basis gives
\begin{align}
 \Tr_{\mathrm{R}_i}\!\left[(L^{\mathsf T}\otimes I)|\psi_i\rangle\langle\psi_i|\right]
 &=\sum_{m,k\ge1}\sqrt{x_{im}x_{ik}}\,
   L_{mk}\,
    |e_{im}\rangle\langle e_{ik}| \notag\\
 &=X_i^{1/2}L X_i^{1/2}.
 \label{eq:variations-insertion}
\end{align}
Indeed, the identity holds for finite partial sums of $\psi_i$.
Convergence of these vectors in Hilbert norm implies convergence of
their outer products in trace norm.

Write $\mathrm{R}$ for the joint reference system, with
$\mathcal H_{\mathrm{R}}=\mathcal H_{\mathrm{R}_1}\otimes\mathcal H_{\mathrm{R}_2}$.
Interchanging the middle factors in $\psi_1\otimes\psi_2$ gives a vector
$\Psi\in\mathcal H_{\mathrm{R}}\otimes\mathcal H_{(1)}\otimes\mathcal H_{(2)}$.
We apply the channel~\eqref{eq:notation-joint-channel} to systems $1,2$,
leaving $\mathrm{R}$ unchanged. More precisely, in the unitary
conjugation and the Gaussian average we tensor each unitary with
$I_{\mathrm R}$ and still trace out only system~$4$. This defines
$\operatorname{id}_{\mathrm R}\otimes\mathcal M_{\lambda,t}$ on
the joint trace class. We weight the retained output by
$X_3^{1/2}$ on both sides. This gives the
positive trace-class operator on $\mathcal H_{\mathrm{R}}\otimes\mathcal H_{(3)}$
\[
 \sigma=C_{n,t}^{-1}(I_{\mathrm{R}}\otimes X_3^{1/2})
 (\operatorname{id}_{\mathrm{R}}\otimes\mathcal M_{\lambda,t})
 (|\Psi\rangle\langle\Psi|)(I_{\mathrm{R}}\otimes X_3^{1/2}).
\]
For bounded $L_i\in\mathcal B(\mathcal H_{(i)})$ put
$Y_i=X_i^{1/2}L_iX_i^{1/2}$. Applying
\eqref{eq:variations-insertion} to both references gives
\begin{equation}\label{eq:variations-joint-state}
 \Tr[\sigma(L_1^{\mathsf T}\otimes L_2^{\mathsf T}\otimes L_3)]
 =C_{n,t}^{-1}\Tr[Y_3\Phi_t(Y_1,Y_2)]=C_{n,t}^{-1}\Lambda_t(Y_1,Y_2,Y_3).
\end{equation}
Taking all $L_i=I$, we obtain $\Tr\sigma=1$ by maximality.
Taking only one $L_i$ different from the identity and using
\eqref{eq:variations-response}, we get
\[
 C_{n,t}^{-1}\Lambda_i(X_i^{1/2}L_iX_i^{1/2})=\Tr(X_i^{s_i}L_i).
\]
Thus the marginals of $\sigma$ on $\mathrm{R}_1$, $\mathrm{R}_2$
and system~$3$ are $(X_1^{s_1})^{\mathsf T}$,
$(X_2^{s_2})^{\mathsf T}$ and $X_3^{s_3}$, respectively.

To insert $T_i$ in place of $Y_i$, take
$L_i=X_i^{-1/2}T_iX_i^{-1/2}$ on the finite spectral
subspace supporting $T_i$ and extend by zero on its orthogonal
complement. Write
\[
 Z=L_1^{\mathsf T}\otimes I\otimes I+
 I\otimes L_2^{\mathsf T}\otimes I+I\otimes I\otimes L_3.
\]
Denote the three summands by $Z_1,Z_2,Z_3$ in the displayed order.
Since $Z_i$ and $Z_j$ act on different systems for $i\ne j$, we have
$Z_i^*Z_j+Z_j^*Z_i=Z_jZ_i^*+Z_iZ_j^*$. The mixed terms in $Z^*Z$
and $ZZ^*$ are therefore identical. Using
$(L_i^{\mathsf T})^*=(L_i^*)^{\mathsf T}$ in~\eqref{eq:variations-joint-state},
we obtain
\[
 \begin{aligned}
 \Tr[\sigma(Z_i^*Z_j+Z_j^*Z_i)]
 &=2\operatorname{Re}\Tr(\sigma Z_i^*Z_j)\\
 &=2C_{n,t}^{-1}\operatorname{Re}\Lambda_{ij}(T_i^*,T_j)
 =2b_{ij}(T_i,T_j).
 \end{aligned}
\]

The diagonal terms depend on the order. On each input reference the
transpose reverses multiplication, so
$(L_i^{\mathsf T})^*L_i^{\mathsf T}=(L_iL_i^*)^{\mathsf T}$.
On the retained output we have $L_3^*L_3$. Using
$(L_i)_{mk}=(T_i)_{mk}/\sqrt{x_{im}x_{ik}}$, we obtain
\[
 \begin{aligned}
 \Tr\!\left[(X_i^{s_i})^{\mathsf T}
          (L_i^{\mathsf T})^*L_i^{\mathsf T}\right]
 &=\Tr[X_i^{s_i}L_iL_i^*]
   =\sum_{m,k\ge1} x_{im}^{s_i}\frac{|(T_i)_{mk}|^2}{x_{im}x_{ik}},
   \quad i=1,2,\\
 \Tr[X_3^{s_3}L_3^*L_3]
 &=\sum_{m,k\ge1} x_{3k}^{s_3}\frac{|(T_3)_{mk}|^2}{x_{3m}x_{3k}}.
 \end{aligned}
\]
Exchanging $Z$ with $Z^*$ interchanges the row and column weights.
We obtain
\begin{align*}
 \Tr[\sigma Z^*Z]&=\sum_i d_i^+(T_i)+2\sum_{i<j}b_{ij}(T_i,T_j),\\
 \Tr[\sigma ZZ^*]&=\sum_i d_i^-(T_i)+2\sum_{i<j}b_{ij}(T_i,T_j).
\end{align*}
Both expectations are nonnegative, giving \eqref{eq:variations-grams}.
\end{proof}

\subsection{Optical transport at a centered maximizer}

Fix a centered positive maximizing triple $X$ as in
Theorem~\ref{thm:attain}. It is faithful, and each $X_i$ is trace
class by the zeroth moment bound with $v=1$. Thus
Lemma~\ref{lem:variations-quadratic-forms} applies. For this triple we
use the eigenbases and matrix entries of the preceding subsection.
Fix a mode $j_0$
and write $a=a_{j_0}$ on each system.

Which perturbations in Lemma~\ref{lem:variations-quadratic-forms}
can tell us whether $aX_i=z_iX_i a$? We want to use the difference
$aX_i-z_iX_i a$ itself. To see why, we first show how to move $a$
from one argument of the trilinear form to another. This will
express certain mixed terms through the first variations, whose
values we know from~\eqref{eq:variations-response}.

\emph{Products with the annihilation and creation operators.}
We justify the unbounded products that enter the transport identities.
On system $i$ write $N$ for its number operator. By
Theorem~\ref{thm:attain}, $\Tr[X_i^v(I+N)^d]<\infty$ for every
$v>0$ and every integer $d\ge0$. In the eigenbasis of the faithful
$X_i$ this reads
\[
 \sum_{m\ge1} x_{im}^{v}\|(I+N)^{d/2} e_{im}\|^2<\infty.
\]
Thus each $e_{im}$ belongs to the domain of every $(I+N)^{d/2}$.
Consider a product $L=L_1\cdots L_d$, where
\[
 L_j\in\{a_1,\ldots,a_n,a_1^*,\ldots,a_n^*\},
 \qquad 1\le j\le d.
\]
For $d=0$ we take $L=I$. Since each factor increases the total
photon number by at most one, the Hermite recurrences give
\[
 \|L|\mathbf k\rangle\|^2
 \le \prod_{\ell=1}^d(|\mathbf k|_1+\ell)
 \le d!(1+|\mathbf k|_1)^d.
\]
The nonzero images of distinct number states are orthogonal, since
the product shifts each multi-index by the same vector. Summing
over the number basis gives
\[
 \|Lh\|\le \sqrt{d!}\,\|(I+N)^{d/2}h\|,
 \qquad h\in\operatorname{Dom}((I+N)^{d/2}).
\]
Indeed, on truncating $h$ in the number
basis, the same estimate for each partial product shows that the
successive images converge. Closedness of each factor then gives
the estimate on the stated domain.

For $\nu>0$, the moment bound with $v=\nu$ shows that
$(I+N)^{d/2}X_i^{\nu/2}$ extends from the eigenvector span to a
Hilbert--Schmidt operator~\cite[Thm.~2.14]{GL25}. By closedness
of $(I+N)^{d/2}$, the range of $X_i^{\nu/2}$ lies in its domain.
The product estimate now gives $LX_i^{\nu/2}\in S^2$.
For two such products $L,R$, we use $R^*$ on vectors in the domains
of all powers of $I+N$, where it acts by the adjoint factors in
reverse order. Schatten H\"older~\cite[Thm.~2.17]{GL25} gives a
trace-class extension of $LX_i^\nu R$ from the finite Hermite span
by the factorization
\[
 LX_i^\nu R=(LX_i^{\nu/2})(R^*X_i^{\nu/2})^*\in S^1,\qquad
 \|LX_i^\nu R\|_1
 \le\|LX_i^{\nu/2}\|_2\,\|R^*X_i^{\nu/2}\|_2.
\]
Indeed, for $h\in\operatorname{Dom}R$ and $g\in\Fock$,
\[
 \langle R^*X_i^{\nu/2}g,h\rangle
 =\langle g,X_i^{\nu/2}Rh\rangle .
\]
Thus the extension agrees with the product on all of
$\operatorname{Dom}R$, in particular on every $e_{im}$.
To approximate these products, observe that
\[
 \|L(I-\Pi_{\le M})X_i^{\nu/2}\|_2^2
 \le d!\sum_{|\mathbf k|_1>M}
 (1+|\mathbf k|_1)^d\langle\mathbf k|X_i^\nu|\mathbf k\rangle
 \longrightarrow0 .
\]
Applying this on each side gives
$L\Pi_{\le M}X_i^\nu\Pi_{\le M}R\to LX_i^\nu R$ in trace norm.
For $T\in\mathcal F_i$ we likewise have
$L\Pi_{\le M}T\Pi_{\le M}R\to LTR$ in trace norm, by applying
the domain estimate to the vectors in each of the finitely many
rank-one summands of $T$. We use these products below in the sense
of their trace-class extensions.

\emph{Moving the annihilation operator between systems.}
For $Y=(Y_1,Y_2,Y_3)$, write $Y[i:T]$ for the triple with $Y_i$
replaced by $T$. Take $Y=X$ or $Y=X[h:T]$ for some
$h\in\{1,2,3\}$ and $T\in\mathcal F_h$.
By the preceding estimates, $aY_i$ and $Y_i a$ are trace class.
Put
\[
 \ell_i=\Lambda_t(Y[i:aY_i]),\qquad
 r_i=\Lambda_t(Y[i:Y_i a]),\qquad d_0=r_3-\ell_3.
\]
We claim that
\begin{equation}\label{eq:variations-transport}
 \ell_i-r_i=c_i d_0\quad(i=1,2),\qquad
 c_1 r_1+c_2 r_2=\ell_3+t d_0 .
\end{equation}
The first identity moves a commutator from either input to the test.
The second concerns multiplication on the right. Here the Gaussian
noise contributes an extra term.

We first prove \eqref{eq:variations-transport} when all $Y_i$
are finite Hermite matrices, with $\ell_i,r_i,d_0$ defined by the
same formulas. The passive mixer preserves total photon number. Indeed, the
two rows of the orthogonal matrix $M_\lambda$ give
$U_{\lambda,n}^*a_j^{(3)}U_{\lambda,n}=c_1a_j^{(1)}+c_2a_j^{(2)}$
and $U_{\lambda,n}^*a_j^{(4)}U_{\lambda,n}=-c_2a_j^{(1)}+c_1a_j^{(2)}$
on Schwartz functions. Write $N_4$ for the number operator of
system~$4$ and suppress identity factors on the partner systems.
Summing the products of each row with its adjoint on the left over
all modes gives $U_{\lambda,n}^*(N_3+N_4)U_{\lambda,n}=N_1+N_2$
on this core. Thus the mixer takes each total-number eigenspace
onto its output counterpart, a finite span of product number states.
Hence
\[
 \Sigma=U_{\lambda,n}(Y_1\otimes Y_2)U_{\lambda,n}^*,\qquad Z=\Tr_4\Sigma
\]
are finite Hermite matrices. Write $a^{(i)}=a_{j_0}^{(i)}$ as
in~\eqref{eq:notation-optical-row}. On the output systems
$a^{(3)}=a\otimes I$ and $a^{(4)}=I\otimes a$. For $i=1,2$ the
coefficient of $a^{(3)}$ in $U_{\lambda,n}a^{(i)}U_{\lambda,n}^*$
is $c_i$. The coefficients of $a^{(4)}$ are $-c_2,c_1$,
respectively. This mode makes no contribution to the commutator
after the partial trace, since $\Tr_4[a^{(4)},\Sigma]=0$.
Conjugation by a displacement shifts $a$ by a scalar, so
$\Heat([a,Z])=[a,\Heat Z]$. Here and below one can first
test the products against finite Hermite vectors. The trace-norm
bounds on the displaced products below justify the averages.
We obtain
\[
 \ell_i-r_i=c_i\Tr[Y_3\Heat([a,Z])]
 =c_i\Tr[(Y_3a-aY_3)\Heat Z]=c_i d_0.
\]
For the second identity we use
$\Tr_4(\Sigma a^{(3)})=Za$ and the Gaussian identity
\[
 \Heat(Za)=(\Heat Z)a+t[a,\Heat Z].
\]

To see where the last term comes from, average first over the
displacement in the chosen mode. For $\zeta=x+iy\in\mathbb C$, put
$W_\zeta=D(\zeta\mathbf e_{j_0})$,
$Z_\zeta=W_\zeta Z W_\zeta^*$ and
$\partial_{\bar\zeta}=(\partial_x+i\partial_y)/2$. For any increment
$h\in\mathbb C$, the Weyl phase cancels in conjugation, giving
$Z_{\zeta+h}=W_\zeta(W_h Z W_h^*)W_\zeta^*$. Along $h\in\mathbb R$ and
$h\in i\mathbb R$ the groups $W_h$ are norm differentiable on each
vector in the finite Hermite span. Differentiating the finitely many rank-one terms
of $Z$ in trace norm gives
\begin{align*}
 \partial_x Z_\zeta&=W_\zeta[a^*-a,Z]W_\zeta^*,\qquad
 \partial_y Z_\zeta=iW_\zeta[a^*+a,Z]W_\zeta^*,\\
 \partial_{\bar\zeta}Z_\zeta&=-W_\zeta[a,Z]W_\zeta^*=-[a,Z_\zeta].
\end{align*}
In particular the two real derivatives are bounded in trace norm
uniformly in $\zeta$. The displacement shifts $W_\zeta^*aW_\zeta=a+\zeta I$ and
$W_\zeta aW_\zeta^*=a-\zeta I$ give
\begin{align*}
 \|Z_\zeta\|_1&=\|Z\|_1,\qquad
 \|\partial_{\bar\zeta}Z_\zeta\|_1=\|[a,Z]\|_1,\\
 \|aZ_\zeta\|_1+\|Z_\zeta a\|_1
 &\le\|aZ\|_1+\|Za\|_1+2|\zeta|\|Z\|_1 .
\end{align*}
Write $\mathbb E$ for expectation in the chosen mode under the
density $(\pi t)^{-1}e^{-|\zeta|^2/t}$ with respect to $dx\,dy$.
Its logarithmic derivative with respect to $\bar\zeta$ is $-\zeta/t$.
The preceding bounds allow integration by parts against every
bounded trace test. Indeed, on a disk
of radius $R$ the boundary term is bounded by a constant times
$R e^{-R^2/t}\|Z\|_1$. Passing to the limit, we obtain in $S^1$
\[
 \mathbb E(\zeta Z_\zeta)=t\mathbb E(\partial_{\bar\zeta}Z_\zeta)
 =-t[a,\mathbb E Z_\zeta],\qquad
 \mathbb E[W_\zeta(Za)W_\zeta^*]=\mathbb E[Z_\zeta(a-\zeta)] .
\]
For the commutator equality one may take matrix elements on the finite
Hermite span. $\mathbb E(aZ_\zeta)$ and $\mathbb E(Z_\zeta a)$ exist in
$S^1$ by the last displayed bound and represent the corresponding
left and right products there. Conjugations in the other modes commute
with $a$ and preserve the trace norms by Section~\ref{subsec:schatten}.
Averaging the other modes and using
$U_{\lambda,n}(c_1a^{(1)}+c_2a^{(2)})U_{\lambda,n}^*=a^{(3)}$, we obtain
\[
 c_1r_1+c_2r_2
 =\Tr[Y_3\mathcal N_t(Za)]
 =\Tr[(aY_3)\mathcal N_t Z] +t\Tr[(Y_3a-aY_3)\mathcal N_t Z]
 =\ell_3+t d_0 .
\]
We now return to $Y=X$ or $Y=X[h:T]$ with $T\in\mathcal F_h$.
Put $Y_{i,M}=\Pi_{\le M}Y_i\Pi_{\le M}$.
The preceding number-weight bounds give
\[
 \|Y_{i,M}-Y_i\|_1+\|a(Y_{i,M}-Y_i)\|_1+
 \|(Y_{i,M}-Y_i)a\|_1\longrightarrow0 .
\]
Since $|\Lambda_t(Z_1,Z_2,Z_3)|\le\prod_i\|Z_i\|_1$ by trace duality
(Section~\ref{subsec:schatten}) and channel contractivity, multilinearity permits the limit in every
$\ell_i,r_i$ of \eqref{eq:variations-transport}. At $Y=X$,
\eqref{eq:variations-response} and an expansion in the eigenbasis give
\[
 \ell_i=r_i=C_{n,t}\sum_m x_{im}^{s_i}\langle e_{im},ae_{im}\rangle
 =C_{n,t}\Tr(aX_i^{s_i}),
\]
where absolute convergence follows from $\Tr[X_i^{s_i}a^*a]<\infty$
and Cauchy--Schwarz. Hence $d_0=0$ and the second
identity in \eqref{eq:variations-transport}, together with centering of
the two inputs, gives
\begin{equation}\label{eq:variations-centered-output}
 \Tr[aX_3^{s_3}]=c_1\Tr[aX_1^{s_1}]+c_2\Tr[aX_2^{s_2}]=0 .
\end{equation}

\emph{Testing the thermal equations.}
We want to show that $aX_i-z_iX_i a=0$. Since the first variation
involves $X_i^{\theta_i}$, we also consider the corresponding difference
for this power. Define
\[
 D_i=\frac{aX_i-z_iX_i a}{1-z_i},\qquad
 \widetilde D_i=\frac{aX_i^{\theta_i}-z_i^{\theta_i}X_i^{\theta_i}a}{1-z_i^{\theta_i}} .
\]
Both operators are trace class by the product estimate above. The
normalization makes the coefficients of $aX_i$ and $X_i a$ in $D_i$
equal to $1+F_i$ and $-F_i$. In $\widetilde D_i$ the corresponding
coefficients are $1+F_i^*$ and $-F_i^*$, where the star labels
the mean of the normalized thermal power,
$F_i^*=J_{\theta_i}(F_i)=z_i^{\theta_i}/(1-z_i^{\theta_i})$.

Fix $i$, $T\in\mathcal F_i$, and $Y=X[i:T^*]$. We now evaluate
$\ell_h,r_h,d_0$ at this $Y$, so $d_0$ need no longer vanish.
For $h\ne i$ put $e_h=\Lambda_t(Y[h:D_h])$.
By~\eqref{eq:variations-transport},
\[
 e_h=(1+F_h)\ell_h-F_hr_h=
 \begin{cases}
   r_h+c_h(1+F_h)d_0,&h=1,2,\\
   \ell_3-F_3d_0,&h=3 .
 \end{cases}
\]
Our aim is to express a combination of these mixed terms using only
$\ell_i,r_i$, since in argument $i$ the operator $a$ acts on the
perturbation $T^*$. Here the choice of the thermal parameters
matters. Substituting $1=b_1+b_2$ in~\eqref{eq:variations-calibration} gives
$F_3^*=t+b_1F_1+b_2F_2$ and
$b_iF_i^*=t+F_3+b_j(1+F_j)$ for $\{i,j\}=\{1,2\}$.
Substituting $\ell_3-c_j r_j=c_i r_i-t d_0$ and
$b_i d_0=c_i(\ell_i-r_i)$ from~\eqref{eq:variations-transport} (and
$d_0=r_3-\ell_3$ for $i=3$) yields
\begin{align*}
 e_3-c_j e_j
 &=c_i r_i-[t+F_3+b_j(1+F_j)]d_0
 =c_i[(1+F_i^*)r_i-F_i^*\ell_i], &&i=1,2,\\
 c_1e_1+c_2e_2
 &=\ell_3+[t+b_1(1+F_1)+b_2(1+F_2)]d_0
 =(1+F_3^*)r_3-F_3^*\ell_3, &&i=3 .
\end{align*}
At the index carrying $T^*$, \eqref{eq:variations-response} gives
\begin{align*}
 r_i&=\Lambda_i(T^*a)=C_{n,t}\Tr(X_i^{\theta_i}T^*a)
       =C_{n,t}\Tr(T^*aX_i^{\theta_i}),\\
 \ell_i&=\Lambda_i(aT^*)=C_{n,t}\Tr(X_i^{\theta_i}aT^*)
       =C_{n,t}\Tr(T^*X_i^{\theta_i}a).
\end{align*}
The cyclic identities follow by expanding the finite-rank $T$ in the
eigenvectors of $X_i$, which lie in the domains of $a$ and $a^*$.
Consequently
\[
 (1+F_i^*)r_i-F_i^*\ell_i
 =C_{n,t}\Tr\!\left[T^*\frac{aX_i^{\theta_i}-z_i^{\theta_i}X_i^{\theta_i}a}{1-z_i^{\theta_i}}\right]
 =C_{n,t}\Tr[T^*\widetilde D_i] .
\]
Substituting these expressions, we obtain the first identity below
for $T\in\mathcal F_i$ with $i=1,2$ and the second for
$T\in\mathcal F_3$.
\begin{align}
 \Lambda_{i3}(T^*,D_3)-c_j\Lambda_{ij}(T^*,D_j)
    &=c_i C_{n,t}\Tr[T^*\widetilde D_i]
       \qquad(\{i,j\}=\{1,2\}), \label{eq:variations-source-row}\\
 \sum_{i=1}^2c_i\Lambda_{3i}(T^*,D_i)
    &= C_{n,t}\Tr[T^*\widetilde D_3] . \label{eq:variations-test-row}
\end{align}

\subsection{Testing the thermal equations one eigenvalue ratio at a time}

The left sides of~\eqref{eq:variations-source-row}
and~\eqref{eq:variations-test-row} contain $D_h$, whereas the right
sides contain $\widetilde D_i$. How are the two operators $D_i$ and
$\widetilde D_i$ related? Fix $i$ and write $\theta=\theta_i$ and
$z=z_i$. For the entry in row $m$ and column $k$, write $x=x_{im}$
and $y=x_{ik}$ for the corresponding eigenvalues. With
$a_{mk}=\langle e_{im},a e_{ik}\rangle$, we obtain
\[
 (D_i)_{mk}=a_{mk}\frac{y-zx}{1-z},\qquad
 (\widetilde D_i)_{mk}=a_{mk}\frac{y^\theta-(zx)^\theta}{1-z^\theta}.
\]
Both entries vanish if $y/x=z$. Otherwise the two real factors
multiplying $a_{mk}$ have the same sign.

\emph{A positive measure.}
Both $D_i$ and $\widetilde D_i$ are trace class, hence
Hilbert--Schmidt by Section~\ref{subsec:schatten}. We can therefore
expand the trace as an absolutely convergent sum
\[
 \Tr(D_i^*\widetilde D_i)=
 \sum_{m,k\ge1}\overline{(D_i)_{mk}}\,(\widetilde D_i)_{mk}.
\]
Each term is nonnegative. Indeed, the contribution of entry $(m,k)$ is
\begin{equation}\label{eq:variations-mass}
 w_{i,mk}:=\overline{(D_i)_{mk}}(\widetilde D_i)_{mk}
   =|a_{mk}|^2\frac{(y-zx)(y^\theta-(zx)^\theta)}{(1-z)(1-z^\theta)} .
\end{equation}
Since the power function is strictly increasing, $w_{i,mk}\ge0$,
with equality exactly when $(D_i)_{mk}=0$. Grouping the entries
by their eigenvalue ratios, we obtain the measure
\[
 \mu_i=\sum_{m,k\ge1}w_{i,mk}\,\delta_{x_{ik}/x_{im}},
\]
where $\delta_u$ is the unit point mass at $u$. Thus entries with the
same ratio contribute to the same atom. By the trace expansion
and Cauchy--Schwarz we get
\[
 0\le\mu_i((0,\infty))=\Tr(D_i^*\widetilde D_i)
 \le\|D_i\|_2\,\|\widetilde D_i\|_2<\infty .
\]
In particular, $D_i=0$ if and only if $\mu_i$ has zero total mass.

To select the entries whose eigenvalue ratios lie in a Borel set,
we multiply by its indicator. More generally, for a bounded real
Borel function $\varphi$ on $(0,\infty)$, define the array
\[
 D_i[\varphi]_{mk}=\varphi(x_{ik}/x_{im})(D_i)_{mk}.
\]
Since $\varphi$ is bounded and $D_i\in S^2$, this array is square
summable. We identify it with the corresponding Hilbert--Schmidt
operator on $\mathcal H_{(i)}$ in the basis $(e_{im})$. It need
not have finite support. For such arrays
we define $d_i$ and $d_i^\pm$ by the same nonnegative sums as for
$T\in\mathcal F_i$, allowing the value $+\infty$. We apply
Lemma~\ref{lem:variations-quadratic-forms} only to the corrected
finite matrices constructed below.

Since $\varphi$ is real, \eqref{eq:variations-mass} gives
\[
 \begin{aligned}
 \sum_{m,k\ge1}
 \overline{D_i[\varphi]_{mk}}(\widetilde D_i)_{mk}
 &=\sum_{m,k\ge1}
 \varphi\left(\frac{x_{ik}}{x_{im}}\right)w_{i,mk}\\
 &=\int_{(0,\infty)}\varphi(u)\,d\mu_i(u).
 \end{aligned}
\]
The sum converges absolutely because $\varphi$ is bounded and
$\mu_i$ is finite. In the real Hilbert space
$\mathcal K_i=L^2((0,\infty),\mu_i;\mathbb R)$ the last integral
equals $\langle\varphi,\mathbf1\rangle_{\mathcal K_i}$, where
$\mathbf1$ is the constant function with value one. In particular,
$D_i[\mathbf1]=D_i$.

\emph{Expressing the quadratic forms in terms of the ratio.}
For any entry with positive mass, putting $u=y/x$ gives
\[
 \frac{|(D_i)_{mk}|^2}{w_{i,mk}}=x^{1-\theta}\frac{\mathfrak d_\theta(z,1)}{\mathfrak d_\theta(u,z)} .
\]
In the sum defining $d_i(T)$, the coefficient of $|T_{mk}|^2$ is
$\mathfrak d_\theta(x,y)=x^{\theta-1}\mathfrak d_\theta(u,1)$.
The powers of $x$ cancel, so we obtain
\[
 d_i(D_i[\varphi])=\int\mathfrak q_i(u)\varphi(u)^2\,d\mu_i(u),
 \qquad
 \mathfrak q_i(u)=
 \frac{\mathfrak d_{\theta_i}(z_i,1)\mathfrak d_{\theta_i}(u,1)}
      {\mathfrak d_{\theta_i}(u,z_i)} .
\]
This weight is continuous and positive for $u>0$. Its limits at zero
and infinity are $z_i^{1-\theta_i}\mathfrak d_{\theta_i}(z_i,1)$
and $\mathfrak d_{\theta_i}(z_i,1)$, respectively. Thus it is
bounded above and below by positive constants.
For the two forms $d_i^\pm$ the factors are
$x^{1+\theta}/(xy)=x^{\theta-1}/u$ and $y^{1+\theta}/(xy)=x^{\theta-1}u^\theta$.
Thus $d_i^\pm(D_i[\varphi])=\int G_i^\pm\varphi^2\,d\mu_i$, where
\[
 (G_i^+(u),G_i^-(u))=\frac{\mathfrak q_i(u)}{\mathfrak d_{\theta_i}(u,1)}
 \begin{cases}
 (u^{-1},u^{\theta_i}),&i=1,2,\\
 (u^{\theta_i},u^{-1}),&i=3 .
 \end{cases}
\]
These last two integrals may be infinite.

\emph{Finite perturbations with vanishing first variation.}
Truncating $D_i[\varphi]$ may violate the trace condition in
Lemma~\ref{lem:variations-quadratic-forms}. We correct a single
diagonal entry and use centering to show that this correction tends
to zero.

Let $P_{i,M}$ be the orthogonal projection onto the span of the
first $M$ eigenvectors $e_{im}$. Since
$\Tr(X_i^{\theta_i}P_{i,1})=x_{i1}^{\theta_i}>0$, we can enforce
the trace condition by subtracting a multiple of $P_{i,1}$.
On the diagonal the ratio is one and
$(D_i)_{mm}=x_{im}\langle e_{im},ae_{im}\rangle$. Put
\[
 \begin{aligned}
 c_{i,M}
 &=x_{i1}^{-\theta_i}\varphi(1)
   \sum_{m=1}^M x_{im}^{s_i}\langle e_{im},ae_{im}\rangle,\\
 D_{i,M}[\varphi]
 &=P_{i,M}D_i[\varphi]P_{i,M}-c_{i,M}P_{i,1}.
 \end{aligned}
\]
Then $D_{i,M}[\varphi]\in\mathcal F_i$ and
$\Tr[X_i^{\theta_i}D_{i,M}[\varphi]]=0$. By Cauchy--Schwarz,
\[
 \sum_m x_{im}^{s_i}|\langle e_{im},ae_{im}\rangle|
 \le (\Tr X_i^{s_i})^{1/2}(\Tr[X_i^{s_i}a^*a])^{1/2}<\infty .
\]
Hence, by centering of the inputs for $i=1,2$ and
\eqref{eq:variations-centered-output} for $i=3$,
\[
 c_{i,M}\longrightarrow
 x_{i1}^{-\theta_i}\varphi(1)\Tr(aX_i^{s_i})=0 .
\]
If $\mu_i(\{1\})=0$, then $w_{i,mk}=0$ whenever $x_{im}=x_{ik}$.
By~\eqref{eq:variations-mass}, all such entries $(D_i)_{mk}$ vanish.
In particular, every diagonal entry vanishes, so $c_{i,M}=0$
regardless of the choice of $\varphi(1)$.

In each of the three norms $d_i^{1/2},(d_i^+)^{1/2},(d_i^-)^{1/2}$
for which the full array has finite norm, the tails tend to zero
by summability and the correction has norm $|c_{i,M}|$ times the
norm of $P_{i,1}$. Now take $i\ne j$ and bounded real Borel
functions $\varphi,\psi$. As the two corrected matrices converge
in the norms $d_i^{1/2}$ and $d_j^{1/2}$, respectively, bilinearity
and~\eqref{eq:variations-mixed-bound} show that the mixed terms
converge. We obtain
\[
 \left|\lim_{M,N\to\infty}b_{ij}
       (D_{i,M}[\varphi],D_{j,N}[\psi])\right|
 \le \|\mathfrak q_i^{1/2}\varphi\|_{\mathcal K_i}
      \|\mathfrak q_j^{1/2}\psi\|_{\mathcal K_j}.
\]

\emph{The operator of mixed variations.}
Since the weights $\mathfrak q_i$ are bounded, the estimate shows
that the limit depends only on the $L^2$ classes of $\varphi,\psi$.
By density it extends to a bounded real bilinear form on
$\mathcal K_i\times\mathcal K_j$. By the real
Riesz representation theorem we can write the limit as
$\langle\varphi,\mathsf B_{ij}\psi\rangle_{\mathcal K_i}$ for a
bounded operator $\mathsf B_{ij}:\mathcal K_j\to\mathcal K_i$.
Put $\mathsf B_{ii}=0$. Then $\mathsf B_{ji}=\mathsf B_{ij}^*$
by symmetry. On $\mathcal K=\bigoplus_{i=1}^3\mathcal K_i$ put
\[
 \mathsf B=(\mathsf B_{ij})_{i,j=1}^3,\qquad
 Q=\operatorname{diag}(\mathfrak q_i),\qquad K=Q-\mathsf B,
\]
where each $\mathfrak q_i$ acts by multiplication on $\mathcal K_i$.
For $\varphi=(\varphi_1,\varphi_2,\varphi_3)\in\mathcal K$ we have
\[
 \langle\varphi,K\varphi\rangle
 =\sum_i\int \mathfrak q_i\varphi_i^2\,d\mu_i
  -2\sum_{i<j}\langle\varphi_i,\mathsf B_{ij}\varphi_j\rangle_{\mathcal K_i}.
\]
First take bounded Borel functions $\varphi_i$ supported in a
compact subinterval of $(0,\infty)$. Insert $D_{i,M}[\varphi_i]$ in
\eqref{eq:variations-hessian} and~\eqref{eq:variations-grams}
and let $M\to\infty$. All three quadratic sums converge by the
tail estimates above. We obtain
\begin{equation}\label{eq:variations-form-order}
 0\le K,\qquad K\le\operatorname{diag}(\mathfrak q_i+G_i^\pm).
\end{equation}
The first inequality extends to all of $\mathcal K$ by density
since $K$ is bounded.
The weights $G_i^\pm$ can be unbounded near zero or infinity.
For a nonnegative multiplier $f$ on $\mathcal K_i$, the operator
domain consists of $\varphi\in\mathcal K_i$ with $f\varphi\in\mathcal K_i$,
and the form domain consists of those with $\sqrt f\,\varphi\in\mathcal K_i$.
For each sign the second inequality holds on the form domain
\[
 \left\{(\varphi_i)\in\mathcal K:
    \sum_i\int(\mathfrak q_i+G_i^\pm)|\varphi_i|^2\,d\mu_i<\infty\right\}.
\]
Indeed, on a compact subinterval of $(0,\infty)$ all weights are bounded.
Truncation in both ratio and function value approximates every vector
in this domain in its weighted norm.

\emph{The consequence of optical transport.}
We have turned the inequalities for perturbations into bounds on
$K$. We now use the equalities~\eqref{eq:variations-source-row}
and~\eqref{eq:variations-test-row}. Their left sides contain
$D_j=D_j[\mathbf1]$, so they determine how the mixed terms act on
the constant functions.

For $i\ne j$ and a bounded real Borel function $\varphi$, we want
to compute $\langle\varphi,\mathsf B_{ij}\mathbf1\rangle_{\mathcal K_i}$.
In the $j$th argument we use the correction $c_{j,N}$ for the constant
function $\mathbf1$. Fix $M$ and first send $N\to\infty$.
Since $P_{j,N}\to I$ strongly, $D_j\in S^1$ and $c_{j,N}\to0$,
the finite-rank approximation used in~\eqref{eq:notation-compress}
gives
\[
 D_{j,N}[\mathbf1]=P_{j,N}D_jP_{j,N}-c_{j,N}P_{j,1}\longrightarrow D_j
 \qquad\text{in trace norm}.
\]
For fixed $M$ we can therefore pass to the limit in the $j$th
argument by trace-norm continuity of $\Lambda_t$. For the outer
limit we use the convergent mixed terms defining $\mathsf B_{ij}$.
Thus
\[
 \begin{aligned}
 \langle\varphi,\mathsf B_{ij}\mathbf1\rangle_{\mathcal K_i}
 &=\lim_{M\to\infty}\lim_{N\to\infty}
   b_{ij}\bigl(D_{i,M}[\varphi],D_{j,N}[\mathbf1]\bigr)\\
 &=\frac1{C_{n,t}}\lim_{M\to\infty}
   \operatorname{Re}\Lambda_{ij}\bigl(D_{i,M}[\varphi]^*,D_j\bigr).
 \end{aligned}
\]
On system $i$, the absolutely convergent sum for
$\int\varphi\,d\mu_i$ and the vanishing correction give
\[
 \lim_{M\to\infty}\operatorname{Re}\Tr[D_{i,M}[\varphi]^*\widetilde D_i]
 =\int\varphi\,d\mu_i
 =\langle\varphi,\mathbf1\rangle_{\mathcal K_i}.
\]
For $\{i,j\}=\{1,2\}$, substitute $T=D_{i,M}[\varphi]$ in
\eqref{eq:variations-source-row}, take real parts, divide by
$C_{n,t}$ and pass to the limit. On the third system we apply
the same argument to \eqref{eq:variations-test-row} with
$T=D_{3,M}[\varphi]$. We obtain, respectively,
\[
 \begin{aligned}
 \langle\varphi,\mathsf B_{i3}\mathbf1-c_j\mathsf B_{ij}\mathbf1
   \rangle_{\mathcal K_i}
 &=c_i\langle\varphi,\mathbf1\rangle_{\mathcal K_i},\\
 \left\langle\varphi,\sum_{i=1}^2c_i\mathsf B_{3i}\mathbf1
   \right\rangle_{\mathcal K_3}
 &=\langle\varphi,\mathbf1\rangle_{\mathcal K_3}.
 \end{aligned}
\]
By density of bounded real Borel functions in the respective
spaces, we get the three vector identities
\[
 \mathsf B_{i3}\mathbf1-c_j \mathsf B_{ij}\mathbf1=c_i\mathbf1
 \quad(\{i,j\}=\{1,2\}),\qquad
 \sum_{i=1}^2c_i \mathsf B_{3i}\mathbf1=\mathbf1 .
\]
Since $\mathsf B_{ii}=0$, these are precisely the three components of
$\mathsf B v=-v$ for $v=(-c_1\mathbf1,-c_2\mathbf1,\mathbf1)$.
Since $K=Q-\mathsf B$, we conclude that
\[
 Kv=(I+Q)v .
\]

\subsection{A spectral criterion for thermal optimality}\label{subsec:proof-criterion}

If any of the three measures has positive mass, then $v\ne0$.
The equation $Kv=(I+Q)v$ would therefore imply that
$(I+Q)^{-1}K$ has eigenvalue one. We want to exclude this possibility
using the two upper bounds on $K$ in~\eqref{eq:variations-form-order}.
To do so we first put the equation and the bounds in a common form.

\emph{A fixed vector.}
Since $K\ge0$, its quadratic form is $\langle b,Kb\rangle=\|K^{1/2}b\|^2$.
On a single summand the mixed terms vanish, so its inclusion
$\iota_i:\mathcal K_i\to\mathcal K$ satisfies
\[
 \|K^{1/2}\iota_i\varphi\|^2
 =\langle\varphi,\mathfrak q_i\varphi\rangle
 =\|\mathfrak q_i^{1/2}\varphi\|^2 .
\]
Consequently $V_i=K^{1/2}\iota_i\mathfrak q_i^{-1/2}$ is an isometry
from $\mathcal K_i$ into $\mathcal K$. Set $\xi=K^{1/2}v$, so
$Kv=K^{1/2}\xi$. The identity $Kv=(I+Q)v$ therefore gives
$v=(I+Q)^{-1}Kv=(I+Q)^{-1}K^{1/2}\xi$. Applying $K^{1/2}$ yields
\[
 \xi=K^{1/2}(I+Q)^{-1}K^{1/2}\xi
    =\sum_i V_i\frac{\mathfrak q_i}{1+\mathfrak q_i}V_i^*\xi .
\]
For the last equality, expand $(I+Q)^{-1}$ on its three summands and use
$K^{1/2}\iota_i=V_i\mathfrak q_i^{1/2}$. The multiplier in each summand
is $k_i=\mathfrak q_i/(1+\mathfrak q_i)$. In particular, the operator
fixing $\xi$ is positive. Moreover,
\[
 \|\xi\|^2=\langle v,Kv\rangle
 =\sum_i b_i\int(1+\mathfrak q_i)\,d\mu_i
 \ge\sum_i b_i\mu_i((0,\infty)).
\]
Thus $\xi\ne0$ whenever a thermal equation fails for the chosen mode.

\emph{The two bounds on the isometries.}
Put $S_\pm=\operatorname{diag}(\mathfrak q_i+G_i^\pm)$.
Since each $\mathfrak q_i$ is bounded below by a positive constant,
$S_\pm^{-1/2}$ is bounded and maps into the form domain of $S_\pm$.
Applying~\eqref{eq:variations-form-order} to $S_\pm^{-1/2}b$ for
$b\in\mathcal K$, we obtain $\|K^{1/2}S_\pm^{-1/2}b\|\le\|b\|$.
We can write this contraction as
\[
 K^{1/2}S_\pm^{-1/2}
 =\sum_i V_i\left(\frac{\mathfrak q_i}{\mathfrak q_i+G_i^\pm}\right)^{1/2}\iota_i^*.
\]
Multiplying this contraction by its adjoint and using the orthogonality
of the ranges of the inclusions $\iota_i$, we obtain
\[
 \sum_i V_i\frac{\mathfrak q_i}{\mathfrak q_i+G_i^\pm}V_i^*\le I .
\]
To identify the weights, recall that $G_i^\pm/\mathfrak q_i$ is
either $u^{-1}/\mathfrak d_{\theta_i}(u,1)$ or $u^{\theta_i}/\mathfrak d_{\theta_i}(u,1)$. In the first
case the multiplier above is $u\,\mathfrak d_{\theta_i}(u,1)/(1+u\,\mathfrak d_{\theta_i}(u,1))$.
In the second it is $\mathfrak d_{\theta_i}(u,1)/(u^{\theta_i}+\mathfrak d_{\theta_i}(u,1))$.

We collect the four functions just obtained. For $u>0$ they are
\begin{equation}\label{eq:variations-multipliers}
\begin{aligned}
 \mathfrak q_i(u)&=\frac{\mathfrak d_{\theta_i}(z_i,1)\mathfrak d_{\theta_i}(u,1)}{\mathfrak d_{\theta_i}(u,z_i)},
 & k_i(u)&=\frac{\mathfrak q_i(u)}{1+\mathfrak q_i(u)},\\
 A_i(u)&=\frac{u(u^{\theta_i}-1)}{u^{1+\theta_i}-1},
 & B_i(u)&=\frac{A_i(u)}{u}.
\end{aligned}
\end{equation}
Write $k_{\theta,z}$ for $k_i$ when $(\theta_i,z_i)=(\theta,z)$.
At $u=1$ take $A_i(1)=B_i(1)=\theta_i/(1+\theta_i)$. All four
multipliers extend continuously to $[0,\infty]$. The endpoint pairs
$(A_i,B_i)$ are $(0,1)$ at zero and $(1,0)$ at infinity, and
$\mathfrak q_i(0)=\mathfrak d_{\theta_i}(z_i,1)z_i^{1-\theta_i}$,
$\mathfrak q_i(\infty)=\mathfrak d_{\theta_i}(z_i,1)$. The order of the two weights
is the one inherited from the transposes on the input references.
Thus we put
\[
 (h_i^+,h_i^-)=
 \begin{cases}
 (A_i,B_i),& i=1,2,\\
 (B_i,A_i),& i=3 .
 \end{cases}
\]
The two bounds now read $\sum_i V_i h_i^\pm V_i^*\le I$, with
$h_i^\pm$ acting by multiplication.

\emph{A bound independent of the maximizer.}
Write $s=(s_i)_{i=1}^3$ and $z=(z_i)_{i=1}^3$.
Once the thermal ratios $z_i$, the maximizing triple and the mode
are fixed, the measures $\mu_i$ obtained from~\eqref{eq:variations-mass}
and hence the spaces $\mathcal K_i$ are determined.
The weights in~\eqref{eq:variations-multipliers}, however, depend only on $s$ and $z$.
We now keep only $s$ and $z$ fixed. We want a bound that applies to
every family of spaces, spectral measures and isometries satisfying
the same two inequalities.

For real Hilbert spaces $\mathcal K_i,\mathcal K$, let $\mathsf E_i$ be a
projection-valued measure on the Borel sets of $[0,\infty]$
acting on $\mathcal K_i$, with
$\mathsf E_i([0,\infty])=I_{\mathcal K_i}$, and let
$V_i:\mathcal K_i\to\mathcal K$ be an isometry. For every bounded
real-valued Borel function $b$ on $[0,\infty]$, write
$b(\mathsf E_i)=\int b(u)\,d\mathsf E_i(u)$.
This calculus preserves order since for $b\ge0$ and $h\in\mathcal K_i$
we have $\langle h,b(\mathsf E_i)h\rangle
=\int b(u)\,d\langle h,\mathsf E_i(u)h\rangle\ge0$.
Let $\mathsf E=(\mathsf E_i)_{i=1}^3$ and
$V=(V_i)_{i=1}^3$. The positive operator to be bounded is
$\mathcal T_{\mathsf E,V}=\sum_{i=1}^3 V_i k_i(\mathsf E_i)V_i^*$ on $\mathcal K$.
With $\|\cdot\|$ denoting the Hilbert norm on vectors and its induced
operator norm on maps, set
\begin{equation}\label{eq:variations-gamma}
 \Gamma(s,z)=\sup\left\{
  \|\mathcal T_{\mathsf E,V}\|\;\bigg|\;
  \sum_{i=1}^3 V_i h_i^\pm(\mathsf E_i)V_i^*\le I_{\mathcal K}
  \ \text{for both signs}\right\},
\end{equation}
where the supremum ranges over all the spaces $\mathcal K_i,\mathcal K$,
measures $\mathsf E_i$ and isometries $V_i$ satisfying both inequalities.
We call such a family \emph{admissible} and the two inequalities the
\emph{Gram bounds}. We allow $\mathcal K_i=\{0\}$. The ranges of the
$V_i$ need not be orthogonal.

In our construction, $\mathcal K_i=L^2((0,\infty),\mu_i;\mathbb R)$,
$\mathcal K=\bigoplus_i\mathcal K_i$ and
$\mathsf E_i(\Omega)\varphi=\mathbf1_\Omega\varphi$, with no mass at
the endpoints. For these data, $\mathcal T_{\mathsf E,V}\xi=\xi$.
Thus a bound $\Gamma(s,z)<1$ forces $\xi=0$ for each mode.

\begin{theorem}[A criterion for thermal optimality]\label{thm:grams}
Suppose $0<\lambda<1$, $t>0$, $1<p,q,r<\infty$ and $\delta>0$.
Let $F\in(0,\infty)^3$ satisfy~\eqref{eq:variations-calibration}
and set $s=(p,q,r')$, $z_i=\zeta(F_i)$ for $i=1,2,3$.
If $\Gamma(s,z)<1$, then, for every $n\ge1$,
\[
 C_{n,t}=\left[\frac{h_p(F_1)h_q(F_2)}
 {h_r(t+b_1F_1+b_2F_2)}\right]^n=G_t^n
\]
and every centered positive unit triple attaining $C_{n,t}$ satisfies
$X_i=T_{s_i}(F_i)$ for $i=1,2,3$.
\end{theorem}

\begin{proof}
Choose any centered positive maximizing triple, which exists by
Theorem~\ref{thm:attain}. For each mode the construction above gives
an admissible family $(\mathsf E_i,V_i)$ and a vector $\xi$ satisfying
\[
 \|\xi\|=\|\mathcal T_{\mathsf E,V}\xi\|\le\Gamma(s,z)\|\xi\|.
\]
Since $\Gamma(s,z)<1$, we have $\xi=0$. The lower bound on
$\|\xi\|^2$ and $b_i>0$ imply that every $\mu_i$ vanishes.
By~\eqref{eq:variations-mass}, all entries of $D_i$ vanish.
The products defining $D_i$ extend to trace-class operators, so
equality of the entries gives the operator identities
\[
 a_jX_i=z_iX_i a_j\qquad (1\le j\le n,\ i=1,2,3).
\]

We now return to the number basis of Section~\ref{subsec:ladder} and write
$(X_i)_{\mathbf k,\boldsymbol\ell}
=\langle\mathbf k|X_i|\boldsymbol\ell\rangle$ for
$\mathbf k,\boldsymbol\ell\in\mathbb N_0^n$. For $k_j\ge1$, evaluate
$\langle\mathbf k-\mathbf e_j|(a_jX_i-z_iX_i a_j)|\boldsymbol\ell\rangle=0$.
By the ladder formulas we obtain
\[
 \sqrt{k_j}\,(X_i)_{\mathbf k,\boldsymbol\ell}
      =z_i\sqrt{\ell_j}\,(X_i)_{\mathbf k-\mathbf e_j,\boldsymbol\ell-\mathbf e_j}
      \qquad (k_j\ge1),
\]
where $\mathbf e_j$ is the $j$th unit multi-index and an entry with a
negative index is zero. If $k_j>\ell_j$, iterating $\ell_j$
times reduces the entry to a multiple of one whose column index has
$j$th coordinate zero and whose row index has positive $j$th coordinate.
Applying the recurrence once more makes this entry zero. Self-adjointness treats $k_j<\ell_j$. On the
diagonal the recurrence and $\|X_i\|_{s_i}=1$ give
\[
 (X_i)_{\mathbf k,\boldsymbol\ell}
 =\mathbf1_{\{\mathbf k=\boldsymbol\ell\}}\,(X_i)_{\mathbf 0,\mathbf 0}z_i^{|\mathbf k|_1},\qquad
 X_i=\left(\frac{\tau_{F_i}}{\|\tau_{F_i}\|_{s_i}}\right)^{\otimes n}
 \quad(i=1,2,3).
\]
The input and test operators are therefore all thermal products.
Write $U=t+b_1F_1+b_2F_2$. By~\eqref{eq:crossing-thermal-output}
the output is proportional to $\tau_U^{\otimes n}$. Consequently
\[
 \begin{aligned}
 C_{n,t}=\Lambda_t(X_1,X_2,X_3)
 &\le\|X_3\|_{r'}\,\|\Phi_t(X_1,X_2)\|_r\\
 &=\left[\frac{h_p(F_1)h_q(F_2)}{h_r(U)}\right]^n
 \le G_t^n\le C_{n,t} .
 \end{aligned}
\]
Here we used Schatten H\"older (Section~\ref{subsec:schatten}), the definition of $G_t$ and the
thermal lower bound~\eqref{eq:crossing-thermal-lower}, respectively.
Thus equality holds throughout.
\end{proof}

\subsection{The operator inequality used in the proof}\label{subsec:spectral-estimate}

To apply Theorem~\ref{thm:grams}, it suffices to take the positive
solution of~\eqref{eq:variations-calibration} obtained from any
maximizing thermal pair and its norming test in
Section~\ref{subsec:thermal-choice}. For each such choice the following
estimate is uniform over the spaces, spectral measures and isometries
in~\eqref{eq:variations-gamma}, independently of the number of modes.

\begin{theorem}[Strict operator bound]\label{thm:strict-bound}
Let $0<\lambda<1$, $t>0$, $1<p,q,r<\infty$ and $\delta>0$.
Choose any maximizing pair $(F_1,F_2)$ in the definition of $G_t$.
As in Section~\ref{subsec:thermal-choice}, set
\[
 U=t+\lambda F_1+(1-\lambda)F_2,\qquad F_3=J_{r-1}(U),\qquad
 \mathcal Z=1+U+F_3 .
\]
For $s=(p,q,r')$ and $z_i=\zeta(F_i)$, every admissible family
in~\eqref{eq:variations-gamma} satisfies
\begin{equation}\label{eq:strict-operator}
  0\le\sum_{i=1}^3 V_i k_i(\mathsf E_i)V_i^*
   \le\left(1-\frac{t}{2\mathcal Z}\right) I_{\mathcal K}.
\end{equation}
In particular, $\Gamma(s,z)\le 1-t/(2\mathcal Z)<1$.
\end{theorem}

We defer the entire proof of Theorem~\ref{thm:strict-bound} to
Sections~\ref{sec:06-low}--\ref{sec:09-receiver}. We first deduce
the results of Section~\ref{sec:main}.

\section{Proof of the sharp quantum Young inequality}\label{sec:10-young}

\subsection{The strict range and the removal of noise}

\begin{proof}[Proof of Theorem~\ref{thm:introduction-main}]
Fix $n\ge1$, $1\le p,q,r<\infty$ and a nondegenerate gain $\lambda$.
Suppose $\delta>0$. We first prove $C_{n,t}=G_t^n$ for every $t>0$,
including the cases $p=1$ or $q=1$. We then pass to $t=0$.

\emph{Positive noise and interior orders.}
Let $t>0$ and $1<p,q,r<\infty$. For $0<\lambda<1$,
choose any pair $(F_1,F_2)$ attaining $G_t$ and take the mean
$F_3$ of the thermal norming test as in Section~\ref{subsec:thermal-choice}.
All three means are positive and satisfy~\eqref{eq:variations-calibration}. Theorem~\ref{thm:strict-bound}
gives $\Gamma(s,z)<1$, so Theorem~\ref{thm:grams} yields
$C_{n,t}=G_t^n$ for every $n\ge1$. For
$\lambda>1$, exchanging the first input with the test as in
Proposition~\ref{prop:cross} preserves $\delta$ by
Section~\ref{subsec:case-split}. The passive identity at gain
$1/\lambda$ therefore gives
\begin{align*}
 C_{n,t}(p,q,r,\lambda)
 &=\lambda^{-n} C_{n,t/\lambda}(r',q,p',1/\lambda)\\
 &=\lambda^{-n} G_{t/\lambda}(r',q,p',1/\lambda)^n
 =G_t(p,q,r,\lambda)^n .
\end{align*}

\emph{When an input order equals one.}
Suppose either $p=1$ or $q=1$. Then $r>1$.
For finite Hermite matrices, the input norms are continuous in the
orders. We must also justify taking the limit through the supremum
that defines $G_t$. Fix $t>0$ and choose $p_j,q_j>1$ tending to $p,q$, keeping
any input order already greater than one fixed. For large $j$ we have
$1/p_j+1/q_j-1-1/r\ge\delta/2$. By~\eqref{eq:young-tail}, the
thermal quotients at $(p_j,q_j)$ for these $j$ and at $(p,q)$ are bounded by
$K(1+E+F)^{-\delta/2}$ for a common $K$. Choose $R$ so large that
\[
 K(1+R)^{-\delta/2}<1/h_r(d+t).
\]
The right side is their common value at $(0,0)$. We may therefore
take all these suprema over the same compact triangle
$E,F\ge0$, $E+F\le R$. Joint continuity in the means and orders
gives uniform convergence on this triangle. Hence
\[
 G_t(p_j,q_j,r,\lambda)\longrightarrow G_t(p,q,r,\lambda).
\]
For $X,Y\in\Fcore$, continuity of the finite sums defining their
Schatten norms therefore yields
\[
 \|\Phi_t(X,Y)\|_r
 \le\lim_{j\to\infty}G_t(p_j,q_j,r,\lambda)^n\|X\|_{p_j}\|Y\|_{q_j}
 =G_t^n\|X\|_p\|Y\|_q .
\]

We can compute $C_{n,t}$ on $\Fcore$ by~\eqref{eq:notation-compress}
and~\eqref{eq:young-trace-compat}. Taking the supremum and using
\eqref{eq:crossing-thermal-lower} gives the same identity at unit input orders.

\emph{Removal of the noise.}
Fix $X,Y\in\Fcore$ and write $Z=\Mix(X,Y)$. We need only the
convergence of this one output under Gaussian averaging. For
$(\mathbf q,\mathbf p)\sim\mathsf P_1$ put
$\gamma=(\mathbf q+i\mathbf p)/\sqrt2$. Trace-norm continuity of Weyl
conjugation and domination by $2\|Z\|_1$ give
\begin{equation}\label{eq:notation-heat-limit}
 \|\mathcal N_t Z-Z\|_r
 \le\|\mathcal N_t Z-Z\|_1
 \le\mathbb E\big\|\alpha_{\sqrt t\,\gamma}(Z)-Z\big\|_1
 \longrightarrow0 \quad(t\downarrow0).
\end{equation}
For $1\le r<\infty$, unitary invariance and the triangle inequality
give $\|\mathcal N_t Z\|_r\le\|Z\|_r$ for $Z\in S^1$.
Thus $C_{n,t}\le C_{n,0}$. Conversely, for fixed
nonzero $X,Y\in\Fcore$ the norm quotient at $t=0$ is the limit of the
quotients at $t>0$ by~\eqref{eq:notation-heat-limit}. Taking the
supremum over input pairs gives the first identity below. For fixed thermal means $E,F$, the thermal quotient
in~\eqref{eq:notation-constants} increases to its zero-noise value as
$t\downarrow0$, since $h_r$ is nondecreasing and continuous.
Taking the suprema over $(E,F)$ and $t>0$ in either order yields
\begin{equation}\label{eq:notation-remove-heat}
 C_{n,0}=\sup_{t>0}C_{n,t},\qquad G_0=\sup_{t>0}G_t .
\end{equation}

We therefore obtain
\[
 C_{n,0}=\sup_{t>0}G_t^n=\left(\sup_{t>0}G_t\right)^n=G_0^n .
 \qedhere
\]
\end{proof}

\subsection{The remaining orders and the bounded extension}

\begin{proof}[Proof of Theorem~\ref{thm:young}]
For $\delta>0$ the preceding proof gives the identity for every
$t\ge0$ and~\eqref{eq:young-tail} gives attainment by thermal products.
At $\delta=0$ the same estimate gives $G_t<\infty$ but no decay.
We therefore approach the critical surface from a direction in
which every thermal quotient is bounded by its limiting value.

\emph{The critical case.}
Fix $t\ge0$ and vary only the output order. For $r_j=r+1/j$, $j\ge1$,
we have $1/p+1/q-1-1/r_j=1/r-1/r_j>0$. Thus the strict case applies, including
when one or both input orders equal one. For every $u\ge0$,
$1/h_{r_j}(u)=\|\tau_u\|_{r_j}\le\|\tau_u\|_r=1/h_r(u)$.
Taking $u=H_\lambda(E,F)+t$ and optimizing over $E,F$ gives $G_t(p,q,r_j,\lambda)\le G_t(p,q,r,\lambda)$.
For $X,Y\in\Fcore$ put $Z=\Phi_t(X,Y)\in S^1$. The output need
not have finite rank. For example, at $t>0$ the vacuum pair gives a
thermal output of infinite rank. For any singular value $u$ of $Z$,
we have $0\le u\le\|Z\|_1$ and $1\le r_j\le r+1$. Hence
\[
 u^{r_j}\le\max\{1,\|Z\|_1^r\}\,u .
\]
The right side is summable over the singular values, counted with
multiplicity. By dominated convergence and the strict case we obtain
\begin{align*}
 \|Z\|_r&=\lim_{j\to\infty}\|Z\|_{r_j}\\
 &\le\limsup_{j\to\infty} G_t(p,q,r_j,\lambda)^n\|X\|_p\|Y\|_q
 \le G_t(p,q,r,\lambda)^n\|X\|_p\|Y\|_q.
\end{align*}
This argument includes $r=1$, for which $\delta=0$ forces $p=q=1$.
Taking the supremum over inputs of unit norm in $\Fcore$ gives $C_{n,t}\le G_t^n$
by~\eqref{eq:young-trace-compat}. The reverse inequality
is~\eqref{eq:crossing-thermal-lower}.

\emph{Unboundedness for $\delta<0$.}
For a nondegenerate gain and $t\ge0$, set $E=F=u$.
The bounds in~\eqref{eq:young-growth} give
\[
 \frac{h_p(u)h_q(u)}{h_r(t+H_\lambda(u,u))}
 \ge \frac{(1+u)^{1/p'+1/q'}}
      {r^{1/r}(1+d+t+(b_1+b_2)u)^{1/r'}}.
\]
For $\delta<0$ this lower bound grows as a positive constant times
$u^{-\delta}$. Thus $G_t=\infty$, and \eqref{eq:crossing-thermal-lower}
gives $C_{n,t}=\infty$.

\emph{Extension by density.}
The finite Hermite matrices are dense in each input space
by~\eqref{eq:notation-compress}. Whenever $C_{n,t}<\infty$, bilinearity gives
\begin{align*}
 \|\Phi_t(X,Y)-\Phi_t(\widetilde X,\widetilde Y)\|_r
 \le C_{n,t}\bigl(\|X-\widetilde X\|_p\|Y\|_q+
                    \|\widetilde X\|_p\|Y-\widetilde Y\|_q\bigr)
\end{align*}
for finite Hermite matrices. Completeness of $S^r$ (Section~\ref{subsec:schatten}) gives a
unique bounded bilinear extension. Its norm is $C_{n,t}$ since finite
Hermite matrices are dense in each input space. For $X,Y\in S^1$, let
$X_m,Y_m$ denote their number-basis compressions. By continuity of the
extension, $\Phi_t(X_m,Y_m)$ tends to its value at $(X,Y)$ in $S^r$.
By~\eqref{eq:young-trace-compat} the same outputs tend to
$\mathcal M_{\lambda,t}(X\otimes Y)$ in trace norm, hence in $S^r$.
The two limits agree.
\end{proof}

\subsection{Maximizers at positive noise}

Suppose $t>0$, $1<p,q,r<\infty$, $\delta>0$ and
$\lambda\in(0,1)\cup(1,\infty)$. We now use the equality statement of Theorem~\ref{thm:grams}
and the exchange of Section~\ref{subsec:exchange} to identify all
positive maximizing triples. This also identifies all positive
maximizing input pairs. Indeed, for such a pair $(X_1,X_2)$ of
unit norms, $Z=\Phi_t(X_1,X_2)$ is the $S^r$ limit of the positive
outputs of the number-basis compressions. Hence $Z\ge0$ and
$\|Z\|_r=C_{n,t}>0$. Adjoining the norming test
$X_3=Z^{r-1}/\|Z\|_r^{r-1}$ from Section~\ref{subsec:schatten}
gives a positive maximizing triple. Conversely, the inputs of
any such triple attain the norm by Schatten H\"older.

\begin{corollary}[Equality at positive Gaussian noise]\label{cor:receiver-rigidity}
Let $n\ge1$, $\lambda\in(0,1)\cup(1,\infty)$, $t>0$ and
$1<p,q,r<\infty$, with $\delta>0$.
Here $(s_1,s_2,s_3)=(p,q,r')$. In~\eqref{eq:notation-trilinear} we use
the extension $\Phi_t:S^p\times S^q\to S^r$ of Theorem~\ref{thm:young},
so $\Lambda_t$ is continuous on $S^p\times S^q\times S^{r'}$ by Schatten H\"older.
The thermal quotient defining $G_t$ has a unique maximizing pair
$(F_1,F_2)\in(0,\infty)^2$. Put
$U=t+H_\lambda(F_1,F_2)$ as in~\eqref{eq:crossing-thermal-output}
and $F_3=J_{r-1}(U)$, the mean of the thermal norming test for output mean $U$.
A positive unit triple attains $C_{n,t}$ exactly when
$X_i=\alpha_{\gamma_i}(T_{s_i}(F_i))$ for $i=1,2,3$, where
$\gamma_1,\gamma_2\in\mathbb C^n$ and
\[
 \gamma_3=
 \begin{cases}
 \sqrt\lambda\,\gamma_1+\sqrt{1-\lambda}\,\gamma_2,&0<\lambda<1,\\
 \sqrt\lambda\,\gamma_1+\sqrt{\lambda-1}\,\overline{\gamma_2},&\lambda>1 .
 \end{cases}
\]
\end{corollary}

\begin{proof}
\emph{The beam splitter.}
Suppose $0<\lambda<1$. Choose a maximizing thermal pair and
its norming test as in Section~\ref{subsec:thermal-choice}.
Theorem~\ref{thm:strict-bound} gives $\Gamma(s,z)<1$. By
Theorem~\ref{thm:attain} we can center any positive maximizing
triple by compatible displacements. Theorem~\ref{thm:grams}
identifies the resulting triple with $(T_{s_i}(F_i))_{i=1}^3$.
Conversely, this triple attains the norm by
\eqref{eq:crossing-thermal-output} and~\eqref{eq:crossing-thermal-test},
and compatible displacements preserve the value
by~\eqref{eq:attainment-covariance}.
Any other maximizing thermal pair with its norming test would already
be centered. Hence its operators agree with these three. The ratio
of a one-photon diagonal entry to the vacuum entry in $T_s(E)$ is
$\zeta(E)$, so the means are unique.

\emph{The amplifier.}
For $\lambda>1$, put $w=1/\lambda$. We return to the number-basis
transpose $Y^{\mathsf T}=JY^*J$ of Section~\ref{subsec:exchange}.
As in Proposition~\ref{prop:cross}, we use $\Theta Y=\Pi Y^{\mathsf T}\Pi$
to transfer the norm and its equality conditions. The map
\[
 (X_1,X_2,X_3)\longmapsto (X_3,\Theta X_2,X_1)
\]
is an isometric bijection of positive unit triples from orders
$(p,q,r')$ to $(r',q,p)$. Displaying the gain in $\Lambda_t$,
we obtain from~\eqref{eq:crossing-trilinear} for finite Hermite matrices
\[
 \Lambda_{t,\lambda}(X_1,X_2,X_3)
 =\lambda^{-n}\Lambda_{t/\lambda,w}(X_3,\Theta X_2,X_1).
\]
Both sides are continuous in the three Schatten norms, so the identity
extends by~\eqref{eq:notation-compress} to $S^p\times S^q\times S^{r'}$.
Since Proposition~\ref{prop:cross}
gives the same factor $\lambda^{-n}$ between the norms, the map is a
bijection between the two sets of maximizing triples.

The passive problem has input orders $r',q$ and output order $p'$.
Write $(F_3,F_2)$ for the unique pair attaining
$G_{t/\lambda}(r',q,p',w)$ and $F_1$ for the mean of its norming test. Since $\Theta$ fixes every $T_s(E)$, the
inverse map gives an active maximizing thermal triple with means
$(F_1,F_2,F_3)$.
Its inputs attain $G_t$, since the $n$th power of their thermal quotient
lies between the triple value $C_{n,t}$ and $G_t^n$, which agree by the
passive result and Proposition~\ref{prop:cross}.
Conversely, adjoining the thermal norming test to any maximizing
active thermal pair gives a triple that maps to a centered passive
maximizer. Uniqueness on the passive side thus fixes all three means.
In particular, the choice of test in~\eqref{eq:crossing-thermal-test}
gives $F_3=J_{r-1}(U)$.

To recover the displacement parameters, we use
$D(\gamma)^{\mathsf T}=D(-\overline\gamma)$. Since transposition
reverses the order of the factors, we obtain
\[
 (\alpha_\gamma X)^{\mathsf T}
 =D(\overline\gamma)X^{\mathsf T}D(\overline\gamma)^*,
 \qquad
 \Theta(\alpha_\gamma X)=\alpha_{-\overline\gamma}(\Theta X),
\]
where the second equality follows from $\Pi D(\gamma)\Pi=D(-\gamma)$.
The passive displacement relation for $(X_3,\Theta X_2,X_1)$ gives
\[
 \gamma_1=\sqrt w\,\gamma_3-\sqrt{1-w}\,\overline{\gamma_2}
 \quad\Longleftrightarrow\quad
 \gamma_3=\sqrt\lambda\,\gamma_1+\sqrt{\lambda-1}\,\overline{\gamma_2} .
\]
Together with the bijection of maximizers this proves both directions.
\end{proof}

\subsection{Zero noise and the critical surface}

\paragraph{A symmetry at zero noise.}
For $t>0$, $1<p,q,r<\infty$ and $\delta>0$,
Corollary~\ref{cor:receiver-rigidity} characterizes the positive
maximizing triples. At zero noise, a beam splitter admits
another symmetry. Even a centered maximizing pair need not be thermal.

Fix $0<\lambda<1$, $1<p,q\le2\le r<\infty$ and $\delta>0$.
Take $n=1$, $X,Y\in S^1(\mathcal H_1)$ and $v\in\mathbb R$.
Define the unitary $U_v$ on $L^2(\mathbb R)$ by
$(U_v f)(x)=e^{-v/2}f(e^{-v}x)$ and put $\mathcal S_v(X)=U_v X U_v^*$.
Then $U_v^*Q_1U_v=e^vQ_1$ and $U_v^*P_1U_v=e^{-v}P_1$. Hence
$\chi_{\mathcal S_v(X)}(z)=\chi_X(e^{-v}\Re z+i e^v\Im z)$.
The two real beam-splitter coefficients commute with this change of
variable, so~\eqref{eq:crossing-char} gives
\[
 \mathcal B_{\lambda,1}(\mathcal S_v(X),\mathcal S_v(Y))
 =\mathcal S_v(\mathcal B_{\lambda,1}(X,Y)).
\]
By~\eqref{eq:young-tail} we can choose finite means $E,F$ attaining
$G_0$. By Theorem~\ref{thm:introduction-main}, the pair
$(T_p(E),T_q(F))$ attains $C_{1,0}$. Since all three Schatten norms
are invariant under unitary conjugation (Section~\ref{subsec:schatten}), the squeezed pair also
attains $C_{1,0}$. To check centering in the sense of
Section~\ref{sec:main}, observe that
$(\mathcal S_v(T_p(E)))^p=\mathcal S_v(\tau_{J_p(E)})$ by
Section~\ref{subsec:thermal-choice}, and similarly for the second input.
The quadrature identities above preserve the vanishing first moments
of both states. Normalizing $\mathcal S_v(T_p(E))$
by its trace gives $\mathcal S_v(\tau_E)$, with variances $e^{2v}(E+1/2)$ and $e^{-2v}(E+1/2)$ in
$Q_1$ and $P_1$, respectively. For $v\ne0$ these variances are unequal. Since displacement
preserves each variance, no displaced thermal state has this property.
Thus a common squeeze produces centered maximizers outside the family
of displaced thermal pairs.

\paragraph{The two degenerate gains at zero noise.}
Return to arbitrary $n\ge1$, $1\le p,q,r<\infty$ and $X,Y\in S^1(\Fock)$.
At $\lambda=0$, $\Mix(X,Y)=(\Tr X)Y$. When $p=1$ and $q\le r$,
the inequalities $|\Tr X|\le\|X\|_1$ and $\|Y\|_r\le\|Y\|_q$
give norm at most one, and the vacuum pair attains one. When $p>1$,
the thermal quotient at $F=0$ equals $h_p(E)\to\infty$. When $p=1$
and $q>r$, \eqref{eq:young-growth} gives
$h_q(F)/h_r(F)\ge r^{-1/r}(1+F)^{1/r-1/q}\to\infty$.
Equation~\eqref{eq:crossing-thermal-lower} gives divergence in both cases.
At $\lambda=1$, the identity $\Mix(X,Y)=X\Tr Y$ gives norm one
for $q=1$ and $p\le r$ and infinite norm otherwise, by exchanging the
inputs. In either finite case the thermal lower bound and the vacuum
trial give $1\le G_0^n\le C_{n,0}=1$. The same density argument as
in the proof of Theorem~\ref{thm:young} gives the bounded extension.

\begin{remark}[The passive critical face]\label{rem:young-critical}
Let $0<\lambda<1$, $1<p,q\le2\le r<\infty$, and
$1/p+1/q=1+1/r$. In this range the thermal formula gives the
Qiu--Xiong constant~\cite[Corollary~5.6]{QX26},
\begin{equation}\label{eq:young-critical-explicit}
 G_0=\frac{(A_pA_q/A_r)^2}{\lambda^{1/p'}(1-\lambda)^{1/q'}},
\end{equation}
where $A_s$ is as in~\eqref{eq:classical-young-review}.
Indeed, writing $a=1/p'$, $b=1/q'$ and $c=1/r'=a+b$, we have
\[
 h_s(E)^s=s\int_0^1(E+v)^{s-1}\,dv .
\]
By Jensen's inequality this is at most $s(E+1/2)^{s-1}$ for
$1<s\le2$ and at least $s(E+1/2)^{s-1}$ for $s\ge2$. Put
$x=E+1/2$ and $y=F+1/2$. These bounds followed by weighted
arithmetic--geometric mean applied to $c\lambda x/a$ and
$c(1-\lambda)y/b$ with weights $a/c,b/c$ give
\begin{align*}
 \frac{h_p(E)h_q(F)}{h_r(\lambda E+(1-\lambda)F)}
 &\le\frac{p^{1/p}q^{1/q}}{r^{1/r}}\,
      \frac{x^a y^b}{(\lambda x+(1-\lambda)y)^c}\\
 &\le\frac{p^{1/p}q^{1/q}}{r^{1/r}}
     \left(\frac{a}{c\lambda}\right)^a
     \left(\frac{b}{c(1-\lambda)}\right)^b .
\end{align*}
Since $a^a=(p')^{-1/p'}$, $b^b=(q')^{-1/q'}$ and $c^c=(r')^{-1/r'}$, the last
expression is the right-hand side of~\eqref{eq:young-critical-explicit}.
The integral formula gives $h_s(E)\sim s^{1/s}E^{1-1/s}$ as
$E\to\infty$. Taking $E=La/\lambda$ and $F=Lb/(1-\lambda)$
makes the quotient tend to this bound as $L\to\infty$.
For finite $E,F$, at least one of the Jensen inequalities is strict,
since the critical relation precludes $p=q=r=2$. Thus no pair of finite
thermal means attains this supremum. The variational identity
$C_{n,0}=G_0^n$ in Theorem~\ref{thm:young} holds on the whole
critical surface. This includes passive mixing with $r<2$, $p>2$ or
$q>2$, and every active gain $\lambda>1$. Formula~\eqref{eq:young-critical-explicit}
evaluates that identity in the stated Hausdorff--Young range.
\end{remark}

\section{Proof of the entropy photon-number inequalities}\label{sec:epni}

\begin{proof}[Proof of Corollaries~\ref{cor:epni} and~\ref{cor:epni-active}]
Fix $n\ge1$ and either $0<\lambda<1$ or $\lambda>1$. Let
$\rho_1,\rho_2$ be independent input states and
$\rho_3=\Mix(\rho_1,\rho_2)$, without output noise. Write $\bar S_i=S(\rho_i)/n$ for the entropy per mode
of system~$i$, where $i=1,2,3$.
If $\bar S_3=\infty$, the desired inequality holds in the extended reals
since $g^{-1}(\infty)=\infty$. Assume henceforth that $\bar S_3<\infty$.
Recall that $b_1=\lambda$, $b_2=|1-\lambda|$ and $d=(\lambda-1)_+$.
For prescribed entropies $x,y\in[0,\infty)$ per mode, put
$E=g^{-1}(x)$ and $F=g^{-1}(y)$. By~\eqref{eq:crossing-thermal-output},
the corresponding thermal products give output entropy per mode
\[
 \mathcal F_\lambda(x,y)=g(U),\qquad
 U=H_\lambda(E,F)=b_1E+b_2F+d .
\]
We want to prove that $\bar S_1,\bar S_2$ are finite and that
$\bar S_3\ge \mathcal F_\lambda(\bar S_1,\bar S_2)$. A limit of logarithms of Schatten
norms gives a \emph{linear} combination of entropies. How can such
limits recover the nonlinear function $\mathcal F_\lambda$? We first show
that a suitable affine lower bound for thermal inputs holds for
all inputs. We then choose these bounds to recover the value of
$\mathcal F_\lambda$ at the given entropies.

\emph{From thermal inputs to arbitrary inputs.}
Let $a,b>0$, $a+b<1$ and $c\in\mathbb R$. Suppose
$L(x,y)=ax+by+c\le \mathcal F_\lambda(x,y)$ for all $x,y\ge0$. Following the limiting argument proposed
in~\cite[Sec.~V.C, Eqs.~(76)--(80)]{DPTGA18}, we choose the exponents
for $0<\varepsilon<1$ by
\begin{equation}\label{eq:epni-orders}
 \frac1p=1-a\varepsilon,\qquad
 \frac1q=1-b\varepsilon,\qquad
 \frac1r=1-\varepsilon .
\end{equation}
Then $\delta=\varepsilon(1-a-b)>0$. We apply~\eqref{eq:intro-norm} to
$\rho_1,\rho_2$ with $C_{n,0}=G_0^n$ by Theorem~\ref{thm:introduction-main}.
Since $\log\|\rho\|_s=-(1-1/s)S_s(\rho)$ for $s>1$, taking logarithms
and dividing by $-n\varepsilon$ gives
\begin{equation}\label{eq:epni-before-limit}
 \frac{S_r(\rho_3)}{n}
 \ge a\frac{S_p(\rho_1)}{n}+b\frac{S_q(\rho_2)}{n}
       -\frac{\log G_0}{\varepsilon}.
\end{equation}

Since $\log h_s(E)=(1-1/s)S_s(\tau_E)$ for $s>1$,
the term $(\log G_0)/\varepsilon$ in~\eqref{eq:epni-before-limit}
is a supremum of combinations of thermal R\'enyi entropies. Pointwise
convergence of the thermal entropies would not suffice here.
Using the calculation of Gao and Adesso
\cite[Supplement, after Eq.~(S23)]{GaoAdesso26}, we derive the
following uniform bound.
\[
 0\le g(E)-S_s(\tau_E)\le (s-1)/2\qquad(E\ge0,\ s>1).
\]
Indeed, for $E>0$ we have $g'(E)=\log(1+1/E)$. Summing the
geometric series for $f(v)=\log\Tr\tau_E^v$, we get $f(1)=0$,
$f'(1)=-g(E)$ and
\[
 f''(v)=\frac{g'(E)^2}{4\sinh^2(vg'(E)/2)}\le v^{-2}\qquad(v>0).
\]
The estimate follows
by integrating $0\le f''(v)\le1$ twice on $[1,s]$. At $E=0$ both
entropies vanish. Using $G_0=G_0(p,q,r,\lambda)$ from
\eqref{eq:notation-constants} with the orders in
\eqref{eq:epni-orders}, we therefore obtain
\begin{align*}
 \frac{\log G_0}{\varepsilon}
 &=\sup_{E,F\ge0}\{aS_p(\tau_E)+bS_q(\tau_F)-S_r(\tau_U)\}\\
 &\le \sup_{x,y\ge0}\{ax+by-\mathcal F_\lambda(x,y)\}+\frac{r-1}{2}
 \le -c+\frac{r-1}{2}.
\end{align*}
In this supremum $U=H_\lambda(E,F)$ varies with $E,F$.
Only the output contributes an error because the two input
entropies enter with positive signs.

For an arbitrary state $\rho$, denote its nonzero eigenvalues by $w_k$,
counted with multiplicity. By monotone convergence,
\[
 \frac{1-\Tr\rho^s}{s-1}
 =\sum_k w_k\int_0^{-\log w_k}e^{-(s-1)v}\,dv
 \longrightarrow S(\rho)\qquad(s\downarrow1).
\]
By dominated convergence, $\Tr\rho^s\to1$. Since $-\log u/(1-u)$
extends continuously to $1$ with value one, we get $S_s(\rho)\to S(\rho)$
even for infinite entropy.
Substituting the bound on $(\log G_0)/\varepsilon$ into
\eqref{eq:epni-before-limit} and letting $\varepsilon\downarrow0$
gives
\begin{equation}\label{eq:epni-support}
 \bar S_3\ge a\bar S_1+b\bar S_2+c .
\end{equation}

\emph{Supporting planes of the thermal output entropy.}
To recover the value of $\mathcal F_\lambda$ at a prescribed
interior point, we want to use its tangent plane there. We must check that
the plane lies below the graph and that its slopes give admissible
orders in~\eqref{eq:epni-orders}. We first prove convexity. For the passive case
see also~\cite[Appendix~A.8, Eqs.~(A.76)--(A.81)]{DePalmaThesis}.
For $u>0$, using $g'(u)=\int_0^1(u+z)^{-1}\,dz$, we obtain
\[
 \mathcal J(u)=-\frac{g'(u)}{g''(u)}=u(1+u)g'(u)
 =u+\tfrac12-R(u),\qquad R(u)=\int_0^1\frac{z(1-z)}{u+z}\,dz .
\]
Since $R$ is positive, decreasing and convex, $\mathcal J$ is concave.
For $E,F>0$ we claim that
\begin{equation}\label{eq:epni-J}
 \mathcal J(U)\ge b_1\mathcal J(E)+b_2\mathcal J(F).
\end{equation}
For a beam splitter this follows from Jensen's inequality.
For an amplifier, $U+\tfrac12=b_1(E+\tfrac12)+b_2(F+\tfrac12)$,
so the affine terms cancel. We obtain~\eqref{eq:epni-J} from
$R(U)\le R(E)\le b_1R(E)+b_2R(F)$, since $U\ge E$ and $b_1>1$.

Fix $E,F>0$ and $u,v\in\mathbb R$. At $(x,y)=(g(E),g(F))$ take
the direction $h=(g'(E)u,g'(F)v)$. In this direction the first and
second derivatives of $g^{-1}(x)$ are $u$ and $u^2/\mathcal J(E)$,
and those of $g^{-1}(y)$ are $v$ and $v^2/\mathcal J(F)$.
Hence
\[
 \frac{D^2\mathcal F_\lambda(x,y)[h,h]}{g'(U)}
 =\frac{b_1u^2}{\mathcal J(E)}+\frac{b_2v^2}{\mathcal J(F)}
   -\frac{(b_1u+b_2v)^2}{\mathcal J(U)}\ge0
\]
by Cauchy--Schwarz with weights $b_1\mathcal J(E),b_2\mathcal J(F)$
and~\eqref{eq:epni-J}. As $h$ is arbitrary, this proves convexity in the open quadrant and, by continuity, on its closure. At any interior point the gradient $(a,b)$ satisfies
\begin{equation}\label{eq:epni-slopes}
 a=\frac{b_1g'(U)}{g'(E)}>0,\qquad
 b=\frac{b_2g'(U)}{g'(F)}>0,\qquad a+b\le1 .
\end{equation}
Indeed, $g(u)=\log u+1+o(1)$ at infinity, so
$g^{-1}(x+\tau)=e^{x+\tau-1}(1+o(1))$, and similarly for $y$.
Since $b_1,b_2>0$, we get
$\mathcal F_\lambda(x+\tau,y+\tau)=\tau+O(1)$ as $\tau\to\infty$.
The tangent plane at $(x,y)$ gives the lower bound
$\mathcal F_\lambda(x,y)+\tau(a+b)$, proving the last inequality.

For a beam splitter at $x=y>0$, the sum of the slopes equals one.
To use Theorem~\ref{thm:introduction-main} we need the sum to be strictly less than one.
For any interior tangent plane $L$ we have $(1-\theta)L\le \mathcal F_\lambda$
for $0<\theta<1$, since $\mathcal F_\lambda\ge0$. The scaled slopes have sum
strictly less than one. First take $L$ tangent at $(1,1)$ and
apply~\eqref{eq:epni-support} to $(1-\theta)L$. Since $\bar S_3$
is finite and both scaled slopes are positive, $\bar S_1,\bar S_2$
are finite. For any interior tangent plane we can now send $\theta\downarrow0$ to
obtain $\bar S_3\ge L(\bar S_1,\bar S_2)$. For $\tau>0$, choose the tangent plane
at $(\bar S_1+\tau,\bar S_2+\tau)$. With the slopes $a,b$ in
\eqref{eq:epni-slopes} evaluated at this point, we obtain
\begin{align*}
 \bar S_3&\ge \mathcal F_\lambda(\bar S_1+\tau,\bar S_2+\tau)-\tau(a+b)\\
         &\ge \mathcal F_\lambda(\bar S_1+\tau,\bar S_2+\tau)-\tau .
\end{align*}
Sending $\tau\downarrow0$ and applying $g^{-1}$ proves
\eqref{eq:epni-passive} and~\eqref{eq:epni-active}, including zero input
entropies. Finally, for any prescribed finite input entropies, the thermal
products with respective means $g^{-1}(\bar S_1)$ and $g^{-1}(\bar S_2)$ attain
equality by~\eqref{eq:crossing-thermal-output}.
\end{proof}

\section{Proof of the operator bound when all orders are at most two}\label{sec:06-low}

We return to Theorem~\ref{thm:strict-bound}. We use the order
restriction~\eqref{eq:pair-orders}, the thermal stationarity equations
\eqref{eq:variations-calibration}, the multipliers
\eqref{eq:variations-multipliers} and the two Gram bounds
in~\eqref{eq:variations-gamma}. In Case~I we average the two bounds.
In Case~II their difference also matters. We develop the scalar
and operator comparisons for that case in
Sections~\ref{sec:07-stieltjes} and~\ref{sec:08-comparison} and apply
them in Section~\ref{sec:09-receiver}.

\subsection{Case I and the averaged Gram bound}

Suppose first that $p,q,r'\le2$ under the hypotheses of
Theorem~\ref{thm:strict-bound}. We seek a bound strictly below one for
$\|\mathcal T_{\mathsf E,V}\|$ that holds for every admissible family
in~\eqref{eq:variations-gamma}. The two Gram bounds use the same
weights in opposite orders. Averaging them gives
\[
 \sum_i V_i\alpha_i(\mathsf E_i)V_i^*\le I,\qquad
 \alpha_i=\tfrac12(h_i^++h_i^-)=\tfrac12(A_i+B_i).
\]
We want to compare each multiplier $k_i$ with the average $\alpha_i$.
For this scalar calculation let $s>1$ and $0<z<1$ denote a single
order and its thermal ratio. We call
$\theta=s-1$ the \emph{shifted order}. The pair of scalar weights
in~\eqref{eq:variations-multipliers} traces the \emph{spectral curve}
\[
 v_\theta(u)=(A,B)=\frac{u^\theta-1}{u^{1+\theta}-1}(u,1)
 \qquad (u\in[0,\infty])
\]
with the continuous values at $0,1,\infty$. Thus $v_{\theta_i}(u)=(A_i(u),B_i(u))$.
Suppressing the index $i$, we write $k=k_{\theta,z}$ and
$\alpha=(A+B)/2$. For $0<u<\infty$ we have
\begin{equation}\label{eq:low-functions}
 \mathfrak q(u)=\frac{\mathfrak d_\theta(z,1)\mathfrak d_\theta(u,1)}{\mathfrak d_\theta(u,z)},\qquad
 k(u)=\frac{\mathfrak q(u)}{1+\mathfrak q(u)},\qquad
 \alpha(u)=\frac{(u+1)(u^\theta-1)}{2(u^{1+\theta}-1)} .
\end{equation}
Here $\alpha(0)=\alpha(\infty)=1/2$ and $\alpha(1)=\theta/(1+\theta)$.
At the reciprocal thermal ratio $u=1/z$, substitution gives
\[
 k(1/z)=\alpha(1/z)=\frac{(1+z)(1-z^\theta)}{2(1-z^{1+\theta})}.
\]
We use this common value to bound $k(u)$ at every other ratio.

\begin{lemma}\label{lem:low-scalar}
For $0<\theta\le1$, $0<z<1$ and $u\in[0,\infty]$,
\[
 2k(u)\le\alpha(u)+\alpha(1/z).
\]
\end{lemma}

\begin{proof}
It is useful to keep track of which of the two weights is larger.
Along with their average we use their signed difference $x=A-B$.
Writing $\eta$ and $\beta$ for the difference and average at $1/z$,
respectively, we have
\[
 x=x(u)=\frac{(u-1)(u^\theta-1)}{u^{1+\theta}-1},\qquad
 \eta=x(1/z)=\frac{(1-z)(1-z^\theta)}{1-z^{1+\theta}},\qquad
 \beta=\alpha(1/z)=\frac{1+z}{2(1-z)}\,\eta .
\]
Here $\eta>0$. We first express $k$ in terms of the two averages
and the two differences. This calculation works for every $\theta>0$.
For $u>0$ with $u\notin\{1,z\}$, we substitute the divided differences
into $1/k=1+1/\mathfrak q$ and obtain
\begin{align*}
 \frac1{k(u)}
 &=1+\frac{(1-z)(u-1)(u^\theta-z^\theta)}
              {(1-z^\theta)(u^\theta-1)(u-z)}\\
 &{}=\frac{(1-z^{1+\theta})(u-1)(u^\theta-1)+(1-z)(1-z^\theta)(u^{1+\theta}-1)}
        {(1-z^\theta)(u^\theta-1)(u-z)}\\
 &=\frac{(1-z)(u^{1+\theta}-1)}{(u-z)(u^\theta-1)}
       \frac{x+\eta}{\eta}.
\end{align*}
On the other hand, inserting the expressions for $x$, $\alpha(u)$ and
$\beta$ and using $(1-z)(u+1)+(1+z)(u-1)=2(u-z)$ gives
\[
 \eta\alpha(u)+\beta x
 =\frac{\eta}{1-z}\frac{(u-z)(u^\theta-1)}{u^{1+\theta}-1}.
\]
Combining the two identities, we get $(x+\eta)k(u)=\eta\alpha(u)+\beta x$.
Thus
\[
 (x+\eta)\bigl(\alpha(u)+\beta-2k(u)\bigr)
 =(x-\eta)\bigl(\alpha(u)-\beta\bigr).
\]
Since $x+\eta$ can have either sign, we multiply by it once more to get
\begin{equation}\label{eq:low-factor}
 (x+\eta)^2\bigl(\alpha(u)+\beta-2k(u)\bigr)
 =(x^2-\eta^2)\bigl(\alpha(u)-\beta\bigr).
\end{equation}

We thus need $\alpha(u)$ to be nondecreasing in $|x(u)|$. Write $u=e^{2y}$. The hyperbolic addition formulas give
\[
 x(u)=\frac{2}{\coth y+\coth(\theta y)},\qquad
 \frac{\alpha(u)}{1-\alpha(u)}=\frac{\tanh(\theta y)}{\tanh y}
 \quad(y\ne0).
\]
The function $y\mapsto x(e^{2y})$ is odd, with value zero at $y=0$.
For $y>0$ both positive terms in its denominator strictly decrease,
so the function is strictly increasing on the whole real axis.
The ratio of the hyperbolic tangents is even. For $y>0$ we get
\[
 \frac{d}{dy}\log\frac{\tanh(\theta y)}{\tanh y}
 =\frac{2\theta}{\sinh(2\theta y)}-\frac{2}{\sinh(2y)}\ge0 .
\]
The inequality follows from
$\sinh(2\theta y)\le \theta\sinh(2y)$ by convexity for $0<\theta\le1$. It is
strict when $0<\theta<1$.
Thus $\alpha(u)$ is nondecreasing as a function of $|x(u)|$, so
\[
 (x^2-\eta^2)(\alpha(u)-\alpha(1/z))\ge0 .
\]
Since $x(z)=-x(1/z)=-\eta$ and $x$ is strictly increasing,
$x(u)+\eta$ is nonzero for $u\ne z$. Division in \eqref{eq:low-factor}
gives the claim for $0<u<\infty$ with $u\notin\{z,1\}$.
Continuity in \eqref{eq:low-functions} gives the remaining values,
including $u=0$ and $u=\infty$.
\end{proof}

\begin{proposition}[Case I]\label{prop:low}
Under the hypotheses of Theorem~\ref{thm:strict-bound}, if
$p,q,r'\le2$, then~\eqref{eq:strict-operator} holds.
\end{proposition}

\begin{proof}
We have already bounded the sum involving the averages $\alpha_i$.
We now compute the sum of the three reference values
$\beta_i=\alpha_i(1/z_i)$. By~\eqref{eq:variations-calibration},
\[
 \frac{(1-z_i)(1-z_i^{\theta_i})}{1-z_i^{1+\theta_i}}
 =\left(1+F_i+\frac{z_i^{\theta_i}}{1-z_i^{\theta_i}}\right)^{-1}
 =\frac{b_i}{\mathcal Z}.
\]
Since $(1+z_i)/(2(1-z_i))=F_i+1/2$, the formula for
$\alpha(1/z)$ gives $\beta_i=b_i(F_i+1/2)/\mathcal Z$.
Using $\sum_i b_i=2$ and $\mathcal Z=1+t+\sum_i b_iF_i$, we get
\[
 \sum_i\beta_i
 =\frac{\sum_i b_iF_i+1}{\mathcal Z}
 =1-\frac{t}{\mathcal Z}.
\]
This is where positive noise gives a strict bound. For every
admissible family $(\mathsf E_i,V_i)_{i=1}^3$, Lemma~\ref{lem:low-scalar}
and functional calculus give
$2k_i(\mathsf E_i)\le\alpha_i(\mathsf E_i)+\beta_i I$ since $0<\theta_i\le1$.
Multiplying on the left by $V_i$ and on the right by $V_i^*$
and summing on $\mathcal K$, we obtain
\begin{align*}
 0\le2\mathcal T_{\mathsf E,V}
 &\le \sum_i V_i\alpha_i(\mathsf E_i)V_i^*
      +\sum_i\beta_i V_i V_i^*\\
 &\le \bigl(1+\textstyle\sum_i\beta_i\bigr)I
 =\left(2-\tfrac{t}{\mathcal Z}\right) I .
\end{align*}
The last inequality uses the averaged Gram bound and $V_iV_i^*\le I$.
This is~\eqref{eq:strict-operator} after division by two.
\end{proof}

\subsection{Why Case II requires both Gram bounds}\label{subsec:transition}

We now drop the restriction $p,q,r'\le2$. What changes if one of
the three orders exceeds two? At $\theta=1$ both $k$
and $\alpha$ are identically $1/2$. For $\theta>1$ and $y>0$, strict
convexity gives $\sinh(2\theta y)>\theta\sinh(2y)$. The logarithmic derivative of
$\tanh(\theta y)/\tanh y$ in the proof of Lemma~\ref{lem:low-scalar}
is then negative.
Hence $\alpha$ decreases with $|x|$, and~\eqref{eq:low-factor} gives
\[
 2k(u)\ge\alpha(u)+\alpha(1/z).
\]
The estimate we used for each argument now goes in the wrong direction
for one of them. We have to keep track of the amount by which each
of the three estimates differs from equality.

\emph{Reducing the large order to a small one.}
Suppose the large Schatten order is $1+1/j$, where $0<j<1$.
Its conjugate order is $1+j$. We want to use the estimates for the
smaller order, so we compare both the multiplier and the two Gram
weights. For $(A,B)=v_j(u)$ and $0<z<1$ we have
\begin{equation}\label{eq:weight-complement}
 k_{1/j,z^j}(u^j)=1-k_{j,z}(u),\qquad
 v_{1/j}(u^j)=(1-B,1-A)\qquad(0\le u\le\infty).
\end{equation}
Indeed, for $u>0$ the divided differences satisfy
$\mathfrak d_{1/j}(u^j,z^j)=1/\mathfrak d_j(u,z)$, including the
derivative value at $u=z$. Applying this identity to all three
factors in~\eqref{eq:low-functions} replaces $\mathfrak q$ by its
reciprocal, which gives the first formula. For the second, we compute
\[
 v_{1/j}(u^j)=\frac{u-1}{u^{1+j}-1}(u^j,1)=(1-B,1-A)
 \qquad(0<u<\infty,\ u\ne1).
\]
Continuity supplies the remaining values. Thus the two weights also
exchange places when we take their complements.

If $q>2$, first relabel $(p,q,\lambda)$ as $(q,p,1-\lambda)$
by exchanging the inputs as in Section~\ref{sec:03-crossing}.
With these labels we put the large order last.
In this \emph{comparison order}, the three Schatten orders are
$1+j_1,1+j_2,1+1/j_3$. In particular, $j_3$ is the reciprocal of the
shifted large order. Explicitly,
\begin{equation}\label{eq:comparison-orders}
 (j_1,j_2,j_3)=
 \begin{cases}
 (p-1,q-1,r-1),&r'>2,\\
 (r'-1,q-1,p'-1),&p>2.
 \end{cases}
\end{equation}
The corresponding permutations of the arguments are $(1,2,3)$ for
$r'>2$ and $(3,2,1)$ for $p>2$. By~\eqref{eq:pair-orders} each of
the first two orders is smaller than $1+j_3$, the conjugate of the
last order. Hence $0<j_1,j_2<j_3<1$.

\emph{The exact difference from equality.}
Fix $0<\theta<1$ and $0<z<1$. With $x,\eta,\alpha,\beta$ as in
the proof of Lemma~\ref{lem:low-scalar}, the factorization~\eqref{eq:low-factor}
gives, for $x^2\ne\eta^2$,
\[
 \alpha(u)+\beta-2k(u)
 =\frac{x-\eta}{x+\eta}(\alpha(u)-\beta)
 =\frac{\alpha(u)-\beta}{x^2-\eta^2}(x-\eta)^2 .
\]
For the fixed $\theta,z$, write $\mathfrak c=\mathfrak c(u)$
for the coefficient of $(x-\eta)^2$. It is strictly positive
because $\alpha$ increases strictly with $|x|$ for $0<\theta<1$.
The quotient defining $\mathfrak c$ also has a finite positive limit at
$u=1/z$ and $u=z$. Indeed, both $\alpha(e^{2y})$ and $x(e^{2y})^2$
are even in $y$ and have strictly positive derivatives for $y>0$,
by the formulas in Lemma~\ref{lem:low-scalar}. With these limiting
values we obtain, for all $u\in[0,\infty]$,
\begin{equation}\label{eq:low-quadratic-weight}
 2k_{\theta,z}(u)=\alpha(u)+\beta-\mathfrak c(x-\eta)^2 .
\end{equation}
In comparison order the first two contributions contain negative
squares. By~\eqref{eq:weight-complement} the third contribution
contains a positive square. To bound it by the first two we need
to compare their coefficients.

The scalar Cauchy--Schwarz inequality suggests which quantities to
compare. For $\mathfrak c_1,\mathfrak c_2>0$ and real $\xi_1,\xi_2$,
\[
 (\xi_1+\xi_2)^2
 \le (\mathfrak c_1^{-1}+\mathfrak c_2^{-1})(\mathfrak c_1\xi_1^2+\mathfrak c_2\xi_2^2).
\]
In particular, if $\mathfrak c_1^{-1}+\mathfrak c_2^{-1}\le \mathfrak c_3^{-1}$ with $\mathfrak c_3>0$,
then $\mathfrak c_3(\xi_1+\xi_2)^2\le \mathfrak c_1\xi_1^2+\mathfrak c_2\xi_2^2$. In the operator argument
the two constraints in~\eqref{eq:variations-gamma} also enter. We
first isolate the part of $\mathfrak c^{-1}$ that they do not control directly.

Write $(A,B)=v_\theta(u)$ and $(M_+,M_-)=v_\theta(1/z)$. Since
$x^2=4(\alpha(u)^2-AB)$ and $\eta^2=4(\beta^2-M_+M_-)$, we have
\begin{equation}\label{eq:secant-from-square}
 \mathfrak c^{-1}=\frac{x^2-\eta^2}{\alpha(u)-\beta}
 =4\alpha(u)+4\beta+R_\theta(u,1/z),\qquad
 R_\theta(u,1/z)=\frac{8(M_+M_--AB)}{A+B-M_+-M_-},
\end{equation}
with the limiting values just described. The first two terms on the right are
linear in the weights and their reference values. Our next task is
to understand the quotient $R_\theta$. We do this in Section~\ref{sec:07-stieltjes}.

\section{A Stieltjes representation for the spectral weights}\label{sec:07-stieltjes}

The quotient at the end of Section~\ref{sec:06-low} compares changes
in the product and the sum of the two spectral weights. We first
express the sum as a function of the product. This lets us write
the reciprocal of the quotient as an integral of a derivative.
For a related use of a Stieltjes representation for a different
derivative in the beam-splitter entropy problem, see
\cite[Sec.~3.2, Eqs.~(3.9)--(3.10)]{OAIepni26}.

\subsection{The sum as a function of the product}\label{subsec:stieltjes-product}

Fix a shifted order $0<\kappa<1$. In this section $s$ is a scalar
variable. We seek a function $F_\kappa$ of the product $s=AB$ such that
\[
 A+B=F_\kappa(AB)\qquad\text{for } (A,B)=v_\kappa(u),\quad 0\le u\le\infty .
\]
In this section $z$ denotes a complex variable. Set $b=1+\kappa$ and
define the meromorphic functions
\[
 q_\kappa(z)=\frac{\sinh(\kappa z)}{\sinh(bz)},\qquad S(z)=q_\kappa(z)^2,\qquad
 P(z)=2q_\kappa(z)\cosh z,\qquad q_\kappa(0)=\kappa/b .
\]
The value at zero removes the singularity there. We now use $x$ as a
logarithmic coordinate. For $u=e^{2x}$, $x\ge0$, the formula for
$v_\kappa$ in Section~\ref{sec:06-low} gives
\[
 v_\kappa(u)=\frac{u^\kappa-1}{u^{1+\kappa}-1}(u,1)
     =\bigl(q_\kappa(x)e^x,q_\kappa(x)e^{-x}\bigr)
\]
with the continuous value at $u=1$. Replacing $u$ by $1/u$ interchanges
the two coordinates. Their product is $S(x)$ and their sum is $P(x)$. Write $s_*=(\kappa/b)^2$.
For $x>0$,
\[
 \frac{d}{dx}\log q_\kappa(x)=\kappa\coth(\kappa x)-b\coth(bx)<0
\]
since $(t\coth t)'=(\sinh(2t)-2t)/(2\sinh^2t)>0$ for $t>0$.
Thus $S$ decreases from $s_*$ to zero on $[0,\infty)$, and
$F_\kappa(S(x))=P(x)$ determines $F_\kappa$ on $(0,s_*]$. Since $P(x)\to1$
as $x\to\infty$, we set $F_\kappa(0)=1$.

The spectral products fill only $[0,s_*]$. We extend $F_\kappa$ to the
whole positive axis in order to study its derivative. On the negative
imaginary axis $q_\kappa(-iy)=\sin(\kappa y)/\sin(by)$ and
\[
 \frac{d}{dy}\log q_\kappa(-iy)=\kappa\cot(\kappa y)-b\cot(by)>0
 \qquad(0<y<\pi/b),
\]
since $(t\cot t)'=(\sin(2t)-2t)/(2\sin^2t)<0$ on $(0,\pi)$.
Now $S(-iy)$ increases from $s_*$ to infinity. For $s>s_*$ we
therefore set $F_\kappa(s)=P(-iy)$ at the unique $y$ with $S(-iy)=s$.

The two definitions fit together analytically at $s_*$. Indeed,
$P$ and $S$ are even and holomorphic near zero, and
\[
 S(z)=s_*\left(1-\tfrac{1+2\kappa}{3}z^2+O(z^4)\right).
\]
Thus $z^2$ is locally holomorphic in $s$ by the inverse function
theorem, and $P(z)$ is holomorphic in $z^2$. In particular,
$H_\kappa=-F_\kappa'$ is defined on all of $(0,\infty)$.

Take $(A,B)=v_\kappa(u)$ and $(M_+,M_-)=v_\kappa(a)$ with $0<u,a<\infty$.
For unequal products let $R_\kappa(u,a)$ be the quotient
in~\eqref{eq:secant-from-square} with $\theta=\kappa$ and $a$ in
place of $1/z$, now allowing every $a>0$.
The denominator is nonzero since $A+B$ increases strictly with
$|\log u|$ by the proof of Lemma~\ref{lem:low-scalar}, whereas $AB$
decreases strictly. We call $R_\kappa$ the \emph{reciprocal secant}
because $8/R_\kappa$ is the secant slope of $-F_\kappa$. Indeed,
\[
 \frac{8}{R_\kappa(u,a)}
 =\frac{F_\kappa(AB)-F_\kappa(M_+M_-)}{M_+M_--AB}
 =\int_0^1 H_\kappa\bigl((1-h)AB+h M_+M_-\bigr)\,dh .
\]
At coincident products the integral equals $H_\kappa(AB)$.
We will use $8/H_\kappa(AB)$ for $R_\kappa(u,a)$ there once
we have proved that $H_\kappa$ is positive.
Our next objective is to express $H_\kappa$ as an integral with a
positive measure.

\subsection{A positive integral representation}

For $\kappa=1/2$ we can eliminate $z$ explicitly. The triple-angle identity
for $\sinh(z/2)$ gives, on both inverse branches,
\[
 q_{1/2}(z)=\frac1{1+2\cosh z},\qquad
 P(z)=2q_{1/2}(z)\cosh z=1-q_{1/2}(z)=1-\sqrt{S(z)}.
\]
Thus $F_{1/2}(s)=1-\sqrt s$ and $H_{1/2}(s)=1/(2\sqrt s)$ for $s>0$.
The change of variables $v=st^2$ gives
\[
 \int_0^\infty\frac{1}{s+v}\,\frac{dv}{2\pi\sqrt v}
 =\frac{1}{\pi\sqrt s}\int_0^\infty\frac{dt}{1+t^2}
 =\frac{1}{2\sqrt s}=H_{1/2}(s).
\]
Thus the density $1/(2\pi\sqrt v)$ represents $H_{1/2}$ as a
positive integral of the kernels $(s+v)^{-1}$. This expresses
$R_{1/2}/8$ as the reciprocal of an integral of reciprocals.
We now obtain this representation for every $0<\kappa<1$.

\begin{theorem}\label{thm:stieltjes}
For every $0<\kappa<1$ there exists a nonzero positive Borel measure $\mu_\kappa$ on
$[0,\infty)$ such that
\[
 H_\kappa(s)=\int_{[0,\infty)}\frac{d\mu_\kappa(v)}{s+v}\quad(s>0),
 \qquad \int_{[0,\infty)}\frac{d\mu_\kappa(v)}{1+v}<\infty .
\]
\end{theorem}

\begin{proof}
Fix $s>0$. At a simple root $z_0$ of $S(z)=s$ on either axis in the strip $|\Im z|<\pi/b$, we have
\[
 \operatorname*{Res}_{z=z_0}\frac{P'(z)}{s-S(z)}
 =-\frac{P'(z_0)}{S'(z_0)}=-F_\kappa'(s)=H_\kappa(s).
\]
This suggests integrating $P'(z)/(s-S(z))$ in the $z$-plane.
We seek boundary arcs on which $S(z)=-v<0$ wherever $S$ is finite,
so that the denominator becomes $s+v$.

\emph{Choosing the contour.}
Put $\ell=1+2\kappa$ and write $z=x-iy$. The product formula for
hyperbolic sines gives
\[
 2|\sinh(bz)|^2q_\kappa(z)
 =\cosh(\ell x+iy)-\cosh(x+i\ell y).
\]
For $x>0$ and $0<y<\pi/b$ the imaginary part of the right side is
\[
 \sinh(\ell x)\sin y-\sinh x\sin(\ell y)>0.
\]
Indeed $\sinh(\ell x)>\ell\sinh x$ and $\sin(\ell y)\le\ell\sin y$,
since $\sin t/t$ decreases on $(0,\pi)$ and $\ell y<3\pi/2$.
By symmetry $q_\kappa$ can therefore be real in the strip
$|\Im z|<\pi/b$ only on the two axes.

To make $q_\kappa$ purely imaginary we set the real part of the product formula to zero.
For each real $x$ choose $Y(x)$ by
\[
 \frac{\cos(\ell Y(x))}{\cos Y(x)}
 =\frac{\cosh(\ell x)}{\cosh x},\qquad
 \frac{\pi}{2}<Y(x)\le\frac{\pi}{b}.
\]
On this interval $\cos(\ell y)/\cos y$ decreases from infinity to one.
Indeed, the numerator $\sin y\cos(\ell y)-\ell\cos y\sin(\ell y)$ of
its derivative is negative at $\pi/2$. The derivative of this numerator is
$(1-\ell^2)\cos y\cos(\ell y)<0$ in the interior since
$\pi/2<\ell y<3\pi/2$.
The right side increases strictly from one to infinity for $x\ge0$.
Thus $Y$ is smooth and even, $Y(0)=\pi/b$, and $Y'(x)<0$ for $x>0$.
At $x=0$ the arcs $x\pm iY(x)$ pass through the poles $\pm i\pi/b$
of $q_\kappa$. We check below that the integrand extends across them.

\emph{The sign of the boundary contribution.}
For $x>0$ put $\gamma(x)=x-iY(x)$ and $v(x)=-S(\gamma(x))$.
We have $q_\kappa(\gamma(x))=i\sqrt{v(x)}$ with $v(x)>0$.
Writing $Y=Y(x)$ and $v=v(x)$, we take imaginary parts in
$\sinh(\kappa\gamma)=i\sqrt v\,\sinh(b\gamma)$ to obtain
\[
 \sqrt v=\frac{\cosh(\kappa x)\sin(\kappa Y)}{\sinh(bx)(-\cos(bY))}.
\]
Consequently, by the addition formulas for $\sinh(bx)$ and $\cos(bY)$,
\[
 D(x):=-\Im P(\gamma(x))
 =-2\sqrt v\,\cosh x\cos Y
 =\frac{2}{(\tanh x+\tanh(\kappa x))(\cot(\kappa Y)-\tan Y)} .
\]
Both factors in the denominator are positive and have positive
derivatives, since $0<\kappa Y<\pi/2<Y<\pi$ and $Y'(x)<0$.
Hence $D'(x)<0$.

\emph{Evaluating the integral.}
Integrate $P'(z)/(s-S(z))$ counterclockwise around
\[
 \{x+iy: |x|<R,\ |y|<Y(x)\}
\]
for $R$ sufficiently large. At $z=\pm i\pi/b$ the integrand extends
holomorphically since $P'$ has at most a double pole and $S$ has a
double pole. The only roots of $S(z)=s$ inside lie on the axes,
since $q_\kappa(z)$ must be real. By the two monotonicity calculations
above, for $s\ne s_*$ there are two simple roots, opposite to each
other, each contributing $H_\kappa(s)$. For $s=s_*$ the two roots
coincide at zero and the residue is $-2P''(0)/S''(0)=2H_\kappa(s_*)$.

The vertical sides contribute $o(1)$ as $R\to\infty$. Indeed,
\begin{equation}\label{eq:stieltjes-exponential}
 q_\kappa(z)=e^{-z}\frac{1-e^{-2\kappa z}}{1-e^{-2bz}},
\end{equation}
so $S(z)=O(e^{-2R})$ and $P'(z)=O(e^{-2\kappa R})$ uniformly on
$\Re z=R$, and parity gives the same bounds on the left.
The lower right arc is traversed from $x=0$ to $R$. Its integral is
\[
 I_R=\int_0^R\frac{(P\circ\gamma)'(x)}{s+v(x)}\,dx .
\]
The integrand extends continuously to $x=0$ by the removability just
proved. The lower left arc is $-\overline{\gamma(x)}$ with $x$
running from $R$ to $0$. Since $P'(z)/(s-S(z))$ is odd in $z$ and
commutes with conjugation, this arc contributes $-\overline{I_R}$.
The lower boundary therefore contributes $I_R-\overline{I_R}$.
Conjugation and reversal of orientation give the same contribution
on the upper boundary. The residue theorem
therefore gives $4\pi i H_\kappa(s)=4i\Im I_R+o(1)$. We obtain
\[
 H_\kappa(s)=\frac1\pi\int_0^\infty\frac{-D'(x)}{s+v(x)}\,dx .
\]
The pushforward of $-D'(x)\,dx/\pi$ on $(0,\infty)$ under $x\mapsto v(x)$
is a nonzero positive measure. Taking $s=1$ gives the required
integrability.
\end{proof}

For $0<s<t$ we therefore have
\begin{equation}\label{eq:stieltjes-monotone}
 H_\kappa(s)-H_\kappa(t)
 =(t-s)\int_{[0,\infty)}\frac{d\mu_\kappa(v)}{(s+v)(t+v)}>0 .
\end{equation}
The strict sign uses $\mu_\kappa\ne0$. Thus $H_\kappa$ is positive and strictly
decreasing, and $F_\kappa'=-H_\kappa<0$.

For fixed $0<a<\infty$, the integral of $H_\kappa$ along the
segment from $AB$ to $M_+M_-$ shows that $R_\kappa(u,a)$ is positive
and continuous for $0<u<\infty$. Its value when the products coincide
is $8/H_\kappa(AB)$. As $u\to0$ or $u\to\infty$, we have $AB\to0$ and
$A+B\to1$. Since $M_+M_->0$ and $F_\kappa(M_+M_-)<F_\kappa(0)=1$,
the quotient extends continuously to both endpoints with a finite
positive value.

Return to the comparison order in~\eqref{eq:comparison-orders}.
Here $i$ indexes a position in that order. For $i=1,2,3$, take
arbitrary reference points $\vartheta_i>1$, real Hilbert spaces
$\mathcal K_i$ and projection-valued measures $\mathsf E_i$ on
$[0,\infty]$ with total mass $I_{\mathcal K_i}$.
The operators we need to compare are
\begin{equation}\label{eq:secant-operators}
 R_i=\int_{[0,\infty]}R_{j_i}(u,\vartheta_i)\,d\mathsf E_i(u)
 \qquad (i=1,2,3).
\end{equation}
These are bounded positive operators by the continuity just proved.
We choose the reference points and measures for the passive mixer
in Section~\ref{sec:09-receiver}.

\section{Four simultaneous operator inequalities}\label{sec:08-comparison}

After we take the complement in~\eqref{eq:weight-complement}, the
positive square acts on $\mathcal K_3$. To compare the three operators
in~\eqref{eq:secant-operators} on this space, take isometries
$V_i:\mathcal K_i\to\mathcal K$ into a common real Hilbert space and put
$W_i=V_i^*V_3:\mathcal K_3\to\mathcal K_i$ for $i=1,2$.
Under the four coordinate inequalities specified below, we will prove
\[
 W_1^*R_1W_1+W_2^*R_2W_2\le R_3 .
\]
Each scalar reciprocal secant depends on four numbers, the two
spectral weights and their two values at the reference point.
We show that it suffices to compare these four coordinates separately.

\subsection{From the four coordinates to a reciprocal secant}

We formulate the comparison for $m\ge1$ terms on the left and
use index $0$ for the right side. In the application $m=2$ and
index $0$ corresponds to position $3$ in the comparison order. Write
\[
 Z_i=(A_i,B_i;M_{i,+},M_{i,-}),\qquad 0\le i\le m,
\]
where the entries of each $Z_i$ are commuting bounded self-adjoint
operators on a Hilbert space $\mathcal L_i$. All spaces in the
comparison are over the same field, real or complex. We write
$\mathcal B(\mathcal L_i)$ for the bounded linear operators on
$\mathcal L_i$ over that field. We use the joint continuous
functional calculus within each tuple
\cite[Sec.~2.5]{BHM18}. Pointwise order on the joint spectrum gives
operator order, and uniform convergence there gives operator-norm
convergence. On a real space we first complexify. Real-valued
continuous functions preserve the real subspace by uniform
approximation by real polynomials. We assume that the joint spectra
lie in
\[
 \mathcal O=\{(A,B,M_+,M_-)\in[0,\infty)^4:
                        A+B>0,\ M_+M_->0\}.
\]
We allow $A$ or $B$ to vanish because the spectral curve has endpoints
$(0,1)$ and $(1,0)$. The thermal reference has two positive coordinates.

For bounded $W_i:\mathcal L_0\to\mathcal L_i$, the four inequalities
we assume are
\begin{equation}\label{eq:comparison-four-orders}
 \sum_{i=1}^m W_i^*Z_{i,j}W_i\le Z_{0,j},\qquad 1\le j\le4,
\end{equation}
where $Z_{i,j}$ denotes the $j$th entry of $Z_i$. All operator
inequalities are in quadratic-form order. The operators on
$\mathcal L_0$ obtained from different tuples need not commute.

For $0<\theta<1$, put
$(A,B)=v_\theta(u)$ and $(M_+,M_-)=v_\theta(a)$, where
$0\le u\le\infty$ and $0<a<\infty$. Recall from Section~\ref{sec:07-stieltjes} that $A+B=F_\theta(AB)$,
$M_++M_-=F_\theta(M_+M_-)$ and $H_\theta=-F_\theta'$. The reciprocal secant is
\begin{equation}\label{eq:comparison-reciprocal-secant}
 R_\theta(u,a)=\begin{cases}
 \displaystyle\frac{8(M_+M_--AB)}{A+B-M_+-M_-}, & AB\ne M_+M_-,\\[5pt]
 \displaystyle\frac{8}{H_\theta(AB)},& AB=M_+M_-.
 \end{cases}
\end{equation}
At $\theta=1/2$ we have $F_{1/2}(s)=1-\sqrt s$, and
\eqref{eq:comparison-reciprocal-secant} gives
\[
 R_{1/2}(u,a)=8\bigl(\sqrt{AB}+\sqrt{M_+M_-}\bigr).
\]
The right side is defined even for pairs off the spectral curve.
Moreover, each geometric mean scales linearly when we multiply its
two arguments by the same factor. This is exactly the scaling in
\eqref{eq:comparison-four-orders} for $m=1$, $\mathcal L_0=\mathcal L_1$
and $W_1=\sqrt c\,I$ with $c>0$.

We seek a similar extension that preserves the four inequalities.
Recall from~\eqref{eq:comparison-orders} that the parameters of
the three curves are $j_1,j_2,j_3$, with $j_3$ coming from the
conjugate of the large order. Since $j_1,j_2<j_3$, it suffices to
find a single function that agrees with the secant at $j_3$ and
bounds the secants at smaller parameters from above.

\begin{theorem}[Comparison of reciprocal secants]\label{thm:price}
For each $0<\kappa<1$ there is a continuous positive function
$L_\kappa:\mathcal O\to(0,\infty)$, homogeneous of degree one and symmetric
within each pair of coordinates, with the following properties.
\begin{enumerate}
\item Let $Z_i$ be bounded commuting self-adjoint quadruples on
$\mathcal L_i$ with joint spectrum in $\mathcal O$, $0\le i\le m$.
If the bounded maps $W_i:\mathcal L_0\to\mathcal L_i$ satisfy
\eqref{eq:comparison-four-orders}, then
\[
 \sum_{i=1}^m W_i^* L_\kappa(Z_i)W_i\le L_\kappa(Z_0).
\]
\item For $0<\theta\le \kappa$, $u\in[0,\infty]$ and $a\in(0,\infty)$,
\[
 R_\theta(u,a)\le L_\kappa(v_\theta(u);v_\theta(a)),
\]
with equality for $\theta=\kappa$.
\end{enumerate}
\end{theorem}

\subsection{Comparison under harmonic averaging}

For $(A,B)=v_\kappa(u)$ and $(M_+,M_-)=v_\kappa(a)$ with $0<u,a<\infty$,
Theorem~\ref{thm:stieltjes} gives
\[
 \frac8{R_\kappa(u,a)}
 =\int_0^1\int_{[0,\infty)}
 \frac{d\mu_\kappa(t)\,dh}{(1-h)AB+h M_+M_-+t}.
\]
Here and throughout this construction $t$ is the integration variable.
Thus $R_\kappa/8$ is the inverse of an integral of inverses.
We first show how a comparison of the denominators passes to this
inverse. For two bounded positive invertible operators $X,Y$ on the
same Hilbert space, this operation gives the parallel sum
$(X^{-1}+Y^{-1})^{-1}$ of Anderson and Duffin~\cite{AndersonDuffin1969}.
We use the same variational argument for integrals. For a related
application of harmonic averages to the passive entropy photon-number
inequality, see~\cite[Sec.~3.1, Eqs.~(3.5)--(3.6)]{OAIepni26}.

\begin{lemma}[Comparison of harmonic averages]\label{lem:comparison-harmonic}
Let $\nu$ be a finite nonzero positive Borel measure on a compact metric space $K$.
Let $T_i:K\to\mathcal B(\mathcal L_i)$, $0\le i\le m$, be
norm-continuous with $T_i(k)=T_i(k)^*\ge \epsilon_i I_{\mathcal L_i}$ for every $k\in K$
and some $\epsilon_i>0$. Put
\[
 U_i=
 \left(\int_K T_i(k)^{-1}\,d\nu(k)\right)^{-1}.
\]
If bounded $W_i:\mathcal L_0\to\mathcal L_i$ satisfy
$\sum_{i=1}^m W_i^*T_i(k)W_i\le T_0(k)$ for all $k\in K$, then
\[
 \sum_{i=1}^m W_i^*U_i W_i\le U_0 .
\]
\end{lemma}

\begin{proof}
By norm continuity and compactness, the operator integral exists in
norm and $T_i(k)\le MI$ on $K$ for some $M>0$. Thus the integral is
bounded below by $\nu(K)I/M$ and is invertible.

To use the pointwise hypothesis, we express each quadratic form as a
minimum over functions on $K$. The minimizer on $\mathcal L_0$ will
supply a trial function on every $\mathcal L_i$.
For each \(y\in\mathcal L_i\), we minimize
\(\int_K\langle b,T_i b\rangle\,d\nu\) over continuous functions
\(b\colon K\to\mathcal L_i\) with \(\int_K b\,d\nu=y\).
The choice \(\widetilde b_i(k)=T_i(k)^{-1}U_i y\) satisfies the constraint.
For any competitor \(b=\widetilde b_i+h\) we have \(\int_K h\,d\nu=0\).
Since $T_i(k)\widetilde b_i(k)=U_i y$, the mixed term is
$2\Re\langle\int_K h\,d\nu,U_i y\rangle=0$. Hence we get
\[
 \int_K \langle b,T_i b\rangle\,d\nu
   =\langle y,U_i y\rangle+\int_K\langle h,T_i h\rangle\,d\nu
   \ge\langle y,U_i y\rangle .
\]
Now fix \(y\in\mathcal L_0\) and its minimizer \(\widetilde b_0\).
For $1\le i\le m$, the function $W_i\widetilde b_0$ satisfies
$\int_K W_i\widetilde b_0\,d\nu=W_i y$. We obtain
\[
 \sum_{i=1}^m\langle W_i y,U_iW_i y\rangle
 \le\int_K\left\langle \widetilde b_0,\left(\sum_{i=1}^m W_i^*T_i W_i\right)\widetilde b_0\right\rangle d\nu
 \le\int_K\langle \widetilde b_0,T_0 \widetilde b_0\rangle\,d\nu
 =\langle y,U_0y\rangle .
\]
Here the first inequality follows from the minimum just computed,
and the second follows from the hypothesis at each $k\in K$.
\end{proof}

\subsection{Extension off the spectral curve}

\begin{proof}[Proof of Theorem~\ref{thm:price}]
A pointwise comparison of the denominators still presents a
difficulty. Under multiplication of all four coordinates by $c>0$,
the products $AB$ and $M_+M_-$ scale by $c^2$, while the shift $t$
does not change. To match~\eqref{eq:comparison-four-orders}, we want
to replace the product $AB$ and the constant $1$ in $t\cdot1$ by
functions homogeneous of degree one that have these values on $v_\kappa$.

\emph{How to extend a product and a constant.}
For $\xi,\eta>0$ the ray through $(\xi,\eta)$ meets the curve at
$v_\kappa(\xi/\eta)$. The scaling factor $C(\xi,\eta)$ in
$(\xi,\eta)=C(\xi,\eta)v_\kappa(\xi/\eta)$ extends the constant $1$.
Dividing the product $\xi\eta$ by the same factor gives the other
extension, denoted by $Q$. From the formula for $v_\kappa$ in
Section~\ref{sec:06-low}, we obtain
\[
 C(\xi,\eta)=
 \begin{cases}
 \dfrac{\xi^{1+\kappa}-\eta^{1+\kappa}}{\xi^\kappa-\eta^\kappa},&\xi\ne\eta,\\[4pt]
 \dfrac{1+\kappa}{\kappa}\eta,&\xi=\eta,
 \end{cases}
 \qquad Q(\xi,\eta)=\frac{\xi\eta}{C(\xi,\eta)} .
\]
Both functions are symmetric and homogeneous of degree one.
On the curve, $C=1$ and $Q=\xi\eta$. We now prove that for
commuting bounded self-adjoint pairs $(X_i,Y_i)$ on $\mathcal L_i$,
with $X_i,Y_i\ge\epsilon_i I$ for some $\epsilon_i>0$ for each $0\le i\le m$,
\[
\left.
\begin{aligned}
 \sum_i W_i^*X_i W_i&\le X_0\\
 \sum_i W_i^*Y_i W_i&\le Y_0
\end{aligned}
\right\}
\quad\Longrightarrow\quad
 \begin{aligned}
  \sum_i W_i^*C(X_i,Y_i)W_i&\le C(X_0,Y_0),\\
  \sum_i W_i^*Q(X_i,Y_i)W_i&\le Q(X_0,Y_0),
 \end{aligned}
\]
where each sum runs over $1\le i\le m$.

\emph{Comparison for $C$ and $Q$.}
Positive linear combinations and norm-convergent integrals preserve
this implication. Lemma~\ref{lem:comparison-harmonic} adds harmonic
averages to the list. To express $C$ using these operations, we need
to handle the fractional power in $\xi^\kappa-\eta^\kappa$. We first do this
for the weighted geometric mean $G(\xi,\eta)=\xi^\kappa\eta^{1-\kappa}$.
By the substitution $t=(\xi/\eta)s$, we obtain
\[
 G(\xi,\eta)=
 \frac{\displaystyle\int_0^\infty(t/\xi+1/\eta)^{-1}t^{\kappa-1}\,dt}
      {\displaystyle\int_0^\infty (1+t)^{-1}t^{\kappa-1}\,dt}.
\]
For each $t>0$, Lemma~\ref{lem:comparison-harmonic} with two
masses $t,1$ gives the comparison for $(tX_i^{-1}+Y_i^{-1})^{-1}$.
Its norm is at most $\max\{\|X_i\|,\|Y_i\|\}/(1+t)$. Since
$t^{\kappa-1}/(1+t)$ is integrable, we can pass to commuting pairs by
joint functional calculus and integrate the comparison to obtain
the assertion for $G$.

To recover the difference $\xi^\kappa-\eta^\kappa$, integrate the derivative
of the power function along the segment $J_s=(1-s)\eta+s\xi$,
$0\le s\le1$. This gives
\[
 \int_0^1 G(\eta,J_s)^{-1} ds
  =\eta^{-\kappa}\int_0^1 J_s^{\kappa-1}\,ds
  =\frac{\xi^\kappa-\eta^\kappa}{\kappa\eta^\kappa(\xi-\eta)} .
\]
The final expression has value \(1/\eta\) when \(\xi=\eta\).
Separating the term $\xi$ in $C(\xi,\eta)$, we obtain
\[
 C(\xi,\eta)=\xi+\frac{\eta^\kappa(\xi-\eta)}{\xi^\kappa-\eta^\kappa}
 =\xi+\frac1\kappa\left(\int_0^1 G(\eta,J_s)^{-1}ds\right)^{-1}.
\]
The segment $J_s$ satisfies the comparison by linearity, hence so
does $G(\eta,J_s)$. For $X_i,Y_i\ge \epsilon_i I$ the corresponding
operators are bounded below by $\epsilon_i I$. Applying
Lemma~\ref{lem:comparison-harmonic} with Lebesgue measure on $[0,1]$
and adding the comparison for $X_i$ proves the claim for $C$.

For $Q$, symmetry and homogeneity give
$Q(\xi,\eta)^{-1}=C(\xi^{-1},\eta^{-1})$. Replacing the variables
by their reciprocals turns $J_s$ into the reciprocal of the harmonic
mean $K_s=((1-s)/\eta+s/\xi)^{-1}$. Thus
\[
 Q(\xi,\eta)^{-1}
 =\frac1\xi+\left(\kappa\int_0^1 G(\eta,K_s)\,ds\right)^{-1}.
\]
By Lemma~\ref{lem:comparison-harmonic} with masses $1-s,s$, the
comparison holds for $K_s$, hence also for $G(\eta,K_s)$. Integrating
gives the comparison for
$\kappa\int_0^1 G(\eta,K_s)\,ds$. On $(X_i,Y_i)$ this operator is bounded
below by $\kappa\,\epsilon_i I$. A final application of the lemma with two unit
masses proves the comparison for $Q$.

\emph{Construction of \(L_\kappa\).}
We can now replace the products in the denominator by $Q$ and the
constant by $C$. Write $C,Q$ for the values at $(A,B)$ and $C',Q'$
for the values at $(M_+,M_-)$. For $0\le h\le1$ put
\[
 C_h=(1-h)C+h C',\qquad
 Q_h=(1-h)Q+h Q'.
\]
The new denominator is $Q_h+tC_h$. For strictly positive
coordinates we therefore define
\begin{equation}\label{eq:comparison-integral}
 \frac{8}{L_\kappa(A,B;M_+,M_-)}
 =\int_0^1\int_{[0,\infty)}
 \frac{d\mu_\kappa(t)\,dh}{Q_h+tC_h}
 =\int_0^1\frac{H_\kappa(Q_h/C_h)}{C_h}\,dh .
\end{equation}
The second equality follows from Theorem~\ref{thm:stieltjes}.
For $0<u,a<\infty$, the pairs $v_\kappa(u),v_\kappa(a)$ give
$C=C'=1$, $Q=AB$ and
$Q'=M_+M_-$. Thus $L_\kappa=R_\kappa$ there. Since $H_\kappa$ is positive and
continuous on $(0,\infty)$, so is $L_\kappa$ on the positive orthant.
Symmetry within each pair and homogeneity follow from those of
$C,Q$. Exchanging the two pairs replaces $h$ by $1-h$
and also preserves $L_\kappa$.

To apply Lemma~\ref{lem:comparison-harmonic} we need a finite
measure and a norm-continuous integrand on a compact space.
Dividing both the measure and the denominator by $1+t$ gives
\[
 \frac8{L_\kappa}
 =\int_{[0,1]\times[0,\infty)}
   \left(\frac{Q_h+tC_h}{1+t}\right)^{-1}
       dh\,\frac{d\mu_\kappa(t)}{1+t} .
\]
By Theorem~\ref{thm:stieltjes} the measure
$d\nu(h,t)=dh\,d\mu_\kappa(t)/(1+t)$ is finite and nonzero. We extend
it to $[0,1]\times[0,\infty]$ by assigning zero mass to $t=\infty$.
First suppose every $Z_i$ has joint spectrum in $(0,\infty)^4$.
By compactness each coordinate is bounded below by a positive
multiple of the identity. Define $T_i(h,t)$ by evaluating
$(Q_h+tC_h)/(1+t)$ on $Z_i$ by joint functional calculus. At $t=\infty$
use the value of $C_h$ on the same tuple. Thus $T_i$ is uniformly
positive and norm-continuous on this compact set.

For each $(h,t)$ the function evaluated here is a nonnegative
linear combination of $Q$ and $C$ on the two coordinate pairs.
The comparisons just proved therefore give
\[
 \sum_{i=1}^m W_i^*T_i(h,t)W_i\le T_0(h,t).
\]
With $U_i$ as in Lemma~\ref{lem:comparison-harmonic} for this measure
and these functions, we have $L_\kappa(Z_i)=8U_i$. The lemma yields
\[
 \sum_{i=1}^m W_i^*L_\kappa(Z_i)W_i
 =8\sum_{i=1}^m W_i^*U_i W_i\le 8U_0=L_\kappa(Z_0).
\]

\emph{Extension to the axes.}
A spectral weight can vanish at an endpoint, so we still have to
treat $A=0$ or $B=0$. By their explicit formulas, $C$ and $Q$ extend
continuously to either open axis with values $A+B$ and zero,
respectively. In particular, $Q_h$ may vanish at $h=0$.
On a compact subset of $\mathcal O$, choose $b_*,b^*>0$ with
$b_*\le C_h\le b^*$ and $Q'\ge b_*$. Then
$Q_h\ge h b_*$. By~\eqref{eq:stieltjes-monotone}, for
$h>0$ we get
\[
 0<\frac{H_\kappa(Q_h/C_h)}{C_h}
 \le b_*^{-1} H_\kappa(h b_*/b^*).
\]
By Section~\ref{subsec:stieltjes-product}, $F_\kappa(S(x))=P(x)\to1$
as $S(x)\downarrow0$. Thus
$\int_0^a H_\kappa(s)\,ds=1-F_\kappa(a)$ for $a>0$. Hence the
majorant is integrable. Dominated convergence extends $L_\kappa$ continuously and positively to
$\mathcal O$.

For operators the perturbation must preserve all four inequalities.
Add $\varepsilon I$ to both $A_i,B_i$ for $1\le i\le m$ and
$\varepsilon cI$ to both $A_0,B_0$, where
\(c=\max\{1,\|\sum_{i=1}^m W_i^*W_i\|\}\). The extra terms on the left
in each modified coordinate sum to at most \(\varepsilon cI\). The coordinate
hypotheses thus hold for the regularized tuples. Their joint spectra are
contained in a fixed compact subset of the scalar domain for
$0\le\varepsilon\le1$. Uniform continuity on this compact set and
joint functional calculus give convergence of the values of $L_\kappa$
on the regularized tuples to $L_\kappa(Z_i)$ in operator norm as
$\varepsilon\downarrow0$. This proves part~1.

\emph{Secants at two different orders.}
For part~2 we now have to evaluate $L_\kappa$ on two points of the
curve $v_\theta$, where $0<\theta\le \kappa$. We compare the curves along rays from the origin,
since the ratio of the coordinates of $v_\theta(u)$ is $u$ for every $\theta$.
We need to know how the scaling factor varies along the curve.

First suppose $0<u<\infty$ and set $x=|\log u|/2$. Recall from
Section~\ref{sec:07-stieltjes} that the coordinates of $v_\theta(u)$,
up to their order, are $q_\theta(x)e^x$ and $q_\theta(x)e^{-x}$.
To compare the products and the scaling factors on the two curves, put
\[
 w(x)=q_\kappa(x)^2,\qquad \ell(x)=q_\theta(x)/q_\kappa(x).
\]
Since \(v_\theta(u)=\ell(x)v_\kappa(u)\) and \(C(v_\kappa(u))=1\), the pair
\((A,B)=v_\theta(u)\) satisfies
\[
 C=\ell(x),\qquad Q=\ell(x)w(x),\qquad
 AB=\ell(x)^2w(x),\qquad A+B=\ell(x)F_\kappa(w(x)).
\]
Both \(w\) and \(\ell^2w=q_\theta^2\) are strictly decreasing.
We next show that $\ell$ is nondecreasing. Fix
\(x>0\) and put \(\psi_x(h)=h\coth(hx)\) for $h>0$. We have
\[
 \psi_x''(h)=\frac{2x}{\sinh^2(hx)}(hx\coth(hx)-1)>0 ,
\]
because \(\tanh(hx)<hx\). Thus
\(\psi_x(\theta+1)-\psi_x(\theta)\le\psi_x(\kappa+1)-\psi_x(\kappa)\).
Combining this with
\((\log q_j)'(x)=\psi_x(j)-\psi_x(1+j)\) gives
\((\log \ell)'(x)\ge0\).

Suppose $|\log u|\ne|\log a|$. Exchanging the two pairs changes
neither $R_\theta(u,a)$ nor $L_\kappa$. We may therefore index the
two points in decreasing order of the absolute logarithms. Put
\[
 x_0=\tfrac12\max\{|\log u|,|\log a|\},\qquad
 x_1=\tfrac12\min\{|\log u|,|\log a|\}.
\]
For $w_j=w(x_j)$ and $\ell_j=\ell(x_j)$ we have
\[
 w_0<w_1,\qquad \ell_0\ge\ell_1>0,\qquad
 \ell_0^2w_0<\ell_1^2w_1,\qquad F_\kappa(w_0)>F_\kappa(w_1)>0.
\]
Consequently
\begin{equation}\label{eq:comparison-scalarsecant}
 \frac8{R_\theta(u,a)}
 =\frac{\ell_0 F_\kappa(w_0)-\ell_1 F_\kappa(w_1)}
        {\ell_1^2w_1-\ell_0^2w_0}
 \ge \frac{F_\kappa(w_0)-F_\kappa(w_1)}{\ell_1(w_1-w_0)} .
\end{equation}
Indeed, replacing $\ell_0$ by $\ell_1$ can only decrease the positive
numerator and increase the positive denominator.

To compare $8/L_\kappa$ with the same difference quotient, we change
variables in~\eqref{eq:comparison-integral} from $h$ to $y=Q_h/C_h$.
With the pairs ordered as above, we obtain
\[
 y=\frac{(1-h)\ell_0w_0+h \ell_1w_1}
                {(1-h)\ell_0+h \ell_1},\qquad
 \frac{dy}{dh}
 =\frac{\ell_0\ell_1(w_1-w_0)}{C_h^2}>0 .
\]
Write $h(y)$ for the inverse of this change of variables. Since
$C_h=(1-h)\ell_0+h\ell_1\le\ell_0$, we obtain
\begin{align*}
 \frac8{L_\kappa}
 &=\int_{w_0}^{w_1}
   \frac{H_\kappa(y)C_{h(y)}}{\ell_0\ell_1(w_1-w_0)}\,dy\\
 &\le\frac{F_\kappa(w_0)-F_\kappa(w_1)}{\ell_1(w_1-w_0)}
 \le \frac8{R_\theta(u,a)} .
\end{align*}
The first inequality uses $H_\kappa=-F_\kappa'$ and the second uses
\eqref{eq:comparison-scalarsecant}. Thus
$R_\theta(u,a)\le L_\kappa(v_\theta(u);v_\theta(a))$. When $\theta=\kappa$
we have $\ell_0=\ell_1=1$, so both inequalities are equalities.

By continuity of the reciprocal secant established in
Section~\ref{sec:07-stieltjes} and of $L_\kappa$ proved above, this
comparison extends to coincident products and to $u=0,\infty$.
Equality for $\theta=\kappa$ extends as well.
\end{proof}

We return to the operators in~\eqref{eq:secant-operators}. In
comparison order, take $Z_i$ with spectral and reference pairs
\[
 (A_i,B_i)=\int_{[0,\infty]}v_{j_i}(u)\,d\mathsf E_i(u),\qquad
 (M_{i,+},M_{i,-})=v_{j_i}(\vartheta_i),\qquad i=1,2,3,
\]
where the two reference values act as scalar multiples of the
identity on $\mathcal K_i$. As at the start of this section,
$W_i=V_i^*V_3:\mathcal K_3\to\mathcal K_i$ for $i=1,2$.
We may interchange the two coordinates
of each pair in $Z_2$ simultaneously. This leaves both the reciprocal
secant and $L_\kappa$ unchanged.

Suppose~\eqref{eq:comparison-four-orders} holds with $m=2$ and $Z_3$
on the right. Set $\kappa=j_3$. Since $j_1,j_2<j_3$, part~2 of
Theorem~\ref{thm:price} and functional calculus give the first
inequality and the equality below. Part~1 gives the second inequality.
\[
 \sum_{i=1}^2 W_i^*R_iW_i
 \le \sum_{i=1}^2 W_i^*L_\kappa(Z_i)W_i
 \le L_\kappa(Z_3)=R_3 .
\]
In Section~\ref{sec:09-receiver} we verify the first two coordinate
inequalities using the Gram bounds and the other two using the thermal
stationarity equations.

\section{Proof of the operator bound when one order exceeds two}\label{sec:09-receiver}

We return to the notation of Theorem~\ref{thm:strict-bound}.
In $\Gamma(s,z)$, $s=(p,q,r')$ and $z=(\zeta(F_i))_{i=1}^3$.
The parameter $t$ again denotes the noise variance.
We want to prove the same bound as in Case~I.
In the comparison order of~\eqref{eq:comparison-orders}, the three
Schatten orders are $1+j_1,1+j_2,1+1/j_3$. The first two multipliers
contribute negative squares by~\eqref{eq:low-quadratic-weight}.
For the last multiplier we take the complement
in~\eqref{eq:weight-complement}, so its square enters the sum with a
positive sign.

In Case~I we used only the average of the two Gram bounds
in~\eqref{eq:variations-gamma}. To control the third square we now
use their difference as well. It gives a relation among the three
quantities being squared.

\subsection{Controlling the third square}

Throughout this subsection $i$ denotes the position in the comparison
order. Fix $0<j_1,j_2\le j_3<1$ and arbitrary reference points
$\vartheta_i>1$ for $i=1,2,3$. We will choose the reference points
for the passive mixer in the next subsection.

For each $i$, take a projection-valued measure $\mathsf E_i$ on
$[0,\infty]$ acting on a real Hilbert space $\mathcal K_i$, with
$\mathsf E_i([0,\infty])=I_{\mathcal K_i}$. Using $v_j$ from
Section~\ref{sec:06-low} and $k_{\theta,z}$
from~\eqref{eq:variations-multipliers}, we put
\[
 \begin{aligned}
 (A_i,B_i)&=\int v_{j_i}(u)\,d\mathsf E_i(u),&
 (M_{i,+},M_{i,-})&=v_{j_i}(\vartheta_i),\\
 K_i&=\int k_{j_i,1/\vartheta_i}(u)\,d\mathsf E_i(u).
 \end{aligned}
\]
Here $A_i,B_i,K_i$ are commuting operators on $\mathcal K_i$.
For each pair we take its half-sum and difference,
\[
 \alpha_i=\tfrac12(A_i+B_i),\quad x_i=A_i-B_i,\qquad
 \beta_i=\tfrac12(M_{i,+}+M_{i,-}),\quad \eta_i=M_{i,+}-M_{i,-} .
\]
Thus $\alpha_i,x_i$ are operators, while $\beta_i,\eta_i$ are scalars.
In operator formulas the scalar reference values and their combinations
multiply $I_{\mathcal K_i}$. We have $\eta_i>0$ since
$M_{i,+}/M_{i,-}=\vartheta_i>1$.

Let $V_i:\mathcal K_i\to\mathcal K$ be isometries into a common real
Hilbert space. The sum we want to bound is
\[
 K_V=V_1K_1V_1^*+V_2K_2V_2^*
                 +V_3(I_{\mathcal K_3}-K_3)V_3^* .
\]
The coordinate identity in~\eqref{eq:weight-complement} gives
$(I-B_3,I-A_3)$ before assigning the signs of the Gram bounds.
We list those bounds in the order that gives $(I-A_3,I-B_3)$.
For a large test order the test already reverses the coordinates.
For a large input order we list the minus bound first.
The three half-sums are therefore
\[
 \alpha^\circ=(\alpha_1,\alpha_2,I_{\mathcal K_3}-\alpha_3).
\]
Exchanging the two weights in the second pair preserves its half-sum
and changes the sign of its difference. We allow either sign to
cover both a large input order and a large test order.

\begin{lemma}[Uniform bound for the complementary multiplier]\label{lem:receiver-gram-bound}
Suppose $\varsigma=(1,\varsigma_2,-1)$, $\varsigma_2\in\{-1,1\}$, satisfies
$\sum_i\varsigma_i\eta_i=0$. Suppose also that
$\Delta:=\beta_3-\beta_1-\beta_2>0$.
If
\[
 \sum_{i=1}^3 V_i(\alpha_i^\circ+\epsilon\varsigma_i x_i/2)V_i^*
    \le I_{\mathcal K}\qquad(\epsilon=1,-1),
\]
then $K_V\le (1-\Delta/2)I_{\mathcal K}$.
\end{lemma}

\begin{proof}
\emph{Isolating the third square.}
We first compute the quadratic terms in $K_V$. For the present
$j_i,\vartheta_i,\mathsf E_i$, define $R_i$ by~\eqref{eq:secant-operators}
and put
\[
 \mathfrak c_i=(4\alpha_i+4\beta_i+R_i)^{-1}\qquad(i=1,2,3).
\]
As shown just before~\eqref{eq:secant-operators}, the reciprocal secant
is positive and continuous on $[0,\infty]$. Thus $R_i$ is positive
and bounded. Since $\beta_i>0$, both $\mathfrak c_i$ and its inverse
are bounded.

We apply~\eqref{eq:low-quadratic-weight} and~\eqref{eq:secant-from-square}
with $\theta=j_i$ and
$z=1/\vartheta_i$. At $u=\vartheta_i$ and $u=1/\vartheta_i$ we use the limits
of the coefficient established before~\eqref{eq:low-quadratic-weight}.
The continuous identities give, by spectral calculus,
\begin{equation}\label{eq:receiver-quadratic-defect}
 x_i^2-\eta_i^2=(\alpha_i-\beta_i)\mathfrak c_i^{-1},\qquad
 2K_i=\alpha_i+\beta_i-\mathfrak c_i(x_i-\eta_i)^2 .
\end{equation}

We now separate the average of the two Gram bounds from their
difference. Write
\[
 L=I-\sum_{i=1}^3 V_i\alpha_i^\circ V_i^*,\qquad
 T=\sum_{i=1}^3\varsigma_i V_i x_i V_i^* .
\]
The hypotheses read $L-\epsilon T/2\ge0$ for both signs.
Adding the two inequalities gives $L\ge0$, and together they give
$-2L\le T\le2L$.

Fix a unit vector $\xi\in\mathcal K$. To evaluate the three
quadratic terms, put
\[
 \phi_i=V_i^*\xi,\qquad
 e_i=\|\mathfrak c_i^{1/2}(x_i-\eta_i)\phi_i\|^2 .
\]
The ranges of the three isometries may differ. Write
$\Pi_i^V=V_iV_i^*$ for the orthogonal projection onto
$\operatorname{ran}V_i$ and $y_i=(I-\Pi_i^V)\xi$. Then
$\|\phi_i\|^2=\|\Pi_i^V\xi\|^2=1-\|y_i\|^2$.

In~\eqref{eq:receiver-quadratic-defect}, passing from $K_3$ to $I-K_3$
replaces $\beta_3$ by $1-\beta_3$ and reverses the sign of the square.
Since $1-\beta_1-\beta_2-(1-\beta_3)=\Delta$, we obtain
\begin{align*}
 2\langle\xi,(I-K_V)\xi\rangle&=\Delta+\mathcal D-e_3,\\
 \mathcal D&=\langle\xi,L\xi\rangle
 +\sum_{i=1}^2\bigl(\beta_i\|y_i\|^2+e_i\bigr)
 +(1-\beta_3)\|y_3\|^2 .
\end{align*}
All terms in $\mathcal D$ are nonnegative. Indeed,
\[
 2\beta_i=\frac{(\vartheta_i+1)(\vartheta_i^{j_i}-1)}
                   {\vartheta_i^{1+j_i}-1}<1 ,
\]
since $1<\vartheta_i^{j_i}<\vartheta_i$.
We have reduced the claim to $e_3\le\mathcal D$.

\emph{Using the difference of the Gram bounds.}
The bound $-2L\le T\le2L$ relates the differences $x_i$ linearly.
To use it for $e_3$, put $w_i=V_i(x_i-\eta_i)\phi_i$ and write the
third square in variational form,
\[
 e_3=\sup_{\zeta\in\mathcal K_3}
 \{2\langle w_3,V_3\zeta\rangle-\langle\zeta,\mathfrak c_3^{-1}\zeta\rangle\}.
\]
Completing the square gives the maximizing vector
$\zeta=\mathfrak c_3(x_3-\eta_3)\phi_3$.
Fix any $\zeta\in\mathcal K_3$ and put $\psi=V_3\zeta$.
Since $\sum_i\varsigma_i \eta_i=0$ and $V_i\phi_i=\xi-y_i$, we have
\[
 \sum_{i=1}^3\varsigma_i w_i=T\xi+\sum_{i=1}^3\varsigma_i \eta_i y_i .
\]
Taking the inner product of both sides with $\psi$ and using
$\varsigma_3=-1$, we obtain
\[
 \sum_{i=1}^2\varsigma_i\langle w_i,\psi\rangle-\langle w_3,\psi\rangle
 =\langle T\xi,\psi\rangle
 +\sum_{i=1}^3\varsigma_i\eta_i\langle y_i,\psi\rangle .
\]
Since $y_i\perp\operatorname{ran}V_i$, we have
$\langle y_i,\psi\rangle=\langle y_i,(I-\Pi_i^V)\psi\rangle$.
In particular, $\langle y_3,\psi\rangle=0$ because $\psi=V_3\zeta$.
Solving for $\langle w_3,\psi\rangle$, we get
\[
 \langle w_3,\psi\rangle=
 \sum_{i=1}^2\varsigma_i\bigl(\langle w_i,\psi\rangle
     -\eta_i\langle y_i,(I-\Pi_i^V)\psi\rangle\bigr)-\langle T\xi,\psi\rangle .
\]

To estimate the last term, we use real polarization and apply
$-2L\le T\le2L$ to $\xi+2\psi$ and $\xi-2\psi$. We obtain
\begin{align*}
 8|\langle T\xi,\psi\rangle|
 &=\bigl|\langle T(\xi+2\psi),\xi+2\psi\rangle
        -\langle T(\xi-2\psi),\xi-2\psi\rangle\bigr|\\
 &\le 2\langle L(\xi+2\psi),\xi+2\psi\rangle
     +2\langle L(\xi-2\psi),\xi-2\psi\rangle\\
 &=4\langle\xi,L\xi\rangle+16\langle\psi,L\psi\rangle .
\end{align*}
Dividing by four gives
\[
 2|\langle T\xi,\psi\rangle|
 \le \langle\xi,L\xi\rangle+4\langle\psi,L\psi\rangle .
\]

For the first two arguments we choose the weights in Cauchy--Schwarz
so that the terms involving $\xi$ are precisely $e_i$ and
$\beta_i\|y_i\|^2$. Write $W_i=V_i^*V_3$ for $i=1,2$, so that
$V_i^*\psi=W_i\zeta$. We obtain
\begin{align*}
 2|\langle w_i,\psi\rangle|
 &\le e_i+\langle W_i\zeta,\mathfrak c_i^{-1}W_i\zeta\rangle ,\\
 2\eta_i|\langle y_i,\psi\rangle|
 &\le\beta_i\|y_i\|^2+
     (\eta_i^2/\beta_i)\|(I-\Pi_i^V)\psi\|^2 .
\end{align*}
Collecting these bounds and using $1-\beta_3>0$, we obtain
\[
 2\langle w_3,\psi\rangle\le \mathcal D+4\langle\psi,L\psi\rangle+
 \sum_{i=1}^2\left(
 \langle W_i\zeta,\mathfrak c_i^{-1}W_i\zeta\rangle+
 (\eta_i^2/\beta_i)\|(I-\Pi_i^V)\psi\|^2\right).
\]

\emph{The terms involving $\zeta$.}
In the variational formula for $e_3$ we subtract
$\langle\zeta,\mathfrak c_3^{-1}\zeta\rangle$. Hence it suffices to bound all
terms after $\mathcal D$ by this quantity. We compare the three parts
of $\mathfrak c_i^{-1}=4\alpha_i+4\beta_i+R_i$ in turn.

First, since $\psi=V_3\zeta$ and
$V_3^*LV_3=\alpha_3-\sum_{i=1}^2 W_i^*\alpha_iW_i$, the terms involving
$\alpha_1,\alpha_2$ cancel. We get
\begin{align*}
 4\langle\psi,L\psi\rangle+
 \sum_{i=1}^2\langle W_i\zeta,\mathfrak c_i^{-1}W_i\zeta\rangle
 &=4\langle\zeta,\alpha_3\zeta\rangle\\[-2pt]
 &\quad+\sum_{i=1}^2
      \langle W_i\zeta,(4\beta_i+R_i)W_i\zeta\rangle .
\end{align*}

Next, for $i=1,2$, we combine the $4\beta_i$ term with the term on
$(\operatorname{ran}V_i)^\perp$. We have $\eta_i^2/\beta_i<4\beta_i$
since $0<\eta_i=M_{i,+}-M_{i,-}<2\beta_i$. Moreover, $V_i$ is an
isometry, so
\[
 \|W_i\zeta\|^2+\|(I-\Pi_i^V)\psi\|^2
 =\|\Pi_i^V\psi\|^2+\|(I-\Pi_i^V)\psi\|^2
 =\|\zeta\|^2 .
\]
It follows that
\begin{align*}
 \sum_{i=1}^2\left(4\beta_i\|W_i\zeta\|^2+
   \frac{\eta_i^2}{\beta_i}\|(I-\Pi_i^V)\psi\|^2\right)
 &\le4(\beta_1+\beta_2)\|\zeta\|^2\\
 &\le4\beta_3\|\zeta\|^2 ,
\end{align*}
where the last inequality uses $\Delta>0$.

\emph{Comparison of the reciprocal secants.}
We are left with the two terms involving $R_1$ and $R_2$.
We want to show that their sum is at most $\langle\zeta,R_3\zeta\rangle$.
This is exactly the comparison in Theorem~\ref{thm:price}, provided
we can verify the four coordinate inequalities.

Compressing the two Gram inequalities by $V_3$ and canceling the
identity, we get for $\epsilon=1,-1$
\[
 \sum_{i=1}^2 W_i^*(\alpha_i+\epsilon\varsigma_i x_i/2)W_i
 \le \alpha_3+\epsilon x_3/2 .
\]
For the two constant coordinates we use
$\eta_1+\varsigma_2\eta_2=\eta_3$ and the definition of $\Delta$ to obtain
\[
 \sum_{i=1}^2(\beta_i+\epsilon\varsigma_i \eta_i/2)
 =\beta_3+\epsilon \eta_3/2-\Delta .
\]
Each summand is a positive scalar, either $M_{i,+}$ or $M_{i,-}$. Since
$W_i^*W_i\le I_{\mathcal K_3}$, for each $\epsilon$ we obtain
\[
 \sum_{i=1}^2 W_i^*(\beta_i+\epsilon\varsigma_i \eta_i/2)W_i
 \le (\beta_3+\epsilon \eta_3/2-\Delta)I_{\mathcal K_3}
 \le (\beta_3+\epsilon \eta_3/2)I_{\mathcal K_3}.
\]

The two signs in the first bound give the comparisons for the two
operator coordinates. Those in the second bound give the comparisons
for the reference coordinates. In~\eqref{eq:comparison-four-orders}
we take $\mathcal L_0=\mathcal K_3$ and $\mathcal L_i=\mathcal K_i$
for $i=1,2$, with $Z_3$ in place of $Z_0$. Explicitly, we take
$Z_3=(A_3,B_3;M_{3,+},M_{3,-})$, $Z_1=(A_1,B_1;M_{1,+},M_{1,-})$ and
\[
 Z_2=\begin{cases}
 (A_2,B_2;M_{2,+},M_{2,-}),&\varsigma_2=1,\\
 (B_2,A_2;M_{2,-},M_{2,+}),&\varsigma_2=-1 .
 \end{cases}
\]
This verifies~\eqref{eq:comparison-four-orders}. The four coordinates
commute in each tuple, and their joint spectra lie in $\mathcal O$.
Indeed, $M_{i,+},M_{i,-}>0$ and the continuous function defining $A_i+B_i$
is positive on $[0,\infty]$, with value one at each endpoint.
By symmetry within each pair, interchanging the weights in $Z_2$
does not change $L_{j_3}(Z_2)$. Since $j_i\le j_3$ for $i=1,2$,
parts~2 and~1 of Theorem~\ref{thm:price} give, in this order,
\begin{equation}\label{eq:receiver-compression}
 \sum_{i=1}^2 W_i^*R_iW_i
 \le\sum_{i=1}^2 W_i^*L_{j_3}(Z_i)W_i
 \le L_{j_3}(Z_3)=R_3 .
\end{equation}
The equality uses part~2 for equal exponents.

Combining~\eqref{eq:receiver-compression} with the bounds for
the $\alpha_i$ and $\beta_i$ terms and using
$\mathfrak c_3^{-1}=4\alpha_3+4\beta_3+R_3$, we obtain
\[
 2\langle w_3,V_3\zeta\rangle\le \mathcal D+\langle\zeta,\mathfrak c_3^{-1}\zeta\rangle .
\]
Subtracting $\langle\zeta,\mathfrak c_3^{-1}\zeta\rangle$ and taking the
supremum over $\zeta$ gives $e_3\le\mathcal D$.
Consequently $2\langle\xi,(I-K_V)\xi\rangle=\mathcal D-e_3+\Delta\ge\Delta$
for every unit $\xi\in\mathcal K$.
\end{proof}

\subsection{Applying the comparison to the passive mixer}

We can now verify the spectral criterion. The only scalar quantity
left in the bound of Lemma~\ref{lem:receiver-gram-bound} is
$\Delta$. We compute it from the thermal stationarity equations.

\begin{proposition}[Case II]\label{thm:receiver}
Under the hypotheses of Theorem~\ref{thm:strict-bound}, if one of
$p,q,r'$ exceeds two, then~\eqref{eq:strict-operator} holds.
\end{proposition}

\begin{proof}
Fix an admissible family in~\eqref{eq:variations-gamma}. We put the
argument of order above two last, as in~\eqref{eq:comparison-orders}.
If $q>2$, we exchange the inputs as in Section~\ref{sec:03-crossing}.
Exchanging $F_1,F_2$ together with the input orders and weights
preserves $\mathcal Z$ in~\eqref{eq:variations-calibration}. It also preserves
$\Gamma(s,z)$, since it only interchanges the first two summands in
the objective and in both constraints of~\eqref{eq:variations-gamma}.
From now on the input indices refer to the order after this possible
exchange. Write $\pi=(1,2,3)$ if $r'>2$ and $\pi=(3,2,1)$ if $p>2$.
The argument with index $\pi(a)$ occupies position $a$ in the
comparison order. In particular, $k=\pi(3)$ is the index of the large order.

\emph{The thermal reference points.}
The identity~\eqref{eq:weight-complement} changes both the spectral
variable and the reference ratio of the last argument. We need a
thermal ratio that gives $z_k$ when raised to the power $j_3$.
The state proportional to $\tau_{F_k}^{s_k-1}$ has precisely this
ratio. Using its mean for the last reference point, we put
\[
 E_1=F_{\pi(1)},\qquad E_2=F_{\pi(2)},\qquad
 E_3=J_{s_k-1}(F_k),\qquad \vartheta_a=1+1/E_a .
\]
Since $j_3=1/(s_k-1)$, we obtain
\[
 \zeta(E_3)^{j_3}=z_k,\qquad J_{j_3}(E_3)=F_k,\qquad
 I_{j_3}(E_3)=1+E_3+F_k=I_{s_k-1}(F_k).
\]
By~\eqref{eq:variations-calibration},
$b_{\pi(a)}I_{j_a}(E_a)=\mathcal Z$ for all $a$. Substituting
$\vartheta_a=1+1/E_a$ into $v_{j_a}$ gives
\[
 (M_{a,+},M_{a,-})=\frac{(1+E_a,E_a)}{I_{j_a}(E_a)}
           =\frac{b_{\pi(a)}}{\mathcal Z}(1+E_a,E_a).
\]
In particular, $\eta_a=b_{\pi(a)}/\mathcal Z$ and
$\beta_a=b_{\pi(a)}(E_a+1/2)/\mathcal Z$.
To check the signed relation in Lemma~\ref{lem:receiver-gram-bound},
we use $b_1+b_2=b_3=1$. Thus
\[
  \eta_1+\varsigma_2\eta_2=\eta_3,\qquad
  \varsigma_2=
  \begin{cases}
   1,& k=3,\\
   -1,& k=1.
  \end{cases}
\]
For the last reference we have
$b_k(E_3+1/2)=\mathcal Z-b_k(F_k+1/2)$. In both orderings we therefore obtain
\[
 \Delta=\beta_3-\beta_1-\beta_2
 =1-\frac{\sum_{i=1}^3 b_i(F_i+1/2)}{\mathcal Z}
 =\frac{t}{\mathcal Z}>0 .
\]
The last equality uses $\sum_i b_i=2$ and
$\mathcal Z=1+t+\sum_i b_iF_i$. This is the same margin as in Case~I.

\emph{The spectral variables.}
We make the same change of variable in the spectral measure as in
the thermal ratio. Write $\widehat{\mathcal K}_i,\widehat{\mathsf E}_i,
\widehat V_i$ for the data after the possible input exchange and
before the permutation $\pi$. In comparison
order put $\mathcal K_a=\widehat{\mathcal K}_{\pi(a)}$ and
$V_a=\widehat V_{\pi(a)}:\mathcal K_a\to\mathcal K$ for $a=1,2,3$.
Set $\mathsf E_a=\widehat{\mathsf E}_{\pi(a)}$ for $a=1,2$.
For the last argument set
\[
 \mathsf E_3(\Omega)
 =\widehat{\mathsf E}_k(\{u^{j_3}:u\in\Omega\})
 \qquad\text{for every Borel set }\Omega\subseteq[0,\infty].
\]
Thus $\mathsf E_3$ is the pushforward of $\widehat{\mathsf E}_k$
by $v\mapsto v^{1/j_3}$, a homeomorphism of $[0,\infty]$.
For every bounded real-valued Borel function $b$ we have
\[
 \int b(v)\,d\widehat{\mathsf E}_k(v)=\int b(u^{j_3})\,d\mathsf E_3(u).
\]
Since $(1/\vartheta_3)^{j_3}=\zeta(E_3)^{j_3}=z_k$, we can apply
both identities in~\eqref{eq:weight-complement} with $j_3$ and
$1/\vartheta_3$. For $a=1,2$, we have $j_a=s_{\pi(a)}-1$ and
$1/\vartheta_a=z_{\pi(a)}$, so the first two multipliers give
$K_1,K_2$ directly. After spectral integration the last multiplier
becomes $I-K_3$ and the coordinates of $v_{1/j_3}$ give
$(I-B_3,I-A_3)$ in this order. Thus the operator
$\mathcal T_{\widehat{\mathsf E},\widehat V}$
in~\eqref{eq:variations-gamma} is exactly $K_V$.

\emph{The two Gram bounds.}
It remains to check that the sign $\varsigma_2$ found from the means
also gives the correct order of the two spectral weights.
Before reordering, the inputs carry their weights in the order
$(A,B)$ and the test in the order $(B,A)$. After the change of
variable just made, the two constraints in~\eqref{eq:variations-gamma}
have the following weights, listed in comparison order. The signs in
parentheses indicate which original constraint gives each column.
\[
\begin{array}{c|c|c}
 \pi\ \text{and original signs}&\epsilon=1&\epsilon=-1\\ \hline
 (1,2,3)\quad(+,-)&(A_1,A_2,I-A_3)&(B_1,B_2,I-B_3)\\
 (3,2,1)\quad(-,+)&(A_1,B_2,I-A_3)&(B_1,A_2,I-B_3)
\end{array}
\]
In the second row the original test comes first, so we start with
the minus constraint. This reverses the order of the weights on the
second argument and accounts for $\varsigma_2=-1$.
Each row gives precisely the two bounds in
Lemma~\ref{lem:receiver-gram-bound}. Since $0<j_1,j_2<j_3<1$, we get
\[
 0\le\mathcal T_{\widehat{\mathsf E},\widehat V}=K_V
 \le \left(1-\frac{t}{2\mathcal Z}\right)I .
\]
The bound is independent of the spectral measures and isometries.
\end{proof}

\begin{proof}[Conclusion of the proof of Theorem~\ref{thm:strict-bound}]
By~\eqref{eq:pair-orders}, at most one of $p,q,r'$ exceeds two.
Proposition~\ref{prop:low} proves~\eqref{eq:strict-operator} when
all three orders are at most two. Proposition~\ref{thm:receiver}
proves it in the remaining case. Taking the operator norm of the
positive operator $\mathcal T_{\mathsf E,V}$ and then the supremum
in~\eqref{eq:variations-gamma} gives $\Gamma(s,z)\le 1-t/(2\mathcal Z)<1$.
\end{proof}

\section*{Acknowledgements}
\markboth{Acknowledgements}{}
The QYoung project used Pharos, an automated mathematical reasoning
system built on Rethlas~\cite{Ju+26}, to obtain the main result of this
paper. The author thanks the Pharos team for developing the system.
ChatGPT (Astra 6.3) assisted with the preparation of the manuscript.
The author takes full responsibility for all mathematical results and
for the content of the paper.

The author thanks Xiao Xiong and Hongsheng Qiu for suggesting a concentration–compactness perspective that deepened the author's conceptual understanding of the proof of existence of optimizers.

\end{document}